\documentclass[10pt,twocolumn]{article}

\usepackage[T1]{fontenc}
\usepackage{amsmath,amssymb}
\usepackage{newtxtext,newtxmath}
\usepackage{graphicx,booktabs,array}
\usepackage[paperwidth=595.276bp,paperheight=790.866bp,top=47pt,bottom=51pt,left=42pt,right=42pt,headheight=12pt,headsep=13pt,footskip=20pt]{geometry}
\usepackage[super,sort&compress]{natbib}
\setcitestyle{citesep={,}}
\usepackage{url}
\usepackage{microtype}
\usepackage{caption}
\usepackage{titlesec}
\usepackage{fancyhdr}
\usepackage{xcolor}
\usepackage[switch]{lineno}
\newcommand{\dd}{\mathrm d}
\DeclareMathOperator{\ash}{arsinh}
\DeclareMathOperator{\sech}{sech}

\DeclareMathOperator*{\esssup}{ess\,sup}
\newcommand{\Rea}{\operatorname{Re}}
\definecolor{npblue}{RGB}{32,103,135}
\definecolor{lncolor}{RGB}{139,143,147}
\DeclareCaptionLabelSeparator{npsep}{\space|\space}
\titleformat{\section}{\normalfont\sffamily\bfseries\fontsize{11}{13}\selectfont}{}{0pt}{}
\titlespacing*{\section}{0pt}{11pt}{5pt}
\titleformat{\subsection}{\normalfont\sffamily\bfseries\fontsize{10}{12}\selectfont}{}{0pt}{}
\titlespacing*{\subsection}{0pt}{10pt}{2.8pt}
\titleformat{\paragraph}[runin]{\normalfont\bfseries}{}{0pt}{}[\enspace]
\titlespacing*{\paragraph}{0pt}{5pt}{4pt}

\begin{document}

\twocolumn[{
\begin{center}
\vspace*{6pt}
{\sffamily\bfseries\fontsize{29}{34}\selectfont The Tuning Budget of Light\par}
\vspace{12pt}
{\sffamily\fontsize{11}{14}\selectfont Ali~Nadarloo, Mohammadreza Gholami Ahangaran\par}
\vspace{5pt}

\vspace{19pt}
\begin{minipage}{0.83\textwidth}
\centering
{\sffamily\bfseries\fontsize{13}{16}\selectfont Abstract\par}
\vspace{10pt}
\begingroup\fontsize{10.5}{14.6}\selectfont
\noindent\ignorespaces\parbox{\linewidth}{\noindent \noindent An optical resonator or slow-light structure can turn a minute change in refractive index into a large swing in phase or amplitude, yet it cannot escape the dissipation that accompanies every tuning mechanism. Here we establish a tuning budget for passive linear optics---a loss-normalized measure of motion that no surrounding passive structure can enlarge---and derive it directly from continuum Maxwell's equations. For a local absorbing medium, this budget is intensive: it is set pointwise by permittivity change relative to absorption, never by volume. One hyperbolic geometry links controlling light to learning from it. Endpoint separation bounds switches, cavity-coupled emitter gates and heralded multiphoton distinguishability, where neither photon number nor entanglement widens the all-photon-survival frontier. Path length governs continuous phase control. Local speed governs measurement, weighting quantum Fisher information by where photons are absorbed across a sample, splitting flux-optimal from dose-optimal wavefronts, and showing that an ordinary laser at critical coupling saturates the resonant sensing ceiling.}
\par\endgroup
\vspace{11pt}
\parbox{\linewidth}{\fontsize{8.8}{12.2}\selectfont\noindent\textbf{Keywords:}
Fundamental optical limits; Reconfigurable photonics;
Passive linear optics; Quantum metrology;
Cavity quantum electrodynamics; Hyperbolic geometry.}
\end{minipage}
\end{center}
\vspace{17pt}
}]
\fontsize{9.2}{11.2}\selectfont

\noindent A resonator can turn an almost imperceptible change in refractive index into a large swing in reflected phase. Near a reflection zero, however, the response sharpens just as the returning beam fades away. For a phase shifter that must stay bright, that fading is a severe tax; for a sensor hunting a tiny perturbation, the same dark port can be the ideal operating point. What sets how far light can be steered, and how finely that motion can be resolved?

Across photonics, these questions have been answered piece by piece. Graphene modulation is bounded by its two sheet conductivities\cite{Tamagnone2014}, and dielectric switching by its two complex permittivities\cite{Zanotto2015}. In quantum optics, correlated phase and loss cap the Fisher information of a single mode\cite{Birchall2020}, while the efficiency of an adiabatic cavity photon source without repumping is capped by its internal cooperativity\cite{Goto2019}. Switching contrast, phase travel, photon survival and sensing precision look like separate trade-offs.

They are three readings of one geometric resource: the distance a tunable response moves relative to its dissipation. In passive microwave networks, this loss-normalized motion obeys a contraction law\cite{Nadarloo2026}: a fixed passive structure can reshape a tuner's path, yet cannot lengthen it or push its endpoints farther apart. That available hyperbolic length is the \emph{tuning budget}. A switch draws on endpoint distance; a phase shifter spends path length, even when a full turn returns to its starting phase; and a sensor probes local speed along the same path.

Here we carry this geometry from lumped circuits into continuum electromagnetism and quantum light. From Maxwell's equations we prove that a local absorbing dielectric has an intensive budget set pointwise rather than by volume, while field overlap and internal phase cancellation govern how much of it reaches a far-field port. Extending the law to multiphoton states, we show that neither photon number nor entanglement widens the all-photon-survival frontier, identify every surviving state pair passive optics can build, and establish exact single-photon, multi-trial and cavity-emitter readout and gating limits. Turning from control to measurement, we derive a multimode quantum Fisher information bound weighted by local absorption across the sample, construct a bright squeezed-homodyne readout attaining both flux-limited and dose-limited optima, and show why an ordinary laser at critical coupling saturates resonant sensing.

\section*{Results}

\subsection*{The tuning budget}
\begin{figure*}[!t]
\centering
\includegraphics[width=\textwidth,height=0.62\textheight,keepaspectratio]{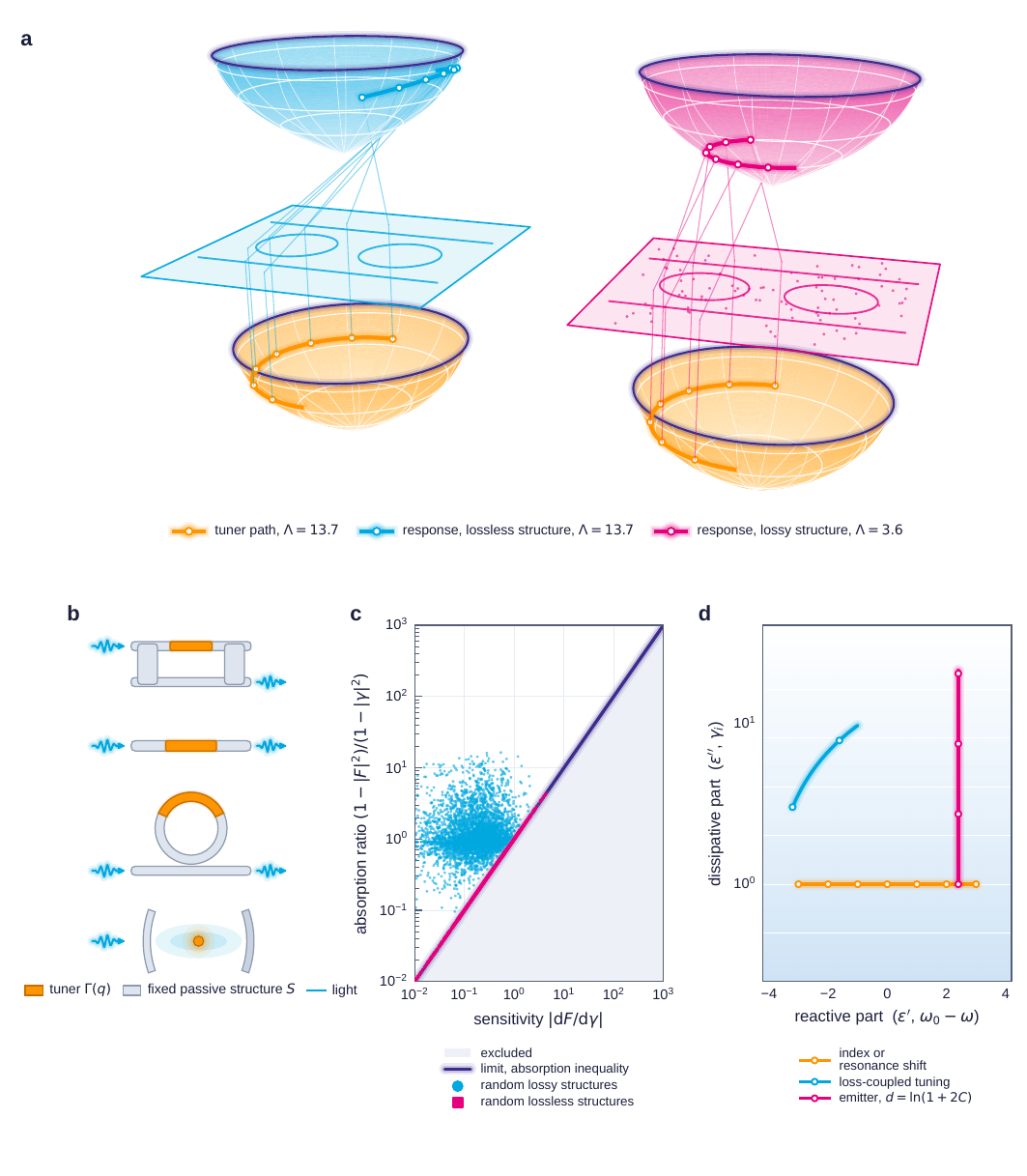}
\caption{\textbf{A tuner inside a passive structure.}
\textbf{a}, The budget surface: each funnel is the disk of passive responses lifted to the height $d(0,\gamma)$, with white rings at $d=1,2,3$. A tuner path (bottom, beads every two units of hyperbolic length, so equal bead spacing means equal length even where the perspective shortens it) is carried through a lossless structure (left), which moves and reshapes it but keeps its length, and through a lossy structure (right), which shortens it.
\textbf{b}, The partition in four platforms: a tunable arm of an interferometer, a tunable section of a waveguide, a tunable arc of a ring resonator and an emitter in a cavity.
\textbf{c}, Absorption inequality, Eq.~\eqref{eq:absorb}: the ratio of the observed-channel deficit $1-|F|^2$ to the bare tuner's deficit $1-|\gamma|^2$, each for unit incident power at its own port versus the sensitivity $|\dd F/\dd\gamma|$, for random passive two-ports around a scalar tuner. Lossless structures lie on the limit; lossy structures lie on or above it. A structure that raises the sensitivity pays for it in loss at the same rate.
\textbf{d}, Tuners in their common half-plane, with a bead every unit of length: an index or resonance shift at constant loss ($\Lambda=6$), loss-coupled tuning, and an emitter with $C=10$, whose two states lie $\ln(1+2C)$ apart.}
\label{fig:concept}
\end{figure*}

Partition a device into a fixed passive structure with scattering operator $S$ ($S^\dagger S\preceq I$) and a tuner $\Gamma(q)$ controlled by $q$ (Fig.~\ref{fig:concept}b). Splitting channels into external ports (e) and tuner ports (t) yields the Redheffer star product\cite{Redheffer1960}
\begin{equation}
F(\Gamma)=S_{\rm ee}+S_{\rm et}\,\Gamma\,(I-S_{\rm tt}\Gamma)^{-1}S_{\rm te}.
\label{eq:F}
\end{equation}
With power-normalized amplitudes, passive responses are contractions filling the unit disk (or the operator unit ball), which carries a natural hyperbolic metric\cite{Harris1979,Franzoni1980}. For a scalar reflection $\gamma$ and impedance $Z$, its line element is
\begin{equation}
\dd\Lambda=\frac{2|\dd\gamma|}{1-|\gamma|^2}=\frac{|\dd Z|}{\Rea Z},
\label{eq:metric}
\end{equation}
with the matrix form given in Methods. Because the denominator measures dissipation, a given displacement counts for more near the lossless edge of the disk.

Passive embedding contracts both path length and endpoint distance\cite{Nadarloo2026}:
\begin{equation}
\dd\Lambda_F\le\dd\Lambda_\Gamma,\qquad d\bigl(F(X),F(Y)\bigr)\le d(X,Y),
\label{eq:law}
\end{equation}
via the factorization $\mathcal V_F=P_\Gamma\,\mathcal V_\Gamma\,Q_\Gamma$ of the normalized motion, where $Q_\Gamma$ carries incident light to the tuner, $P_\Gamma$ returns its change to the observed ports, and passivity enforces $\|P_\Gamma\|,\|Q_\Gamma\|\le1$ (Supplementary Note~3). The available length $\Lambda=\int\dd\Lambda_\Gamma$ is the tuning budget; for norm-one responses, distance and speed are defined as the increasing limits of $rF$ as $r\uparrow1$ (Supplementary Note~1).

Three scalar consequences recur throughout, all independent of reciprocity. First, amplifying sensitivity raises the observed-channel power deficit proportionally (Fig.~\ref{fig:concept}c):
\begin{equation}
1-|F|^2\ \ge\ \Bigl|\frac{\dd F}{\dd\gamma}\Bigr|\,(1-|\gamma|^2).
\label{eq:absorb}
\end{equation}
Second, two settings separated by $d$ constrain any scalar response $t_1,t_2$ through
\begin{equation}
|t_1-t_2|^2\le\sinh^2\frac d2\,(1-|t_1|^2)(1-|t_2|^2),\qquad K=e^d,
\label{eq:two}
\end{equation}
where $K$ is the commutation quality factor\cite{Vendik2000,Kawakami1965} and $\nu=2\sinh(d/2)$ the switching ratio. Third, phase travel $\Phi=\int|\dd\phi|$ of $t=e^{-\ell+i\phi}$ imposes peak and phase-averaged loss floors,
\begin{equation}
\Phi\le\Lambda\sinh\ell_{\max},\qquad \bar\ell\ge\ash(\Phi/\Lambda),
\label{eq:phase}
\end{equation}
both attained when the tuner traces a constant-loss circle read directly (Supplementary Note~4).

\subsection*{A budget that does not grow with volume}
In a distributed dielectric, the excess polarization current $\mathbf J=-i\omega(\varepsilon-\varepsilon_0)\mathbf E$ acts as a multiplication operator on the tuned volume $V$, while Maxwell's equations place the surrounding optics in the passive structure of Eq.~\eqref{eq:F} (Methods). Because a multiplication operator's norm is the essential supremum of its pointwise values, the material budget is strictly local.

\textbf{Theorem 1 (material budget).} \textit{Let a bounded, local, linear isotropic material with uniformly positive absorption in $V$ be tuned inside a well-posed linear passive optical structure, with a piecewise smooth trajectory in $L^\infty(V)$ for path bounds. Every device response obeys}
\begin{equation}
\begin{aligned}
\dd\bar\Lambda_F
 &\le\esssup_{\mathbf r\in V}
 \frac{|\dd\varepsilon(\mathbf r)|}{\varepsilon''(\mathbf r)},\\
\bar d\bigl(F(q_1),F(q_2)\bigr)
 &\le\esssup_{\mathbf r\in V}\,2\ash\\[-0.2em]
 &\quad\biggl(\frac{|\varepsilon(\mathbf r;q_1)-\varepsilon(\mathbf r;q_2)|}
 {2\sqrt{\varepsilon''(\mathbf r;q_1)\,\varepsilon''(\mathbf r;q_2)}}\biggr),
\end{aligned}
\label{eq:material}
\end{equation}
\textit{with the corresponding $3\times3$ tensor form for anisotropic media. The bars denote the attenuated limit of Eq.~\eqref{eq:law}, covering open scatterers whose full scattering norm is unity.}

Applying the same local sweep across a larger volume therefore adds nothing to the budget. Sweeping two identical regions in succession doubles the path budget while leaving their endpoint distance unchanged; a sharp moving interface can jump discontinuously in $L^\infty(V)$, leaving only the endpoint bound valid.

Theorem~1 tests concrete photonic platforms before any structure is chosen. For the gated indium tin oxide pixel of Huang \emph{et al.}\cite{Huang2016} (which measured a half-turn at $1573$~nm and $2.5$~V, while predicting a fivefold interfacial carrier increase over a modeled $0$--$6$~V sweep past oxide breakdown), a synchronous monotone local Drude sweep with fixed effective mass and $\tau=5.6858$~fs gives $\Lambda=11.24$ at $1550$~nm. By Eq.~\eqref{eq:phase}, a full $2\pi$ turn must drop to $34.4\%$ reflectance or below; holding $50\%$ throughout requires at least a $12.7$-fold carrier swing. In carrier-absorption-limited silicon at $1550$~nm\cite{Soref1987}, integrating the Soref--Bennett trajectory over a tenfold density swing gives $\Lambda_e=19.5$ for electrons (a $\pi$-sweep loss floor of $1.40$~dB, or $\ell_\pi\ge0.161$~Np) versus $\Lambda_h=67.5$ for holes between $10^{17}$ and $10^{18}$~cm$^{-3}$ ($0.40$~dB, or $\ell_\pi\ge0.047$~Np); any fixed background absorption lowers these budgets further. For binary switching in pristine $\mathrm{Ge_2Sb_2Te_5}$ (GST) at $1550$~nm\cite{ZhengGST2018}, the endpoint indices give $\nu=20.75$ and a $\pi$-step loss floor of $0.84$~dB regardless of crystallization path (Supplementary Notes~6 and~16; Table~\ref{tab:budgets}).

How much of the material budget reaches a specific detector mode $v$ under illumination $u$ depends on field overlap. Writing $a_2(\mathbf r)$ for the local absorbed-power density at setting~2 and $a_1^{\rm adj}(\mathbf r)$ for the density when mode $v$ illuminates the adjoint system at setting~1,
\[
 |t_2-t_1|\leq\int_V
 \frac{|\varepsilon_2-\varepsilon_1|}{2\sqrt{\varepsilon_1''\varepsilon_2''}}
 \sqrt{a_1^{\rm adj}(\mathbf r)a_2(\mathbf r)}\,\dd^3r ,
\]
extending the reciprocal overlap bound of Zanotto \emph{et al.}\cite{Zanotto2015} to anisotropic media and nonreciprocal surroundings (Supplementary Note~5). Replacing the local material factor by its supremum recovers both the graphene figure of merit $\gamma_M$ and $\gamma_{\rm mat}=\sinh^2(d/2)$\cite{Tamagnone2014,Zanotto2015}.
\begin{table*}[!t]
\centering
\caption{\textbf{Tuning budgets.} $\Lambda$ is the path budget and $\nu=2\sinh(d/2)$ the switching ratio between two states, with $K=e^d$. Approximate optical forms assume $k\ll n$ and a small fractional index swing. Derivations are in Supplementary Notes~6, 8, 11 and 12.}
\label{tab:budgets}
\footnotesize
\begin{tabular}{p{0.40\textwidth}p{0.22\textwidth}p{0.30\textwidth}}
\toprule
Tuning element & Budget $\Lambda$ & Two states\\
\midrule
Any isotropic material & $\int\esssup_V(|\partial_q\varepsilon|/\varepsilon'')\,|\dd q|$ & $\nu^2=\esssup_V |\varepsilon_1-\varepsilon_2|^2/(\varepsilon_1''\varepsilon_2'')$\\
Index tuning at constant $k$ (single synchronous monotone sweep) & $\Delta n/k$ & $\nu\approx\Delta n/k$\\
Pockels effect, synchronous monotone field swing $\Delta E$, coefficient $r$ & $n^3|r|\Delta E/2k$ & $\nu\approx n^3|r|\Delta E/2k$\\
Loss-coupled tuning, $\dd k=\zeta|\dd n|$ (constant $\zeta>0$, monotone index) & $(1+\zeta^{-2})^{1/2}\ln(k_1/k_0)$ & $\nu\approx(1+\zeta^{-2})^{1/2}(k_1-k_0)/\sqrt{k_0k_1}$\\
Phase-change or gated-oxide film & --- & $\nu^2=|\varepsilon_1-\varepsilon_2|^2/\varepsilon_1''\varepsilon_2''$\\
Conducting sheet (graphene), conductivity $\sigma$ & $\int|\dd\sigma|/\Rea\sigma$ & $\nu^2=|\sigma_1-\sigma_2|^2/\Rea\sigma_1\Rea\sigma_2$\\
Optical resonance, shift $\Delta\omega_0$, intrinsic decay $\gamma_i$ & $\Delta\omega_0/\gamma_i$ & $\nu=\Delta\omega_0/\gamma_i$\\
Emitter in a cavity, internal cooperativity $C$ & --- & $K=1+2C$\\
Dispersively coupled qubit, shift $\pm\chi$ & --- & $\nu=2\chi/\gamma_i$\\
\bottomrule
\end{tabular}
\end{table*}

\subsection*{Waveguides and resonances}
\begin{figure}[!t]
\centering
\includegraphics[width=\columnwidth,height=0.38\textheight,keepaspectratio]{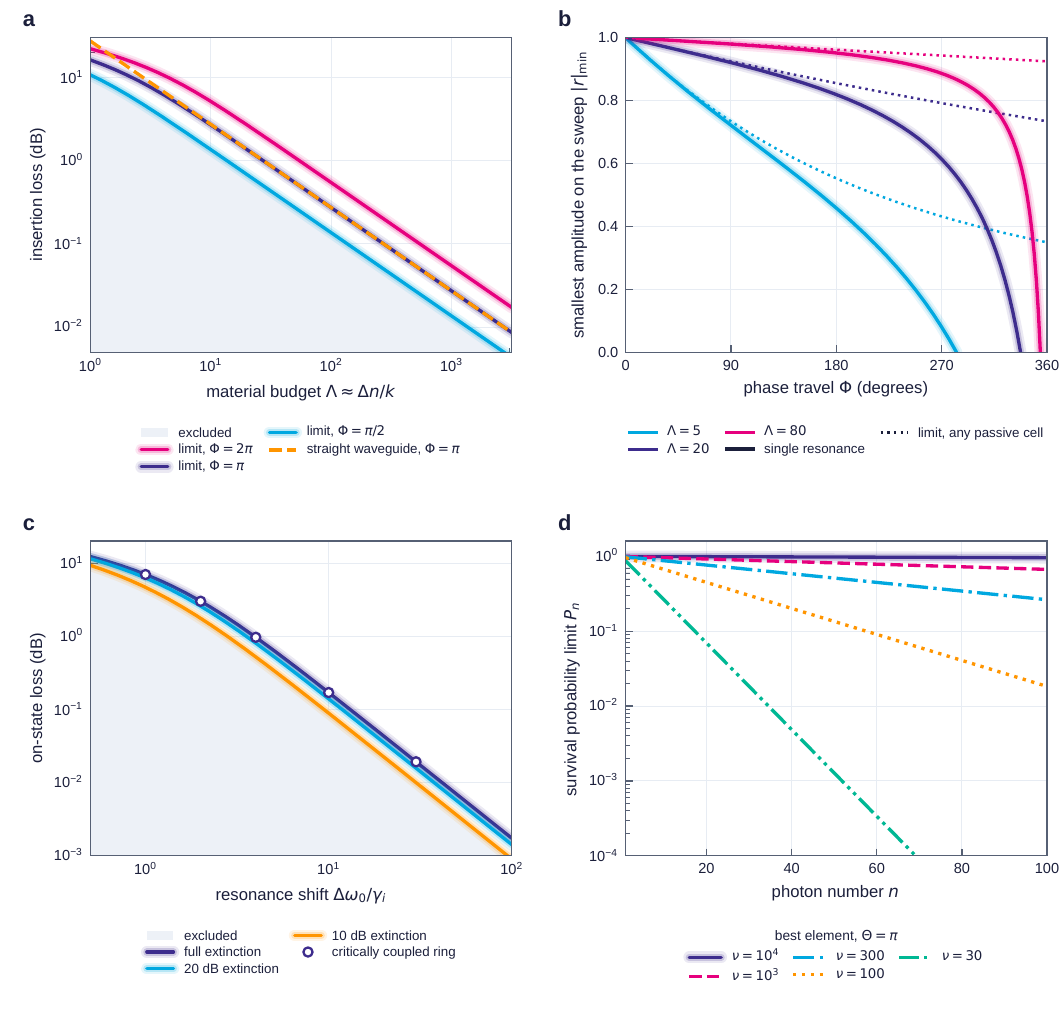}
\caption{\textbf{Photonic limits.}
\textbf{a}, Smallest insertion loss of a phase shifter with phase travel $\Phi$ versus the material budget; the shaded region is excluded for $\Phi\ge\pi/2$. A straight waveguide tuned at constant absorption approaches the $\Phi=\pi$ limit.
\textbf{b}, Smallest amplitude on the sweep versus phase travel of a single-resonance cell, traced by the coupling ratio, for three budgets (solid), and the limit of Eq.~\eqref{eq:phase} for any passive cell (dotted).
\textbf{c}, Smallest on-state loss of a resonant modulator versus the resonance shift in units of the intrinsic field decay rate $\gamma_i$; shading excludes extinction of $10$~dB or more. Circles: critically coupled all-pass rings.
\textbf{d}, Upper bound on the probability that $n$ photons survive a mesh reprogrammed between two unitaries with $\Theta=\pi$, for several switching ratios $\nu$ of its best element.}
\label{fig:phot}
\end{figure}

For a phase shifter sweeping continuously through $\pi$, Eq.~\eqref{eq:phase} sets the peak loss on the sweep:
\begin{equation}
\ell_\pi\ \ge\ \ash(\pi/\Lambda).
\label{eq:pockels}
\end{equation}
Under a synchronous monotone index sweep at constant weak extinction $k$, $\Lambda\simeq\Delta n/k$; for a uniform Pockels medium ($\Delta n\simeq n^3|r|\Delta E/2$), this yields the leading-order floor $\Delta E\sinh\ell_\pi\ge 2\pi k/(n^3|r|)$. Independently biased segments swept sequentially add their path budgets, whereas a binary $\pi$ step between fixed endpoints still obeys $\ell_\pi\ge\ash(2/\nu)\simeq\ash(2k/\Delta n)$ for any drive schedule. A straight waveguide with full mode overlap approaches Eq.~\eqref{eq:pockels} at low loss (Fig.~\ref{fig:phot}a and Supplementary Note~7): resonant or slow-light designs can shrink footprint, but cannot lower the loss floor for a fixed material sweep\cite{Tucker2005,Miller2007}.

A single resonance is itself a tuner. Coupled-mode theory\cite{Haus1984,Fan2003} maps exactly onto a lossless structure carrying the coupling and background scattering, terminated by
\begin{equation}
z=\gamma_i+i(\omega_0-\omega),
\label{eq:z}
\end{equation}
with intrinsic field decay rate $\gamma_i$. A frequency shift $\Delta\omega_0$ spends budget $\Delta\omega_0/\gamma_i$, so full extinction requires an on-state loss of at least $10\log_{10}(1+4\gamma_i^2/\Delta\omega_0^2)$~dB---attained by a critically coupled all-pass ring, which needs $3.93\gamma_i$ ($1.97$ intrinsic power linewidths) for a $1$~dB floor (Fig.~\ref{fig:phot}b,c). Under one affine control on a finite zero-free sweep, $N$ resonances produce fewer than $N$ full phase turns, whereas co-tuning frequency and intrinsic loss enables a constant-amplitude loop\cite{Krasnok2026} that saturates Eq.~\eqref{eq:phase} (Supplementary Note~8).

\subsection*{Programmable meshes}
Reconfiguring a programmable interferometer\cite{Reck1994,Clements2016,Harris2018} between $X=\rho U_0$ and $Y=\rho U_1$ at uniform transmission $\rho=e^{-\ell}$ covers a hyperbolic distance $2\ash[\sin(\Theta/2)/\sinh\ell]$, where $\Theta=\max_j|\arg\lambda_j(U_0^\dagger U_1)|$ is the largest principal eigenphase. Because independent mesh elements form a block-diagonal tuner whose distance is the largest element distance $d_{\rm e}$,
\begin{equation}
\sinh\ell\ \ge\ \frac{\sin(\Theta/2)}{\sinh(d_{\rm e}/2)}.
\label{eq:mesh}
\end{equation}
Balanced loss preserves the unitary up to a scalar factor\cite{Clements2016}, and Eq.~\eqref{eq:mesh} sets its floor; all $n$ photons survive with probability at most $(\sqrt{1+x^2}-x)^{2n}$, with $x=\sin(\Theta/2)/\sinh(d_{\rm e}/2)$ (Fig.~\ref{fig:phot}d). If global phase is free, $\sin(\Theta/2)$ is minimized over it; Supplementary Note~9 treats nonuniform loss.

\subsection*{Many photons}
Postselection can sharpen the distinguishability of two photonic outputs at the price of heralding probability. With unobserved loss inputs in vacuum, passive linear optics maps an $n$-photon input onto the all-photon-survival branch via the symmetric tensor power of the single-photon response\cite{GoughZhang2015}, a holomorphic map into the closed unit ball\cite{Harris1979,Franzoni1980}.

\textbf{Theorem 2 (many photons).} \textit{Let $n$ photons in any pure input state, including states entangled with lossless bypass ancillas, traverse passive linear optics containing a linear tuner, and let $x(X)$ be the output component with all $n$ photons in observed modes. Then $\bar d\bigl(x(X),x(Y)\bigr)\le d(X,Y)$ for every pair of tuner settings.}

\begin{figure}[!t]
\centering
\includegraphics[width=\columnwidth,height=0.38\textheight,keepaspectratio]{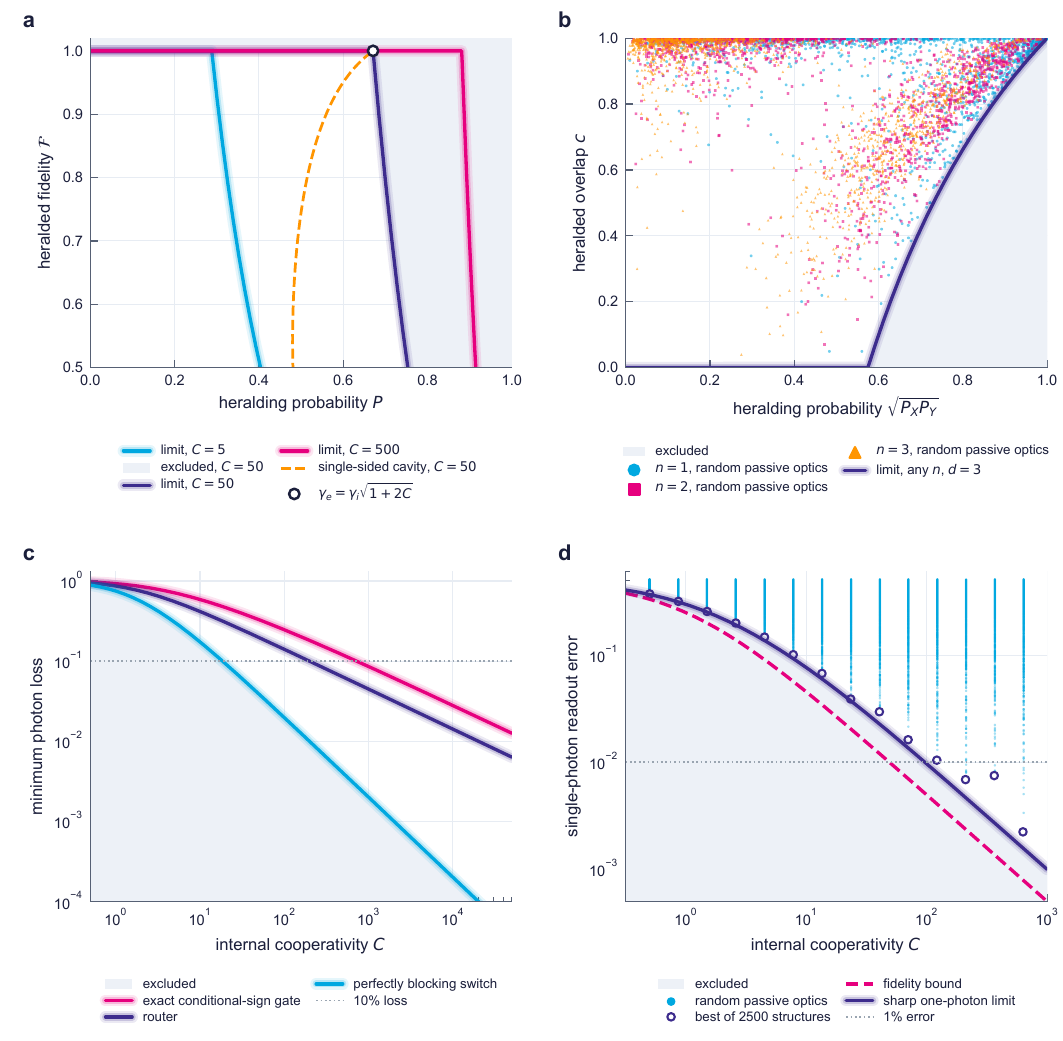}
\caption{\textbf{Many photons and emitters.}
\textbf{a}, Heralded process fidelity of the phase flip on the emitter conditioned on detecting the photon versus heralding probability (Eq.~\eqref{eq:gate}) for three internal cooperativities; dashed: single-sided cavity swept in outcoupling at $C=50$, which touches the limit at $\gamma_e=\gamma_i\sqrt{1+2C}$ (circle).
\textbf{b}, Heralded overlap versus heralding probability for two tuner states a distance $d=3$ apart (Eq.~\eqref{eq:herald}). Dots: random passive linear optics with $n=1$, $2$ and $3$ photons in random input states, including an ancilla mode that bypasses the device. The excluded region does not depend on $n$. The plotted boundary is the form of Eq.~\eqref{eq:herald} weakened by $(1-P_X)(1-P_Y)\le(1-\sqrt{P_XP_Y})^2$, which depends only on $\sqrt{P_XP_Y}$.
\textbf{c}, Smallest photon loss of an exact conditional-sign gate, a router and a perfectly blocking switch built on one emitter, versus internal cooperativity.
\textbf{d}, Error of reading the state of an emitter with a single photon versus internal cooperativity: sharp limit (Supplementary Note~13), the fidelity bound of Eq.~\eqref{eq:onephoton}, and $2500$ random passive structures at each $C$, lossless and lossy, with two or three output modes (dots; circles mark the best of each set).}
\label{fig:q}
\end{figure}

Writing $P_X,P_Y$ for the heralding probabilities and $c$ for the normalized overlap (or root fidelity for mixed inputs, by purification; Supplementary Note~10) yields
\begin{equation}
1-c\sqrt{P_XP_Y}\ \le\ \cosh\frac d2\,\bigl[(1-P_X)(1-P_Y)\bigr]^{1/2}.
\label{eq:herald}
\end{equation}
This allowed region is the same for one photon and for many (Fig.~\ref{fig:q}b): photon number, entanglement and multiphoton interference cannot widen it. For one photon through scalar transparencies, Eq.~\eqref{eq:herald} recovers the bound of Mitchison and Massar\cite{MitchisonMassar2001}. The bound also admits a full converse: with unrestricted passive access to a finite-dimensional tuner, splitting a fixed reference amplitude against a matched sensing arm realizes every allowed vector pair and every nonzero triple $(P_X,P_Y,c)$, extending to $n>1$ by placing $n-1$ spectator photons in a bypass mode (Supplementary Note~10).

\subsection*{An emitter is a two-state tuner}
In the monochromatic single-excitation regime, a cavity-coupled emitter with one coupled and one uncoupled long-lived state (as in an atomic $\Lambda$ system, quantum dot or colour centre\cite{GardinerCollett1985,ReisererRempe2015,Lodahl2015,Bhaskar2020}) acts as a linear two-state tuner. Eliminating the emitter coherence leaves a lossless cavity structure terminated by $z_g=\gamma_i+i(\omega_c-\omega)+g^2/[\gamma_a+i(\omega_a-\omega)]$ or $z_u=\gamma_i+i(\omega_c-\omega)$. On resonance both impedances are real, fixing the hyperbolic separation by the internal cooperativity $C$\cite{Goto2019} alone:
\begin{equation}
K=1+2C,\qquad d=\ln(1+2C),\qquad C=\frac{g^2}{2\gamma_i\gamma_a},
\label{eq:K}
\end{equation}
independent of the external outcoupling $\gamma_e$, which belongs to the fixed optics (Supplementary Note~11).

Equation~\eqref{eq:K} converts cooperativity directly into sharp device frontiers. Detecting the reflected photon in one elastic mode heralds $\mathrm{diag}(r_u,r_g)$ on the emitter\cite{DuanKimble2004,Reiserer2014,Tiecke2014,Hacker2016}, whose process fidelity $\mathcal F$ relative to a conditional sign and heralding probability $P=(|r_u|^2+|r_g|^2)/2$ obey
\begin{equation}
\mathcal F\ \le\ \min\Bigl\{1,\ \frac{C^2}{1+2C}\,\frac{(1-P)^2}{4P}\Bigr\},
\label{eq:gate}
\end{equation}
with every point on the boundary attainable (Fig.~\ref{fig:q}a). An exact phase flip succeeds with probability at most $P_*=[(\sqrt{1+2C}-1)/(\sqrt{1+2C}+1)]^2$, reached by a single-sided cavity at $\gamma_e=\gamma_i\sqrt{1+2C}$---the same coupling optimal for adiabatic Raman photon generation without repumping\cite{Goto2019} (where the model efficiency equals $\tfrac12|r_u-r_g|\le\tanh(d/4)$) and long-pulse gates\cite{Utsugi2025} (echoing cooperativity-only memory limits\cite{Gorshkov2007}). When the photon survives as a qubit with a reference polarization, $P_*$ still bounds an exact controlled-$Z$ gate, while the full fidelity frontier depends on whether local phase corrections are allowed (Supplementary Note~11). Likewise, a one-emitter router\cite{Shomroni2014,Hoi2011,Chang2007} loses at least $\sqrt{1+2C}/(1+C)$ of incident photons (Fig.~\ref{fig:q}c).

In dispersive readout, a qubit shifting its resonator by $\pm\chi$ gives $\sinh(d/2)=\chi/\gamma_i$ and maximum half-separation $\tanh(d/4)=\chi/(\gamma_i+\sqrt{\gamma_i^2+\chi^2})$, attained at $\gamma_e=(\chi^2+\gamma_i^2)^{1/2}$---reducing to the standard $\gamma_e=\chi$ as $\gamma_i\to0$\cite{Blais2021} (Supplementary Note~12).

\subsection*{Reading a tuner with light}
Running the same geometry in reverse asks how accurately light can read a tuner. Let $\bar N$ be the mean number of photons entering the device, possibly entangled with bypass modes and measured jointly with them. Over $R$ independent trials, the quantum Fisher information $F_Q$ bounds any locally unbiased estimate by $\delta q\ge1/\sqrt{RF_Q}$\cite{Helstrom1976,BraunsteinCaves1994}.

\textbf{Theorem 3 (metrology of a tuner).} \textit{For a fixed passive linear structure containing a differentiable linear tuner with budget rate $\partial_q\Lambda\ge0$, let $T(q)$ ($\|T\|<1$) be the transfer matrix between finitely many probe and observed modes with vacuum on all other inputs. Then}
\begin{equation}
F_Q\ \le\ 4\bar N\,\bigl\|(I-TT^\dagger)^{-1/2}\,\partial_qT\bigr\|^2\ \le\ \bar N\,(\partial_q\Lambda)^2 .
\label{eq:qfi}
\end{equation}
\textit{Over abstract passive embeddings and probes at fixed $q_0$, the supremum of $F_Q/\bar N$ equals $(\partial_q\Lambda)^2$, attained by a matched coherent probe whenever the normalized tuner derivative attains its norm (as in finite dimensions) and approached arbitrarily closely otherwise.} Only photons entering the device count in $\bar N$; the homodyne local oscillator acts outside it.

The first inequality bounds a fixed instrument via unitary dilation of its loss channels (Methods and Supplementary Note~13). For one mode ($T=\sqrt{\eta}\,e^{i\theta}$), it reproduces the correlated phase-and-loss ceiling of Birchall \emph{et al.}\cite{Birchall2020} along with pure-phase\cite{Escher2011,DemkowiczDobrzanski2012} and pure-loss\cite{MonrasParis2007,Nair2018} limits. The multimode coefficient $4\|W\|$ (with $W=\partial_q T^\dagger(I-TT^\dagger)^{-1}\partial_q T$) is saturable in the bright-probe limit: a displacement carries the signal, while squeezing the mapped input quadrature suppresses probe-port noise until loss-induced vacuum noise dominates the homodyne readout, using a vanishing share of photons (Supplementary Note~13).

\begin{figure}[!t]
\centering
\includegraphics[width=\columnwidth,height=0.38\textheight,keepaspectratio]{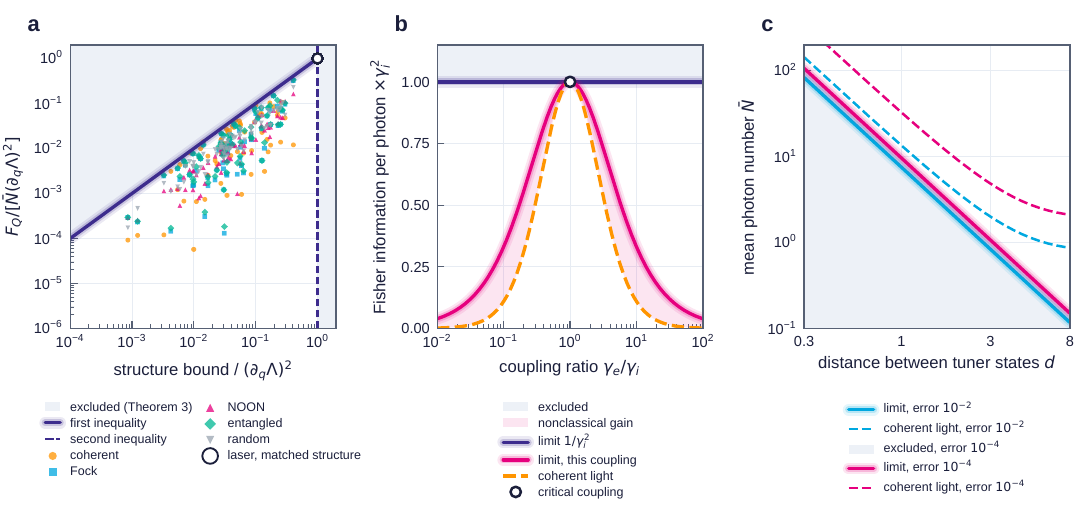}
\caption{\textbf{Reading a tuner with light.}
\textbf{a}, Both inequalities of Theorem~3 for random passive structures probed by coherent light and by Fock, NOON, ancilla-entangled and random multiphoton states, with the quantum Fisher information computed exactly. Horizontal axis: the structure-dependent first bound per photon; vertical axis: the quantum Fisher information per photon; both in units of the squared budget rate $(\partial_q\Lambda)^2$. No probe enters the excluded regions, and coherent light through the structure that matches the tuner (circle) reaches both bounds.
\textbf{b}, Quantum Fisher information per photon about a resonance frequency, in units of $1/\gamma_i^2$, versus the coupling ratio of a single-sided resonator: the limit of Theorem~3, the limit at each coupling for any probe state, and coherent light, which reaches the absolute limit at critical coupling.
\textbf{c}, Mean incident photon number for distinguishing the two settings of a linear tuner at equal priors, for error $10^{-2}$ and $10^{-4}$. The lower bound follows from Eq.~\eqref{eq:readout}. The coherent-state curves use the best passive placement and the optimal binary measurement. Emitter readout with one photon is shown separately in Fig.~\ref{fig:q}d.}
\label{fig:metro}
\end{figure}

The second inequality lets the surrounding optics vary: $(\partial_q\Lambda)^2$ is the tuner-only ceiling, reached locally by matching $t(q_0)=0$ while preserving slope (Fig.~\ref{fig:metro}a). Where photons are absorbed matters just as much as how many are lost. Letting $\dd\bar N_{\rm abs}(\mathbf r)$ count probe photons absorbed locally in an isotropic medium, the same energy balance gives
\[
 F_Q\leq\int_V
 \frac{|\partial_q\varepsilon(\mathbf r)|^2}{[\varepsilon''(\mathbf r)]^2}\,
 \dd\bar N_{\rm abs}(\mathbf r),
\]
extending the scalar absorbed-photon bound of Mitchison, Massar and Pironio\cite{MitchisonMassarPironio2002} to spatially varying, multimode and anisotropic media (Supplementary Note~13). If $u^\dagger H u$ is the power fraction absorbed in a damage-limited sample (including untuned absorbing regions), the optimal bright-probe information per absorbed photon is $4\max_{u^\dagger Hu>0}(u^\dagger Wu)/(u^\dagger H u)$, likewise approached by squeezed homodyne detection. Collection loss alone can split the two optima, making the best dose-limited wavefront distinct from the best flux-limited wavefront (Supplementary Notes~13 and~16).

Inserting the budgets of Table~\ref{tab:budgets} produces direct sensing ceilings. When the measurand shifts only a resonance frequency at fixed $\gamma_i$, coupling and background, $\partial_q\Lambda=|\partial_q\omega_0|/\gamma_i$ gives
\begin{equation}
\delta\omega_0\ \ge\ \frac{\gamma_i}{\sqrt{R\bar N}},\qquad\frac{\delta\omega_0}{\omega_0}\ \ge\ \frac{1}{2Q_i\sqrt{R\bar N}},
\label{eq:sense}
\end{equation}
with $Q_i=\omega_0/(2\gamma_i)$. For a single-sided cavity at coupling ratio $\beta=\gamma_e/\gamma_i$, the maximum nonclassical gain over coherent light is $(1+\beta)^2/(4\beta)$, vanishing identically at critical coupling ($\beta=1$), where an ordinary laser hits Eq.~\eqref{eq:sense} (Fig.~\ref{fig:metro}b). Likewise, the critically coupled ring of Belsley \emph{et al.}\cite{Belsley2022} saturates the absorption limit for its round-trip transmission (Supplementary Note~15).

For a distributed material sensor, Theorem~1 supplies $\esssup_V|\partial_q\varepsilon|/\varepsilon''$. Placing a uniform dielectric film a quarter wavelength in front of a mirror (an electric-field antinode) and matching its reflection to zero at the operating point gives an exact Maxwell diagnostic:
\[
 \frac{F_Q}{\bar N(|\partial_q\varepsilon|/\varepsilon'')^2}
 =\eta_V^2\,\frac{|\int_0^L E(z)^2\,\dd z|^2}
                     {(\int_0^L |E(z)|^2\,\dd z)^2},
\]
where $\eta_V$ is the power fraction absorbed in the film. While absorbed powers add everywhere, reflected field perturbations add with their complex phases and can partly cancel. An optically thin film approaches a uniform field phase, approaching the material ceiling as mirror loss becomes negligible beside film absorption and matching bandwidth narrows (Supplementary Note~5).

Integrating the purification speed along a tuner geodesic bounds two-state readout at equal priors (Fig.~\ref{fig:metro}c): the Bures angle obeys $A\le\sqrt{\bar N}d/2$, giving
\begingroup\small
\begin{equation}
P_{\rm err}\ \ge\ \frac12\bigl[1-\sin\bigl(\sqrt{\bar N}\,d/2\bigr)\bigr],\qquad \sqrt{\bar N}\,d\le\pi,
\label{eq:readout}
\end{equation}
\endgroup
so error $\epsilon<1/2$ requires $\bar N\ge[2\arcsin(1-2\epsilon)/d]^2$ (for dispersive readout, $d=2\ash(\chi/\gamma_i)$, this lower bound saturates at $\pi^2/[4\ash^2(\chi/\gamma_i)]\simeq\pi^2\gamma_i^2/(4\chi^2)$ as $\epsilon\to0$, where Eq.~\eqref{eq:readout} turns vacuous without implying zero error at finite energy). For a single photon in total across probe and bypass modes, vacuum-branch loss tightens Eq.~\eqref{eq:readout} via Eq.~\eqref{eq:herald} to
\begin{equation}
P_{\rm err}\ \ge\ \frac12\Bigl(1-\tanh\frac d2\Bigr)=\frac1{1+K}\qquad\text{(one photon)},
\label{eq:onephoton}
\end{equation}
and yields the exact scalar optimum over all passive embeddings and measurements,
\begingroup\footnotesize
\[
 P_{\rm err,opt}^{(1)}=\tfrac12[1-D_*(d)],\qquad D_*(d)=\max_{u\geq0}\{\tanh^2(u+d/2)-\tanh^2u\}.
\]
\endgroup
Direct photon counting reaches $P_{\rm err,opt}^{(1)}$ when both reflections lie on one ray at maximum count contrast---requiring an \emph{undercoupled} cavity ($\gamma_e/\gamma_i=0.771$ at $C=10$, error $7.67\%$; $1\%$ error requires $C\ge96.6$; Fig.~\ref{fig:q}d). For $m$ independent predetermined one-photon trials, matching one setting to zero instead maximizes the asymptotic error exponent even under joint measurement:
\[
 -\lim_{m\to\infty}m^{-1}\ln P_{\rm err,opt}^{(m)}
       =2\ln\cosh(d/2),
\]
provided the emitter relaxes between interrogations and uncollected atomic radiation remains unobserved (Supplementary Note~13).

\section*{Discussion}
A reflection zero exposes the duality running through this work. For a bright phase shifter, sweeping past a zero is a tax set by the material trajectory; in the gated oxide model, the carrier swing and scattering time already exclude a full turn at half reflectance, and no sharper resonance can manufacture missing budget. For a sensor, sitting directly on that same zero turns a minute perturbation into a returning field that homodyne detection reads at the quantum limit.

For a cavity-coupled emitter, the endpoints set the reach through $d=\ln(1+2C)$, yet optical design chooses how to spend it: the same cavity requires three distinct external couplings for an exact heralded phase flip ($\gamma_e/\gamma_i=\sqrt{1+2C}$), optimal single-photon elastic counting (undercoupled, $\gamma_e/\gamma_i<1$) and optimal multi-trial discrimination ($\gamma_e/\gamma_i=1$). Table~\ref{tab:prior} places earlier single-platform bounds within this geometry; Supplementary Note~16 compiles concrete quantitative predictions across gated oxides, silicon free-carrier modulators, phase-change films, cavity-QED interfaces and tabletop wavefront-splitting experiments, and Supplementary Note~17 serves as a closed-form design reference.

\begin{table*}[!t]
\centering
\caption{\textbf{Earlier limits in the tuning-budget framework.} Each result was derived separately in its own field; the right column shows where it sits in the present framework. Derivations are in Supplementary Notes~3, 4, 6, 8--13 and 15.}
\label{tab:prior}
\footnotesize
\begin{tabular}{>{\raggedright\arraybackslash}p{0.17\textwidth}>{\raggedright\arraybackslash}p{0.36\textwidth}>{\raggedright\arraybackslash}p{0.39\textwidth}}
\toprule
Field & Earlier result & In this framework\\
\midrule
Microwave circuits & Reconfiguration law; commutation quality factor and Kawakami's invariant of switches\cite{Nadarloo2026,Vendik2000,Kawakami1965} & the law itself, carried to fields, resonances and photons; $K=e^d$, invariant $\tanh(d/2)$\\
Graphene modulators & two-conductivity bound $\gamma_M$ for any passive structure\cite{Tamagnone2014} & two-state inequality with $\gamma_M=\sinh^2(d/2)$; for amplitude modulators the phase is discarded\\
Material actuators & pointwise figure of merit $\gamma_{\rm mat}$ and multiport complex two-state bound\cite{Zanotto2015} & continuum two-state bound; the new result is the tensor-valued material trajectory, Theorem~1\\
Absorption-free discrimination & scalar one-photon survival--overlap inequality\cite{MitchisonMassar2001} & one-photon antecedent of the heralding bound; multimode converse and $n$-photon extension, Theorem~2\\
Absorbed-photon discrimination & scalar absorbed-photon bound for two transparencies\cite{MitchisonMassarPironio2002} & local information bound weighted by absorption in each region, Theorem~3\\
Lossy quantum metrology & single-mode bound for correlated phase and loss\cite{Birchall2020}; lossy phase and loss estimation\cite{Escher2011,DemkowiczDobrzanski2012,MonrasParis2007,Nair2018} & scalar first form of Theorem~3; the special cases $\partial\eta=0$ and $\partial\theta=0$\\
Resonant sensing & critically coupled ring beats single-pass quantum probes in absorption sensing\cite{Belsley2022} & sharp optimum for a fixed roundtrip transmission, Theorem~3\\
Wavefront sensing & optimal wavefronts from $\partial S^\dagger\partial S$\cite{Bouchet2021}; Fisher-information sources and sinks\cite{Hupfl2024} & largest eigenvalue and net information bounded by the budget\\
Cavity photon sources & adiabatic source limit without repumping and optimum coupling $\gamma_e=\gamma_i\sqrt{1+2C}$\cite{Goto2019} & within their model the efficiency equals $\frac12|r_u-r_g|$, and the limit is the largest separation of two states $\ln(1+2C)$ apart\\
Atom--photon gates & same optimum coupling, long-pulse limit\cite{Utsugi2025} & exact conditional-sign corner, Eq.~\eqref{eq:gate}\\
Dispersive readout & $\gamma_e=\chi$\cite{Blais2021} & $\gamma_i\to0$ limit of $\gamma_e=(\chi^2+\gamma_i^2)^{1/2}$\\
Resonant phase control & pole--zero winding at constant amplitude\cite{Krasnok2026} & optimal trajectory, $\Lambda=2\pi/\sinh\ell$\\
Programmable meshes & balanced loss preserves the unitary\cite{Clements2016} & the common loss required, Eq.~\eqref{eq:mesh}\\
\bottomrule
\end{tabular}
\end{table*}

These limits hold frequency by frequency for fixed passive linear optics, complementing volume-dependent scattering bounds\cite{MillerOD2016,KuangMiller2020,Shim2024} and prototype-specific metasurface bounds\cite{DelHougne2026b,DelHougne2026,DelHougne2026c}; footprint, bandwidth, switching energy, gain and emitter saturation impose additional constraints. Within passive linear optics, the material trajectory sets the ceiling before a single geometry is drawn, while the fields entering and returning from each region decide how much of it an experiment can use. What light can change and what light can reveal are governed by the same geometry.

\section*{Methods}
\paragraph*{Conventions.} Fields vary as $e^{-i\omega t}$, so absorbing media have $\varepsilon''>0$ and decay rates are field rates. Changing to $e^{j\omega t}$ conjugates every response and preserves every distance. Losses are in nepers, $\ell=-\ln|t|$, and include power absorbed, reflected or routed to unobserved channels.

\paragraph*{Passive structures and the reconfiguration law.} Structures are bounded operators on Hilbert spaces of external and tuner channels with $S^\dagger S\preceq I$. For a strictly passive tuner the Neumann series gives $(I-S_{\rm tt}\Gamma)^{-1}$, and Eq.~\eqref{eq:F} is a holomorphic contraction-valued function of $\Gamma$. With defects $D_X=(I-X^\dagger X)^{1/2}$,
the normalized motion is
$\mathcal V_X=D_{X^\dagger}^{-1}\dd X\,D_X^{-1}$
and $\dd\Lambda_X=2\|\mathcal V_X\|$,
the infinitesimal Carath\'eodory metric of the
operator ball\cite{Harris1979,Franzoni1980}.
Its contraction under passive termination is
an operator form of the Schwarz--Pick
principle\cite{Pick1916}. The proof of Eq.~\eqref{eq:law} uses the finite-difference identity $F(Y)-F(X)=S_{\rm et}(I-YS_{\rm tt})^{-1}(Y-X)(I-S_{\rm tt}X)^{-1}S_{\rm te}$ and the energy balances obtained by applying passivity to the structure and to its adjoint; it follows ref.~\cite{Nadarloo2026} and is given in full in Supplementary Note~3. Lossless directions of a response are independent of the tuner, by the maximum modulus principle applied to $\langle v,T(\Gamma)u\rangle$, and distances to responses of norm one are defined as limits under a uniform output attenuator $r\uparrow1$, which are nondecreasing in $r$ (Supplementary Note~1). Two-state bounds are attained by lossless two-ports, which realize every automorphism of the disk, combined with matched attenuators (Supplementary Note~4).

\paragraph*{Maxwell representation.} For Theorem~1 (Supplementary Note~5) the background with impressed currents in $V$ is described by bounded operators from incident amplitudes and currents to outgoing amplitudes and fields, with passivity expressed as a power balance; for a vacuum background the field operator is the electric volume-integral operator, bounded on $L^2(V;\mathbb C^3)$\cite{Costabel2010}. Waves $a_{\rm t}=(\sqrt G\mathbf E+\mathbf J/\sqrt G)/(2\sqrt2)$ and $b_{\rm t}=(\sqrt G\mathbf E-\mathbf J/\sqrt G)/(2\sqrt2)$ at the tuned region turn the background into a contraction and the material into the tuner $\Gamma=(G-Y)(G+Y)^{-1}$ with $Y=-i\omega(\varepsilon-\varepsilon_0)$. A polar-decomposition argument shows that the line element of $\Gamma$ is $\|(\Rea Y)^{-1/2}\dd Y(\Rea Y)^{-1/2}\|$, independent of $G$, and the norm of a multiplication operator is the essential supremum of its pointwise values.

\paragraph*{Resonances and meshes.} Single-mode coupled-mode theory is rewritten as a lossless structure terminated by Eq.~\eqref{eq:z}; the number of resonances needed for a given phase travel follows from the degree of the response as a rational function of the control (Supplementary Note~8). Mesh distances at uniform loss reduce to an eigenvalue problem for $U_0^\dagger U_1$ (Supplementary Note~9).

\paragraph*{Many photons.} Creation operators transform linearly under passive optics, and the branch with all $n$ photons in observed modes has amplitude $\mathrm{Sym}^n(F\oplus I)\psi$. Since $\|F\oplus I\|=\max\{\|F\|,1\}=1$ and the norm of a tensor power is the power of the norm, this amplitude lies in the closed unit ball, and the attenuated-limit lemma gives Theorem~2 (Supplementary Note~10).

\paragraph*{Emitters.} The single-excitation input--output equations of a cavity with an emitter are solved in steady state to give $z_g$ and $z_u$ (Supplementary Note~11). The gate frontier follows from Eq.~\eqref{eq:two} by maximizing over amplitudes at fixed heralding probability, and its attainment from the two-point construction of Supplementary Note~4.

\paragraph*{Quantum metrology.} The structure with vacuum in every unobserved input acts on the observed modes as a pure-loss channel fixed by $T$, purified by a unitary dilation whose environment block is the defect $(I-T^\dagger T)^{1/2}$. The quantum Fisher information of the observed output is at most that of any purification\cite{Escher2011}; for the second quantization of a one-photon unitary family $V(q)$ acting on the probe and vacuum environment modes it equals $4[\mathrm{Var}(\hat a^\dagger M_{aa}\hat a)+\langle\hat a^\dagger M_{ea}^\dagger M_{ea}\hat a\rangle]$ with $M=iV^\dagger\partial_qV$. A $q$-dependent rotation of the environment sets $M_{aa}=0$ and leaves $M_{ea}^\dagger M_{ea}=\partial T^\dagger(I-TT^\dagger)^{-1}\partial T$, which gives the first inequality of Eq.~\eqref{eq:qfi}; the factorization $(I-TT^\dagger)^{-1/2}\partial T=\mathcal V_TD_T$ and Eq.~\eqref{eq:law} give the second. The readout bound follows from the length of a smooth purification along the tuner geodesic, including at points where the output changes rank, together with the Fuchs--van de Graaf inequality\cite{FuchsvandeGraaf1999}. For one photon the two outputs are block diagonal in photon number, their root fidelity is $\sqrt{(1-P_X)(1-P_Y)}+c\sqrt{P_XP_Y}$, and Eq.~\eqref{eq:herald} bounds it below by $\sech(d/2)$, which gives Eq.~\eqref{eq:onephoton} (Supplementary Note~13).

\paragraph*{Numerical checks.} Supplementary Note~16 reports the numerical checks in Python with NumPy and SciPy. They compare the specified closed forms with direct evaluation, test the listed inequalities on random passive structures, and compare Theorem~3 with the exact quantum Fisher information of Fock, NOON, entangled and random multiphoton probes, computed from the symmetric logarithmic derivative of the reduced output state in the Fock basis. No instance violated a bound, Fock probes approached the first inequality of Eq.~\eqref{eq:qfi} to within $10^{-4}$, and the tested attaining constructions reached their bounds to rounding accuracy (Supplementary Note~16).

\section*{Declarations}

\subsection*{Availability of data and materials}
All results are analytical and are derived in full in
the main text and the Supplementary Information.

\subsection*{Code availability}
The Python scripts used for numerical verification
and figure generation are available from the
corresponding author upon reasonable request.

\subsection*{Competing interests}
The authors declare that they have no competing interests.

\subsection*{Funding}
The authors received no external funding for this work.

\subsection*{Authors' contributions}
A.N. conceived the study, developed the theoretical
framework, and carried out the derivations and numerical
analyses. M.G.A. contributed to the analysis and
interpretation of the results. Both authors contributed
to the preparation of the manuscript.

\subsection*{Acknowledgements}
Not applicable.

\end{document}


\begin{center}
{\Large\bfseries Supplementary Information}\\[6pt]
{\large The Tuning Budget of Light}\\[6pt]
Ali~Nadarloo, Mohammadreza~Gholami~Ahangaran
\end{center}

\tableofcontents
\bigskip

\noindent\textbf{How this document is organized.} Supplementary Notes 1--4 set out the framework: passive structures and tuners, the hyperbolic geometry of responses, the reconfiguration law of ref.~\cite{Nadarloo2026} with a complete proof in the operator form used here, and the distance identities, two-state inequalities and attainment constructions that the device results draw on. Notes 5--9 treat materials and light: the Maxwell representation of a tunable material (Theorem~1 of the main text), material budgets, waveguides, resonances and programmable meshes. Notes 10--13 treat quantum light: many photons (Theorem~2), emitters in cavities, dispersive readout and the quantum metrology of a tuner (Theorem~3). Note~14 states the scope, Note~15 compares every result with prior work, Note~16 collects quantitative experimental predictions across photonic platforms alongside the numerical checks, and Note~17 gathers every closed-form limit in a design reference. Each result is stated as a lemma, proposition or theorem and followed by its proof.

\medskip
\noindent\textbf{Conventions.} Fields vary as $e^{-i\omega t}$, so absorbing media have $\varepsilon''>0$ and $k>0$. Changing to $e^{j\omega t}$ replaces every reflection coefficient and impedance by its complex conjugate; since $|\bar x-\bar y|=|x-y|$ and $|1-\overline{\bar xy}|=|1-x\bar y|$, conjugation preserves every distance defined below. Amplitudes are power-normalized: $|a|^2$ is the power, or the photon flux, carried by a wave of amplitude $a$. Decay rates $\gamma_i$ (intrinsic), $\gamma_e$ (external) and $\gamma_a$ (emitter coherence) are field (amplitude) rates; energy rates are twice as large. Losses $\ell=-\ln|t|$ are in nepers; $20\log_{10}e=8.686$ converts them to decibels. Operator norms are spectral norms, $X\preceq Y$ means that $Y-X$ is positive semidefinite, and $\D=\{z\in\mathbb C:|z|<1\}$. Equation, figure and table numbers without a prefix refer to the main text.

\note{Supplementary Note 1. Passive structures, tuners and the terminated response}

\paragraph{Power-normalized waves.} Every channel of a structure---a guided mode, a free-space mode, a polarization or a port---carries an incoming amplitude $a$ and an outgoing amplitude $b$, normalized so that $|a|^2-|b|^2$ is the power, or photon flux, delivered into the structure through that channel. For a structure with $b=Sa$ the delivered power is
\begin{equation}
P=\|a\|^2-\|Sa\|^2=a^\dagger(I-S^\dagger S)a .
\end{equation}
\emph{Passive} means $P\ge0$ for every excitation, i.e.\ $S^\dagger S\preceq I$; equivalently the largest singular value obeys $\|S\|_2\le1$, and $S$ is a contraction \cite{Youla1959}. \emph{Lossless} means $S^\dagger S=I$. \emph{Strictly passive} means $\|S\|_2<1$: every excitation loses some power. Reciprocity ($S=S^{\mathsf T}$) is never needed below.

\begin{definition}[Passive structure, tuner]\label{def:passive}
Let $H_{\rm e}$ (external channels) and $H_{\rm t}$ (tuner channels) be complex Hilbert spaces of finite or countably infinite dimension. A \emph{passive structure} is a bounded operator $S$ on $H_{\rm e}\oplus H_{\rm t}$ with $S^\dagger S\preceq I$, i.e.\ $\|Sa\|\le\|a\|$ for every incident wave $a$. We write
\begin{equation}
S=\begin{bmatrix}\See&\Set\\ \Ste&\Stt\end{bmatrix},\qquad
\begin{bmatrix}b_{\rm e}\\ b_{\rm t}\end{bmatrix}=S\begin{bmatrix}a_{\rm e}\\ a_{\rm t}\end{bmatrix},\qquad a_{\rm t}=\Gamma b_{\rm t},
\label{eq:part}
\end{equation}
with $a$ the waves entering the structure and $b$ the waves leaving it. A \emph{tuner} is a family $\Gamma(q)\in B(H_{\rm t})$ indexed by a control $q$; the wave $b_{\rm t}$ leaves the structure, strikes the tuner and returns as $a_{\rm t}$. The tuner is \emph{strictly passive} if $\|\Gamma\|<1$. We write $B_{\rm t}=\{\Gamma\in B(H_{\rm t}):\|\Gamma\|<1\}$.
\end{definition}

The condition $S^\dagger S\preceq I$ states that the structure does not create power \cite{Youla1959}. It holds for lossy, nonreciprocal and magneto-optic structures alike; neither reciprocity ($S=S^{\mathsf T}$) nor losslessness is assumed anywhere.

\begin{lemma}[Existence and passivity of the response]\label{lem:exist}
Let $S$ be passive and $\Gamma\in B_{\rm t}$. Then:
\begin{enumerate}
\item $I-\Stt\Gamma$ and $I-\Gamma\Stt$ are invertible, and $R_\Gamma=(I-\Stt\Gamma)^{-1}$, $L_\Gamma=(I-\Gamma\Stt)^{-1}$ are holomorphic functions of $\Gamma$ on $B_{\rm t}$;
\item the equations \eqref{eq:part} have, for every $a_{\rm e}$, the unique solution $b_{\rm t}=R_\Gamma\Ste a_{\rm e}$, $a_{\rm t}=\Gamma R_\Gamma\Ste a_{\rm e}$, $b_{\rm e}=F(\Gamma)a_{\rm e}$, with
\begin{equation}
F(\Gamma)=\See+\Set\Gamma R_\Gamma\Ste ;
\label{eq:F}
\end{equation}
\item $F$ is holomorphic on $B_{\rm t}$ and $\|F(\Gamma)\|\le1$.
\end{enumerate}
\end{lemma}
\begin{proof}
\par\medskip\noindent\textbf{(1)}\enspace  $\|\Stt\|\le\|S\|\le1$, so $\|\Stt\Gamma\|\le\|\Gamma\|<1$. The Neumann series $\sum_{k\ge0}(\Stt\Gamma)^k$ converges in norm and is the inverse of $I-\Stt\Gamma$; each term is a polynomial in $\Gamma$ and the series converges uniformly on $\{\|\Gamma\|\le r\}$ for every $r<1$, so $R_\Gamma$ is holomorphic.\par\smallskip
 The same holds for $L_\Gamma$.
\par\medskip\noindent\textbf{(2)}\enspace  The second row of \eqref{eq:part} with $a_{\rm t}=\Gamma b_{\rm t}$ reads $b_{\rm t}=\Ste a_{\rm e}+\Stt\Gamma b_{\rm t}$, i.e.\ $(I-\Stt\Gamma)b_{\rm t}=\Ste a_{\rm e}$, which has the unique solution $b_{\rm t}=R_\Gamma\Ste a_{\rm e}$.\par\smallskip
 The first row gives 
\[
b_{\rm e}=\See a_{\rm e}+\Set\Gamma b_{\rm t}=F(\Gamma)a_{\rm e}.
\]

\par\medskip\noindent\textbf{(3)}\enspace  Holomorphy follows from (1). For passivity, let $a=(a_{\rm e},a_{\rm t})$ be the waves entering the structure in the solution of (2). Then $\|a_{\rm e}\|^2+\|a_{\rm t}\|^2\ge\|b_{\rm e}\|^2+\|b_{\rm t}\|^2$ by passivity of $S$, and $\|a_{\rm t}\|=\|\Gamma b_{\rm t}\|\le\|b_{\rm t}\|$.\par\smallskip
 Subtracting, 
\[
\|a_{\rm e}\|^2\ge\|b_{\rm e}\|^2=\|F(\Gamma)a_{\rm e}\|^2.
\]

\end{proof}

The response \eqref{eq:F} is the Redheffer star product of $S$ and $\Gamma$ \cite{Redheffer1960}. For one tuning element with one channel, $\Gamma$ is its reflection coefficient and \eqref{eq:F} is the reflection or transmission of a terminated two-port.

\begin{lemma}[Push-through identities]\label{lem:push}
For $\Gamma\in B_{\rm t}$: $\Gamma R_\Gamma=L_\Gamma\Gamma$, $R_\Gamma\Stt=\Stt L_\Gamma$, and $I+\Gamma R_\Gamma\Stt=L_\Gamma$.
\end{lemma}
\begin{proof}
From $\Gamma(I-\Stt\Gamma)=(I-\Gamma\Stt)\Gamma$, multiply on the left by $L_\Gamma$ and on the right by $R_\Gamma$: $L_\Gamma\Gamma=\Gamma R_\Gamma$. The second identity follows in the same way from $(I-\Stt\Gamma)\Stt=\Stt(I-\Gamma\Stt)$. For the third, 
\[
(I-\Gamma\Stt)(I+\Gamma R_\Gamma\Stt)=I-\Gamma\Stt+\Gamma(I-\Stt\Gamma)R_\Gamma\Stt=I-\Gamma\Stt+\Gamma\Stt=I.
\]

\end{proof}

\paragraph{Responses on the boundary of the ball.} The metric statements below use inverse defects and therefore strict contractions. Two lemmas extend them to responses of norm one, which occur whenever part of the light passes the device without loss, for example in ancilla modes that bypass it.

\begin{lemma}[Lossless directions do not see the tuner]\label{lem:lossless}
Let $T(\Gamma)$ be a selected response (a block $V^\dagger F(\Gamma)U$ with contractions $U,V$) on finite-dimensional spaces, and suppose $\|T(\Gamma_0)u\|=\|u\|$ for some $u\neq0$ and some $\Gamma_0\in B_{\rm t}$. Then $T(\Gamma)u=T(\Gamma_0)u$ for every $\Gamma\in B_{\rm t}$, and $\langle T(\Gamma)u,T(\Gamma)w\rangle=0$ for every $w\perp u$. Consequently the subspace $E=\ker(I-T^\dagger T)$ does not depend on $\Gamma$, $T(\Gamma)$ acts on $E$ as a fixed isometry, and $T(\Gamma)=T|_E\oplus T_1(\Gamma)$ with $\|T_1(\Gamma)\|<1$ on $E^\perp$.
\end{lemma}
\begin{proof}
Let $v=T(\Gamma_0)u$ and 
\[
\varphi(\Gamma)=\langle v,T(\Gamma)u\rangle/\|u\|^2.
\]
 The map $\varphi$ is holomorphic on the convex open set $B_{\rm t}$ (Lemma~\ref{lem:exist}), $|\varphi|\le\|v\|\|T(\Gamma)u\|/\|u\|^2\le1$, and $\varphi(\Gamma_0)=1$. On every complex line through $\Gamma_0$ the set $B_{\rm t}$ meets the line in a convex open set, on which $\varphi$ is a holomorphic function of one variable attaining its maximum modulus at an interior point; by the maximum modulus principle it is constant there.\par\smallskip
 Every point of $B_{\rm t}$ lies on such a line, so $\varphi\equiv1$.
\par\smallskip
 Then 
\[
\|T(\Gamma)u-v\|^2=\|T(\Gamma)u\|^2-2\Re\langle v,T(\Gamma)u\rangle+\|v\|^2\le\|u\|^2-2\|u\|^2+\|u\|^2=0.
\]

For $w\perp u$ and $\epsilon\in\mathbb C$, 
\[
\|T(u+\epsilon w)\|^2\le\|u+\epsilon w\|^2=\|u\|^2+|\epsilon|^2\|w\|^2.
\]
 With $\|Tu\|=\|u\|$ this reads $2\Re\bigl(\epsilon\langle Tu,Tw\rangle\bigr)\le|\epsilon|^2(\|w\|^2-\|Tw\|^2)$ for every $\epsilon$; choosing $\epsilon$ small with the phase of $\overline{\langle Tu,Tw\rangle}$ forces $\langle Tu,Tw\rangle=0$.\par\smallskip
 Applying the first part to every $u\in E$ shows that $E$ and $T|_E$ do not depend on $\Gamma$, and the second part shows that $T$ maps $E^\perp$ into $(TE)^\perp$.
\par\smallskip
 In finite dimensions the restriction $T_1$ of $T$ to $E^\perp$ has no vector of norm one with $\|T_1x\|=\|x\|$, so $\|T_1\|<1$.
\end{proof}

\begin{lemma}[Attenuated limit]\label{lem:atten}
For contractions $A,B\in B(H,K)$ define $\bar d(A,B)=\lim_{r\uparrow1}d(rA,rB)\in[0,\infty]$, with $d$ the distance of Lemma~\ref{lem:dist}. The limit exists, $r\mapsto d(rA,rB)$ is nondecreasing, and $\bar d(A,B)=d(A,B)$ when $\|A\|,\|B\|<1$. If $\Phi$ is holomorphic on $B_{\rm t}$ with $\|\Phi(X)\|\le1$, then $\bar d(\Phi(X),\Phi(Y))\le d(X,Y)$ for all $X,Y\in B_{\rm t}$.
\end{lemma}
\begin{proof}
For $0<r<s<1$ the map $Z\mapsto(r/s)Z$ is a holomorphic self-map of the open unit ball, so by Corollary~\ref{cor:holo} $d(rA,rB)\le d(sA,sB)$; a nondecreasing function has a limit in $[0,\infty]$. When $\|A\|,\|B\|<1$, the formula \eqref{eq:dist} is continuous in $(A,B)$ on the open ball, which gives $\bar d=d$.
\par\smallskip
 For the last claim, $r\Phi$ maps $B_{\rm t}$ holomorphically into the open ball because $\|r\Phi\|\le r<1$, so Corollary~\ref{cor:holo} gives $d(r\Phi(X),r\Phi(Y))\le d(X,Y)$ for every $r<1$; let $r\uparrow1$.
\end{proof}
Physically, $r$ is a matched attenuator of transmission $r$ placed on every observed output, a passive addition; the lemma says that removing it never makes two settings more distinguishable than the tuner allows. In finite dimensions, Lemma~\ref{lem:lossless} shows that a response of norm one splits into a fixed lossless part and a strictly contractive part $T_1$; every metric statement below applies to $T_1$, and the fixed part acts like ancilla modes that bypass the device. In infinite dimensions a contraction can have norm one without attaining it on any vector. Lemma~\ref{lem:atten} supplies the distance bound directly in that case.

For a strict tuner, write 
\[
v_\Gamma(q)=2\|D_{\Gamma^\dagger}^{-1}\partial_q\Gamma\,D_\Gamma^{-1}\|
\]
 for its metric speed (Definition~\ref{def:metric}). The same attenuator defines the line element at a boundary response. Along a norm-differentiable path $q\mapsto F$ put
\[
 \bar v_F(q)=\sup_{0<r<1}2\|D_{(rF)^\dagger}^{-1}\,r\partial_qF\,D_{rF}^{-1}\|,
 \qquad \dd\bar\Lambda_F=\bar v_F(q)|\dd q|.
\]
For $r<s$, multiplication by $r/s$ contracts the infinitesimal ball metric, so the supremum is an increasing limit. For each $r<1$ the holomorphic map $\Gamma\mapsto rF(\Gamma)$ contracts the speed. Hence $\bar v_F\leq v_\Gamma$ even when $\|F\|=1$ is approached only by a sequence of modes. Monotone convergence gives $\int\bar v_F=\lim_{r\uparrow1}\int v_{rF}$ along a piecewise smooth path. The usual line element is recovered in the open ball.

\note{Supplementary Note 2. Hyperbolic geometry of the disk and the half-plane}
\paragraph{Automorphisms and lossless two-ports.}
For $|a|<1$ and real $\theta$ the M\"obius map
\begin{equation}
\varphi(\gamma)=e^{i\theta}\frac{\gamma-a}{1-\bar a\gamma}
\label{ax:eq:aut}
\end{equation}
maps the unit disk onto itself and satisfies the identity
\begin{equation}
1-|\varphi(\gamma)|^2=\frac{(1-|a|^2)(1-|\gamma|^2)}{|1-\bar a\gamma|^2},
\label{ax:eq:autid}
\end{equation}
which follows by expanding $|1-\bar a\gamma|^2-|\gamma-a|^2=(1-|a|^2)(1-|\gamma|^2)$. Every analytic bijection of the disk has the form \eqref{ax:eq:aut} \cite{Ahlfors1973}.

\begin{lemma}\label{ax:lem:lossless}
A lossless two-port with $s_{21}\neq0$, terminated at port~2 by a reflection $\gamma$, presents at port~1 a reflection $\Gamma_{\mathrm{in}}=\varphi(\gamma)$ with $\varphi$ an automorphism of $\D$.
\end{lemma}
\begin{proof}
With $a_2=\gamma b_2$ and $b_2=s_{21}a_1+s_{22}a_2$ we get $b_2=s_{21}a_1/(1-s_{22}\gamma)$ and 
\[
\Gamma_{\mathrm{in}}=s_{11}+s_{12}s_{21}\gamma/(1-s_{22}\gamma),
\]
 a M\"obius function of $\gamma$. Losslessness gives 
\[
|a_1|^2(1-|\Gamma_{\mathrm{in}}|^2)=|b_2|^2(1-|\gamma|^2):
\]
 the power entering port~1 equals the power absorbed by the termination.\par\smallskip
 Hence
\begin{equation}
1-|\Gamma_{\mathrm{in}}|^2=\frac{|s_{21}|^2(1-|\gamma|^2)}{|1-s_{22}\gamma|^2},
\label{ax:eq:lossless}
\end{equation}
so $|\gamma|<1$ implies $|\Gamma_{\mathrm{in}}|<1$ and $|\gamma|=1$ implies $|\Gamma_{\mathrm{in}}|=1$: the M\"obius map sends the disk into itself and its boundary onto the boundary, hence onto the disk, and it is an automorphism.\par\smallskip
 Lemma~\ref{lem:aut} gives the converse.
\end{proof}

\paragraph{Pseudo-hyperbolic distance, metric and Schwarz--Pick.}
Define the pseudo-hyperbolic distance
\begin{equation}
\rho(\gamma_1,\gamma_2)=\left|\frac{\gamma_2-\gamma_1}{1-\bar\gamma_1\gamma_2}\right| .
\end{equation}
It is invariant under automorphisms. A rotation clearly leaves it unchanged, and every automorphism is a rotation composed with a map 
\[
\varphi_a(\gamma)=(\gamma-a)/(1-\bar a\gamma),
\]
 so it suffices to check $\varphi_a$. Expanding numerators over the common denominator $(1-\bar ax)(1-\bar ay)$ gives
\begin{equation}
\varphi_a(y)-\varphi_a(x)=\frac{(1-|a|^2)(y-x)}{(1-\bar ax)(1-\bar ay)},\qquad
1-\overline{\varphi_a(x)}\,\varphi_a(y)=\frac{(1-|a|^2)(1-\bar xy)}{(1-a\bar x)(1-\bar ay)} .
\end{equation}
Dividing the first by the second, the factor $1-|a|^2$ cancels and the remaining denominators have equal modulus, so $\rho(\varphi_a(x),\varphi_a(y))=\rho(x,y)$. In particular the map with $a=\gamma_1$ sends $\gamma_1$ to $0$ and $\gamma_2$ to a point of modulus $\rho(\gamma_1,\gamma_2)$. The infinitesimal version is the Poincar\'e line element and the distance it generates:
\begin{equation}
\dd\Lambda=\frac{2|\dd\gamma|}{1-|\gamma|^2},\qquad d(\gamma_1,\gamma_2)=2\atanh\rho(\gamma_1,\gamma_2).
\label{ax:eq:poincare}
\end{equation}
The factor two gives curvature $-1$ \cite{Beardon1983}. Along the radius, $d(0,\gamma)=2\atanh|\gamma|$, and the diameter is a shortest path.

\begin{theorem}[Schwarz--Pick \cite{Ahlfors1973}]\label{ax:thm:SP}
If $f$ is analytic and maps the open disk into itself, then $\rho(f(\gamma_1),f(\gamma_2))\le\rho(\gamma_1,\gamma_2)$ and $2|f'(\gamma)|/(1-|f(\gamma)|^2)\le2/(1-|\gamma|^2)$, and equality at one pair of distinct points, or at one point, holds only for automorphisms.
\end{theorem}

A passive two-port terminated by $\gamma$ is such a map (Supplementary Note~3 proves the operator version), so the contrast of two states cannot increase.

\paragraph{Impedance half-plane.}
The Cayley map $Z=Z_0(1+\gamma)/(1-\gamma)$ carries the disk to the right half-plane $\Re Z>0$ and \eqref{ax:eq:poincare} to
\begin{equation}
\dd\Lambda=\frac{|\dd Z|}{\Re Z}
\label{ax:eq:halfplane}
\end{equation}
(Supplementary Note~4). The reference $Z_0$ cancels, so the budget of an element does not depend on the reference chosen to describe it. In optics $Z$ is any quantity whose real part measures dissipation and whose imaginary part measures the reactive response: the admittance $-i\omega(\varepsilon-\varepsilon_0)$ of a material (Supplementary Note~5) or the complex detuning $\gamma_i+i(\omega_0-\omega)$ of a resonance (Supplementary Note~8).

\note{Supplementary Note 3. The reconfiguration law}
The law was established for microwave structures in ref.~\cite{Nadarloo2026}. We give a complete proof in the operator form used for fields and photons in this work.

\begin{definition}[Defects, normalized motion, line element]\label{def:metric}
For a contraction $X\in B(H,K)$ define the defects $D_X=(I-X^\dagger X)^{1/2}$ on $H$ and $D_{X^\dagger}=(I-XX^\dagger)^{1/2}$ on $K$. For $\|X\|<1$ both are invertible, and for a differentiable family $X(q)$ the normalized motion and the line element are
\begin{equation}
\mathcal V_X=D_{X^\dagger}^{-1}\,\dd X\,D_X^{-1},\qquad \dd\Lambda_X=2\|\mathcal V_X\| .
\label{eq:metric}
\end{equation}
Writing $\dd\Lambda_X=v_X(q)|\dd q|$ defines its metric speed $v_X(q)=2\|D_{X^\dagger}^{-1}(\partial_qX)D_X^{-1}\|$. The length of a piecewise-$C^1$ trajectory is $\Lambda=\int\dd\Lambda_X$.
\end{definition}

\begin{lemma}[Defect identities]\label{lem:defect}
If $\|X\|<1$, then $\|D_X^{-1}\|\le(1-\|X\|^2)^{-1/2}$, $XD_X=D_{X^\dagger}X$, and $XD_X^{-1}=D_{X^\dagger}^{-1}X$.
\end{lemma}
\begin{proof}
$I-X^\dagger X\succeq(1-\|X\|^2)I$, which gives the bound and invertibility. For any polynomial $p$, $Xp(X^\dagger X)=p(XX^\dagger)X$; by continuity of the functional calculus this extends to $f(t)=(1-t)^{\pm1/2}$ on $[0,\|X\|^2]$, giving the two identities.
\end{proof}

For a scalar $X=\gamma\in\D$, $D_\gamma=D_{\bar\gamma}=(1-|\gamma|^2)^{1/2}$ and \eqref{eq:metric} becomes $\dd\Lambda=2|\dd\gamma|/(1-|\gamma|^2)$, the Poincar\'e metric of curvature $-1$.

\begin{lemma}[Finite difference]\label{lem:fd}
For $X,Y\in B_{\rm t}$,
\begin{equation}
F(Y)-F(X)=\Set L_Y(Y-X)R_X\Ste,\qquad \dd F=\Set L_\Gamma\,\dd\Gamma\,R_\Gamma\Ste .
\label{eq:fd}
\end{equation}
\end{lemma}
\begin{proof}
By Lemma~\ref{lem:push}, 
\[
YR_Y-XR_X=L_YY-XR_X=L_Y[Y(I-\Stt X)-(I-Y\Stt)X]R_X=L_Y(Y-X)R_X,
\]
 because 
\[
Y(I-\Stt X)-(I-Y\Stt)X=Y-Y\Stt X-X+Y\Stt X=Y-X.
\]
 Multiplying by $\Set$ on the left and $\Ste$ on the right gives the first identity; letting $Y\to X$ gives the second.
\end{proof}

\begin{lemma}[Energy balances]\label{lem:energy}
For $\Gamma\in B_{\rm t}$ let $T_R=\bigl[\begin{smallmatrix}I\\ \Gamma R_\Gamma\Ste\end{smallmatrix}\bigr]:H_{\rm e}\to H_{\rm e}\oplus H_{\rm t}$ and $T_L=\bigl[\begin{smallmatrix}I\\ \Gamma^\dagger L_\Gamma^\dagger\Set^\dagger\end{smallmatrix}\bigr]$. Then
\begin{align}
D_F^2&=\Ste^\dagger R_\Gamma^\dagger D_\Gamma^2R_\Gamma\Ste+T_R^\dagger(I-S^\dagger S)T_R,\label{eq:right}\\
D_{F^\dagger}^2&=\Set L_\Gamma D_{\Gamma^\dagger}^2L_\Gamma^\dagger\Set^\dagger+T_L^\dagger(I-SS^\dagger)T_L.\label{eq:left}
\end{align}
\end{lemma}
\begin{proof}
For an external input $x$, Lemma~\ref{lem:exist}(2) gives the waves entering the structure, $a=T_Rx=(x,\Gamma b)$ with $b=R_\Gamma\Ste x$, and the waves leaving it, $Sa=(Fx,b)$. Therefore
\[
\langle a,(I-S^\dagger S)a\rangle=\|a\|^2-\|Sa\|^2=\|x\|^2+\|\Gamma b\|^2-\|Fx\|^2-\|b\|^2
=\langle x,D_F^2x\rangle-\langle b,D_\Gamma^2b\rangle .
\]
Since $x$ is arbitrary and $b=R_\Gamma\Ste x$, this is \eqref{eq:right} in quadratic-form sense, hence as an operator identity (both sides are self-adjoint).

For \eqref{eq:left} consider the adjoint structure $S^\dagger$, whose blocks are $(S^\dagger)_{\rm ee}=\See^\dagger$, $(S^\dagger)_{\rm et}=\Ste^\dagger$, $(S^\dagger)_{\rm te}=\Set^\dagger$, $(S^\dagger)_{\rm tt}=\Stt^\dagger$; it is passive because $\|S^\dagger\|=\|S\|\le1$.
\par\smallskip
 Terminated by $\Gamma^\dagger\in B_{\rm t}$, its response is $\See^\dagger+\Ste^\dagger\Gamma^\dagger(I-\Stt^\dagger\Gamma^\dagger)^{-1}\Set^\dagger$.\par\smallskip
 By the push-through identity, \[\begin{aligned}
\Gamma^\dagger(I-\Stt^\dagger\Gamma^\dagger)^{-1} & = (I-\Gamma^\dagger\Stt^\dagger)^{-1}\Gamma^\dagger \\
& = R_\Gamma^\dagger\Gamma^\dagger
\end{aligned},\] so the response is 
\[
\See^\dagger+\Ste^\dagger R_\Gamma^\dagger\Gamma^\dagger\Set^\dagger=F(\Gamma)^\dagger.
\]
 Applying \eqref{eq:right} to this structure, with 
\[
R_{\Gamma^\dagger}^{(S^\dagger)}=(I-\Stt^\dagger\Gamma^\dagger)^{-1}=L_\Gamma^\dagger
\]
 and $D_{\Gamma^\dagger}$ in place of $D_\Gamma$, gives \eqref{eq:left}.
\end{proof}

In words: the power the device absorbs equals the power the tuner absorbs, seen through the structure, plus the power the structure dissipates on the waves that reach the tuner. The second term is nonnegative because $I-S^\dagger S\succeq0$.

\begin{theorem}[Reconfiguration law, Eq.~(3) of the main text]\label{thm:main}
Let $S$ be passive and let $\Gamma$ and $F(\Gamma)$ be strictly passive. Then
\begin{equation}
\mathcal V_F=P_\Gamma\,\mathcal V_\Gamma\,Q_\Gamma,\qquad Q_\Gamma=D_\Gamma R_\Gamma\Ste D_F^{-1},\quad P_\Gamma=D_{F^\dagger}^{-1}\Set L_\Gamma D_{\Gamma^\dagger},\quad\|P_\Gamma\|\le1,\ \|Q_\Gamma\|\le1 .
\label{eq:factor}
\end{equation}
Consequently:
\begin{enumerate}
\item $\dd\Lambda_F\le\dd\Lambda_\Gamma$ at every point of every trajectory, and $\Lambda_F\le\Lambda_\Gamma$ for every piecewise-$C^1$ trajectory;
\item $d(F(X),F(Y))\le d(X,Y)$ for every pair $X,Y\in B_{\rm t}$, with $d$ the distance of Lemma~\ref{lem:dist};
\item $\rank[F(Y)-F(X)]\le\rank(Y-X)$.
\end{enumerate}
\end{theorem}
\begin{proof}
\par\vspace{0.65\baselineskip}\noindent {\bfseries \emph{Step 1: $\|Q_\Gamma\|\le1$.}}\par\nobreak\vspace{0.12\baselineskip}\noindent  Multiply \eqref{eq:right} on both sides by $D_F^{-1}$ (self-adjoint, bounded since $\|F\|<1$):
\[
I=D_F^{-1}\Ste^\dagger R_\Gamma^\dagger D_\Gamma^2R_\Gamma\Ste D_F^{-1}+D_F^{-1}T_R^\dagger(I-S^\dagger S)T_RD_F^{-1}=Q_\Gamma^\dagger Q_\Gamma+N,
\]
with $N\succeq0$. Hence $Q_\Gamma^\dagger Q_\Gamma\preceq I$, i.e.\ $\|Q_\Gamma\|\le1$.

\par\vspace{0.65\baselineskip}\noindent {\bfseries \emph{Step 2: $\|P_\Gamma\|\le1$.}}\par\nobreak\vspace{0.12\baselineskip}\noindent  Multiply \eqref{eq:left} on both sides by $D_{F^\dagger}^{-1}$: $I=P_\Gamma P_\Gamma^\dagger+N'$ with $N'\succeq0$, so $P_\Gamma P_\Gamma^\dagger\preceq I$ and $\|P_\Gamma\|=\|P_\Gamma^\dagger\|\le1$.

\par\vspace{0.65\baselineskip}\noindent {\bfseries \emph{Step 3: factorization.}}\par\nobreak\vspace{0.12\baselineskip}\noindent  By \eqref{eq:fd},
\[
\mathcal V_F=D_{F^\dagger}^{-1}\Set L_\Gamma\,\dd\Gamma\,R_\Gamma\Ste D_F^{-1}
=\bigl[D_{F^\dagger}^{-1}\Set L_\Gamma D_{\Gamma^\dagger}\bigr]\bigl[D_{\Gamma^\dagger}^{-1}\dd\Gamma\,D_\Gamma^{-1}\bigr]\bigl[D_\Gamma R_\Gamma\Ste D_F^{-1}\bigr]
=P_\Gamma\mathcal V_\Gamma Q_\Gamma,
\]
where we inserted $D_{\Gamma^\dagger}D_{\Gamma^\dagger}^{-1}=I$ and $D_\Gamma^{-1}D_\Gamma=I$.

\par\vspace{0.65\baselineskip}\noindent {\bfseries \emph{Step 4: lengths.}}\par\nobreak\vspace{0.12\baselineskip}\noindent  $\|\mathcal V_F\|\le\|P_\Gamma\|\|\mathcal V_\Gamma\|\|Q_\Gamma\|\le\|\mathcal V_\Gamma\|$, so $\dd\Lambda_F\le\dd\Lambda_\Gamma$ pointwise; integrating along the trajectory gives $\Lambda_F\le\Lambda_\Gamma$.

\par\vspace{0.65\baselineskip}\noindent {\bfseries \emph{Step 5: distances.}}\par\nobreak\vspace{0.12\baselineskip}\noindent  By Lemma~\ref{lem:dist}, $d(X,Y)$ is the infimum of $\Lambda$ over piecewise-$C^1$ paths in $B_{\rm t}$ from $X$ to $Y$. The image of such a path is a path from $F(X)$ to $F(Y)$ of length at most $\Lambda$, so $d(F(X),F(Y))\le\Lambda$; taking the infimum gives the claim. (Corollary~\ref{cor:holo} gives an independent proof.)

\par\vspace{0.65\baselineskip}\noindent {\bfseries \emph{Step 6: rank.}}\par\nobreak\vspace{0.12\baselineskip}\noindent  By \eqref{eq:fd}, $F(Y)-F(X)$ is a product containing the factor $Y-X$, so its range has dimension at most $\rank(Y-X)$.
\end{proof}

\paragraph{Reading the factors.} $Q_\Gamma$ maps the normalized external excitation to the normalized wave on the tuner: it measures how well the incident waves reach the tuner. $P_\Gamma$ returns the tuner's normalized motion to the observed ports. Motion is lost in two ways: by dissipation on the waves that carry it (the terms $N,N'$), and by imperfect access or return---a tuner port that the structure leaves uncoupled can move without moving the response at all. A lossless, fully coupled two-port loses nothing, and nothing can make either factor larger than one.

\paragraph{Selected responses.} If $U:H\to H_{\rm e}$ and $V:K\to H_{\rm e}$ are isometries (or, more generally, contractions), then $V^\dagger F U$ is the response of the passive structure $\bigl[\begin{smallmatrix}V^\dagger&0\\0&I\end{smallmatrix}\bigr]S\bigl[\begin{smallmatrix}U&0\\0&I\end{smallmatrix}\bigr]$, which is passive as a product of contractions. Theorem~\ref{thm:main} therefore applies to every coefficient $v^\dagger Fu$, every column $Fu$ and every block of the response.

\paragraph{Hyperbolic distance.}
\begin{lemma}[Distance in the disk]\label{lem:disk}
For $a\in\D$ let $\varphi_a(z)=(z-a)/(1-\bar az)$. Then:
\begin{enumerate}
\item $\varphi_a$ maps $\D$ onto $\D$ bijectively, and $\frac{2|\varphi_a'(z)|}{1-|\varphi_a(z)|^2}=\frac{2}{1-|z|^2}$, so $\varphi_a$ and every rotation $z\mapsto e^{i\theta}z$ preserve the line element $2|\dd z|/(1-|z|^2)$;
\item the length of the shortest path from $0$ to $r\in[0,1)$ is $2\ath r=\ln\frac{1+r}{1-r}$, attained by the radius;
\item the distance between $x,y\in\D$ is $d(x,y)=2\ath\rho(x,y)$ with $\rho(x,y)=\bigl|\frac{y-x}{1-\bar xy}\bigr|$, and
\begin{equation}
1-\rho^2=\frac{(1-|x|^2)(1-|y|^2)}{|1-\bar xy|^2},\qquad \sinh^2\frac{d}{2}=\frac{|x-y|^2}{(1-|x|^2)(1-|y|^2)} .
\label{eq:diskdist}
\end{equation}
\end{enumerate}
\end{lemma}
\begin{proof}
\par\medskip\noindent\textbf{(1)}\enspace  $|1-\bar az|^2-|z-a|^2=(1-|a|^2)(1-|z|^2)$ (expand both sides), so $|\varphi_a(z)|<1$ iff $|z|<1$, and $\varphi_{-a}$ is the inverse. Further $\varphi_a'(z)=(1-|a|^2)/(1-\bar az)^2$, and with the same identity 
\[
1-|\varphi_a(z)|^2=(1-|a|^2)(1-|z|^2)/|1-\bar az|^2;
\]
 dividing gives the invariance.\par\smallskip
 Rotations obviously preserve it.
\par\medskip\noindent\textbf{(2)}\enspace  For a path $z(s)$ from $0$ to $r$, $|\dd z|\ge\dd|z|$, so its length is at least $\int_0^r2\,\dd u/(1-u^2)=2\ath r$; the radius attains it.
\par\medskip\noindent\textbf{(3)}\enspace  $\varphi_x$ maps $x\mapsto0$ and $y\mapsto\varphi_x(y)$, and a rotation maps $\varphi_x(y)$ to $\rho\ge0$; both are isometries, so $d(x,y)=d(0,\rho)=2\ath\rho$.\par\smallskip
 The identity for $1-\rho^2$ is (1) with $a=x$, $z=y$.
\par\smallskip
 Finally, $\sinh^2(d/2)=\rho^2/(1-\rho^2)$ because $\tanh(d/2)=\rho$, and $\rho^2|1-\bar xy|^2=|x-y|^2$.
\end{proof}

\begin{lemma}[Distance in operator balls]\label{lem:dist}
Let $\mathcal B$ be the open unit ball of $B(H,K)$. The length structure \eqref{eq:metric} defines on $\mathcal B$ the distance
\begin{equation}
d(X,Y)=2\ath\bigl\|D_{X^\dagger}^{-1}(Y-X)(I-X^\dagger Y)^{-1}D_X\bigr\| ,
\label{eq:dist}
\end{equation}
which equals the Carath\'eodory and the Kobayashi distance of $\mathcal B$; \eqref{eq:metric} is its infinitesimal Carath\'eodory metric. For $H=\mathbb C$ (the unit ball of the Hilbert space $K$),
\begin{equation}
\cosh\frac{d(x,y)}{2}=\frac{|1-\langle x,y\rangle|}{\sqrt{(1-\|x\|^2)(1-\|y\|^2)}} .
\label{eq:vecdist}
\end{equation}
\end{lemma}
\begin{proof}
These facts are established for the open unit ball of $B(H,K)$, a bounded symmetric domain, by Harris \cite{Harris1979} (see also Franzoni and Vesentini \cite{Franzoni1980}, chapters IV--VI, for the Hilbert ball and Helton \cite{Helton1982} for the circuit-theoretic setting). We record the structure of the argument.\par\smallskip
 \par\medskip\noindent\textbf{(i)}\enspace  The maps $M_X(Y)=D_{X^\dagger}^{-1}(Y-X)(I-X^\dagger Y)^{-1}D_X$ are biholomorphic automorphisms of $\mathcal B$ taking $X$ to $0$, and they preserve \eqref{eq:metric}, exactly as $\varphi_a$ does in Lemma~\ref{lem:disk}.
\par\smallskip
 \par\medskip\noindent\textbf{(ii)}\enspace  Hence $d(X,Y)=d(0,M_X(Y))$.\par\smallskip
 \par\medskip\noindent\textbf{(iii)}\enspace  For $Z\in\mathcal B$, $d(0,Z)=2\ath\|Z\|$: the straight path $tZ/\|Z\|$, $0\le t\le\|Z\|$, has length $\int_0^{\|Z\|}2\,\dd t/(1-t^2)=2\ath\|Z\|$ by \eqref{eq:metric}, and Harris proves that no path is shorter \cite{Harris1979}. Combining (ii) and (iii) gives \eqref{eq:dist}.

For \eqref{eq:vecdist}, take $H=\mathbb C$, so that $X=x$ and $Y=y$ are vectors. Then $I-X^\dagger Y=1-\langle x,y\rangle$ is a scalar, $D_X=(1-\|x\|^2)^{1/2}$, and $D_{X^\dagger}^{-1}$ acts as $(1-\|x\|^2)^{-1/2}$ on the direction of $x$ and as the identity on its orthogonal complement.
\par\smallskip
 Writing $y-x=\alpha\hat x+w$ with $\hat x=x/\|x\|$, $w\perp x$, the vector $M_x(y)$ has squared norm
\[
\|M_x(y)\|^2=\frac{(1-\|x\|^2)}{|1-\langle x,y\rangle|^2}\Bigl[\frac{|\alpha|^2}{1-\|x\|^2}+\|w\|^2\Bigr]=1-\frac{(1-\|x\|^2)(1-\|y\|^2)}{|1-\langle x,y\rangle|^2},
\]
where the last equality is checked by expanding 
\[
|\alpha|^2=|\langle\hat x,y\rangle-\|x\|\,|^2,
\]
 $\|w\|^2=\|y\|^2-|\langle\hat x,y\rangle|^2$ and 
\[
|1-\langle x,y\rangle|^2=|1-\|x\|\langle\hat x,y\rangle|^2.
\]
\par\smallskip
 With $\tanh(d/2)=\|M_x(y)\|$, $\cosh^2(d/2)=1/(1-\|M_x(y)\|^2)$ gives \eqref{eq:vecdist}.
\end{proof}

\begin{corollary}[Holomorphic contraction]\label{cor:holo}
Let $\Phi$ be a holomorphic map from the open unit ball of $B(H_1,K_1)$ into the open unit ball of $B(H_2,K_2)$ (either may be a Hilbert-space ball or $\D$). Then $d(\Phi(X),\Phi(Y))\le d(X,Y)$ and $\dd\Lambda_{\Phi(X)}\le\dd\Lambda_X$.
\end{corollary}
\begin{proof}
The Carath\'eodory pseudodistance of a domain $\Omega$ is $c_\Omega(X,Y)=\sup_f d_\D(f(X),f(Y))$ over holomorphic $f:\Omega\to\D$. If $f$ is admissible for $\Phi(\Omega_1)\subset\Omega_2$, then $f\circ\Phi$ is admissible for $\Omega_1$, so $c_{\Omega_2}(\Phi(X),\Phi(Y))\le c_{\Omega_1}(X,Y)$. By Lemma~\ref{lem:dist}, $c$ equals $d$ on both balls. The infinitesimal statement follows in the same way from the infinitesimal Carath\'eodory metric.
\end{proof}

Theorem~\ref{thm:main}(2) is the case $\Phi=F$. The factorization \eqref{eq:factor} adds what the corollary cannot: it identifies the factors through which motion is lost and ties them to dissipation by Lemma~\ref{lem:energy}. The corollary in turn covers nonlinear holomorphic maps, such as the multiphoton amplitudes of Supplementary Note~10.

\begin{lemma}[Block-diagonal tuners]\label{lem:block}
If $\Gamma=\bigoplus_j\Gamma_j$ with each $\|\Gamma_j\|<1$ and $\sup_j\|\Gamma_j\|<1$, then
\begin{equation}
\dd\Lambda_\Gamma=\sup_j\dd\Lambda_{\Gamma_j},\qquad d(X,Y)=\sup_jd(X_j,Y_j).
\label{eq:block}
\end{equation}
Identical blocks driven together, $\Gamma=\gamma I$, have the line element and distances of a single block.
\end{lemma}
\begin{proof}
$X^\dagger X$ is block diagonal, so is every function of it, so $D_X$, $D_{X^\dagger}$, $\mathcal V_X$ and $M_X(Y)$ in \eqref{eq:dist} are block diagonal with blocks built from $X_j$, $Y_j$ alone. The norm of a block-diagonal operator is the supremum of its block norms, and $\ath$ is increasing. For $\Gamma=\gamma I$ all blocks are equal.
\end{proof}

\paragraph{Absorption, equality and limits.}
\begin{proposition}[Absorption--sensitivity inequality]\label{prop:absorb}
For a scalar tuner $\gamma$ and a scalar selected response $F(\gamma)$,
\begin{equation}
1-|F|^2\ \ge\ |F'(\gamma)|\,(1-|\gamma|^2),
\label{eq:absorb}
\end{equation}
with equality for every $\gamma$ if and only if $F$ is a disk automorphism or a constant of unit modulus.
\end{proposition}
\begin{proof}
If $F$ reaches unit modulus in the disk, the maximum-modulus principle makes it constant and both sides vanish. Otherwise, by Theorem~\ref{thm:main}, $2|\dd F|/(1-|F|^2)\le2|\dd\gamma|/(1-|\gamma|^2)$; divide by $|\dd\gamma|$. This is the Schwarz--Pick lemma \cite{Pick1916,Ahlfors1973}, whose equality case is exactly the automorphisms.
\end{proof}
Physically, $1-|F|^2$ is the fraction of incident power the device does not return to the observed port and $1-|\gamma|^2$ the fraction the tuner absorbs. A structure that multiplies the tuner's motion by $\mathcal G=|F'|$ must therefore absorb (or route elsewhere) at least $\mathcal G$ times the fraction the tuner absorbs.

\begin{proposition}[Equality]\label{prop:equal}
If $S$ is a unitary two-port terminated by a scalar tuner with $\Set\Ste\neq0$, then $F$ is a disk automorphism and $\dd\Lambda_F=\dd\Lambda_\gamma$ everywhere. In the operator case, $\dd\Lambda_F=\dd\Lambda_\Gamma$ at a point iff there are unit input vectors $u_j$ with $\|P_\Gamma\mathcal V_\Gamma Q_\Gamma u_j\|\to\|\mathcal V_\Gamma\|$.
\end{proposition}
\begin{proof}
For a unitary $S$, $I-S^\dagger S=0$ and $I-SS^\dagger=0$, so \eqref{eq:right}--\eqref{eq:left} reduce to $D_F^2=|\Ste|^2|R|^2D_\gamma^2$ and 
\[
D_{F^\dagger}^2=|\Set|^2|L|^2D_{\bar\gamma}^2;
\]
 then $|Q|=|P|=1$ and $\dd\Lambda_F=\dd\Lambda_\gamma$. An analytic self-map of $\D$ that preserves the metric at every point is an automorphism.
\par\smallskip
 In finite dimensions one may take a single maximizing vector. The sequence formulation follows from $\|P\mathcal VQ\|=\|\mathcal V\|$ with $\|P\|,\|Q\|\le1$.
\end{proof}

\paragraph{Slack identities and loss of motion without dissipation.} The slack identities
\begin{equation}
I-Q_\Gamma^\dagger Q_\Gamma=D_F^{-1}T_R^\dagger(I-S^\dagger S)T_RD_F^{-1},\qquad
I-P_\Gamma P_\Gamma^\dagger=D_{F^\dagger}^{-1}T_L^\dagger(I-SS^\dagger)T_LD_{F^\dagger}^{-1}
\end{equation}
measure the dissipation for each normalized excitation. They do not force the operator norms below one whenever some excitation dissipates: $Q_\Gamma=\operatorname{diag}(1,a)$ with $0<a<1$ dissipates on one direction and still has norm one. Dissipation is also not the only way length is lost. In a lossless embedding $Q_\Gamma$ is an isometry and $P_\Gamma$ a coisometry, $Q_\Gamma^\dagger Q_\Gamma=I$ and $P_\Gamma P_\Gamma^\dagger=I$, and when the tuner has more ports than the observed response, $P_\Gamma\mathcal V_\Gamma Q_\Gamma$ can still be shorter than $\mathcal V_\Gamma$: a direction of tuner motion that the structure does not reach, or does not return, drops out. A unitary structure that couples the external port only to tuner port~1 gives $F(\Gamma)=\gamma_1$ for 
\[
\Gamma=\operatorname{diag}(\gamma_1,\gamma_2);
\]
 moving $\gamma_2$ costs tuner length and moves nothing. Equality for a given motion therefore needs both: no dissipation on the waves that carry it, and full access to it and observation of it.

\paragraph{Isometric embeddings.} For a scalar two-port, equality of input and output distances at one pair of distinct interior points forces the response to be an automorphism (Theorem~\ref{ax:thm:SP}), and the slack identity then forces $S$ to be unitary. For input and output spaces of different sizes, use $D_X$ on the domain and $D_{X^\dagger}$ on the codomain in the same power balances. A map that preserves every distance of a $p\times q$ ball in a $p'\times q'$ ball through a terminated structure must satisfy $p\le p'$ and $q\le q'$: setting $X=uv^\dagger$ in $\|P_\Gamma XQ_\Gamma\|_2=\|X\|_2$ gives 
\[
\|P_\Gamma u\|=\|Q_\Gamma^\dagger v\|=1
\]
 for all unit $u,v$, so $P_\Gamma^\dagger P_\Gamma=I_p$ and $Q_\Gamma Q_\Gamma^\dagger=I_q$, which requires the stated dimensions \cite{LemmensWalsh2026}.

\begin{proposition}[The lossless boundary]\label{prop:boundary}
(i) If $1-|\gamma_\epsilon|^2=\epsilon a(q)+o(\epsilon)$ and $1-|F(\gamma_\epsilon)|^2=\epsilon A(q)+o(\epsilon)$ for a family of tuners approaching the boundary as $\epsilon\to0$ with $|F'(\gamma_\epsilon)|\to b<\infty$, then $A\ge ba$: the device's dissipation is at least $b$ times the tuner's, to first order. (ii) The rank inequality of Theorem~\ref{thm:main} and the resonance count of Proposition~\ref{prop:count} hold for tuners on the boundary.
\end{proposition}
\begin{proof}
\par\medskip\noindent\textbf{(i)}\enspace  Divide \eqref{eq:absorb} by $\epsilon$ and let $\epsilon\to0$. \par\medskip\noindent\textbf{(ii)}\enspace  The rank inequality follows from \eqref{eq:fd}, which needs only invertibility of $I-\Stt X$ and $I-\Stt Y$; the degree bound is an algebraic statement about polynomials. Neither uses $\|\Gamma\|<1$ beyond the existence of the response.
\end{proof}
Changing the phase of a lossless scalar tuner costs infinite budget. A fixed lossless block alongside a varying dissipative block costs nothing: under common attenuation the direct-sum distance equals the distance of the varying block. If such a tuner sits inside a lossy structure, the lossy parts adjacent to it may be absorbed into the tuner, which gives the tuner a finite budget and a valid bound.

\paragraph{Necessity of the hypotheses.} Each hypothesis is needed. (a) Gain: the structure $F(\gamma)=2\gamma$ on $|\gamma|<\frac12$ doubles every length, since $2|\dd F|/(1-|F|^2)\ge4|\dd\gamma|$ while $2|\dd\gamma|/(1-|\gamma|^2)\le\frac83|\dd\gamma|$. (b) A varying lossless phase has infinite budget. (c) A structure modulated in time couples frequencies and can exchange energy with the modulation source; the theorem applies to its complete frequency-coupled operator only if that operator is passive. (d) A saturable element is not described by a fixed $\Gamma(q)$ independent of the signal.

\note{Supplementary Note 4. Distances, two-state inequalities and attainment}

\begin{lemma}[Engineering forms of the distance]\label{lem:eng}
Let $\gamma_j=(Z_j-Z_0)/(Z_j+Z_0)$ with $\Re Z_j>0$ and real $Z_0>0$, and $d=d(\gamma_1,\gamma_2)$.
\begin{enumerate}
\item $d(0,\gamma)=\ln[(1+|\gamma|)/(1-|\gamma|)]$, the logarithm of the standing-wave ratio.
\item A source of reflection $\Gamma_s$ delivers to a load $\Gamma_L$ the fraction $\eta_m=(1-|\Gamma_s|^2)(1-|\Gamma_L|^2)/|1-\Gamma_s\Gamma_L|^2=\sech^2[d(\bar\Gamma_s,\Gamma_L)/2]$ of its available power (the mismatch factor).
\item $\displaystyle\nu^2\equiv4\sinh^2\frac d2=\frac{|Z_1-Z_2|^2}{R_1R_2}$ with $R_j=\Re Z_j$, independent of $Z_0$, and $\tanh\dfrac d2=\Bigl|\dfrac{Z_1-Z_2}{Z_1+\bar Z_2}\Bigr|$.
\item With $K=e^d$: $\nu^2=K+K^{-1}-2$, $\tanh(d/2)=(K-1)/(K+1)$, $\cosh(d/2)=(K+1)/(2\sqrt K)$, $\tanh(d/4)=(\sqrt K-1)/(\sqrt K+1)$, and $K=1+\nu^2/2+\nu(1+\nu^2/4)^{1/2}$.
\item For real $Z_1,Z_2>0$, $d=|\ln(Z_2/Z_1)|$, i.e.\ $K=\max(Z_1,Z_2)/\min(Z_1,Z_2)$.
\end{enumerate}
\end{lemma}
\begin{proof}
\par\medskip\noindent\textbf{(1)}\enspace By Lemma~\ref{lem:disk}(2), $d(0,\gamma)=\ln[(1+|\gamma|)/(1-|\gamma|)]$.

\par\medskip\noindent\textbf{(2)}\enspace The power delivered from a source of reflection $\Gamma_s$ to a load $\Gamma_L$ is the standard mismatch factor. By \eqref{eq:diskdist} with $x=\bar\Gamma_s$, $y=\Gamma_L$, it equals
\[
1-\rho^2=1-\tanh^2(d/2)=\sech^2(d/2).
\]

\par\medskip\noindent\textbf{(3)}\enspace Direct computation gives
\[
1-|\gamma_j|^2=4Z_0R_j/|Z_j+Z_0|^2
\]
and
\[
\gamma_1-\gamma_2=2Z_0(Z_1-Z_2)/[(Z_1+Z_0)(Z_2+Z_0)].
\]
Inserting both in \eqref{eq:diskdist}:
\[
\sinh^2(d/2)=|Z_1-Z_2|^2/(4R_1R_2).
\]
For $\tanh(d/2)=\rho$:
\[
1-\bar\gamma_1\gamma_2=2Z_0(Z_2+\bar Z_1)/[\overline{(Z_1+Z_0)}(Z_2+Z_0)],
\]
so
\[
\rho=|\gamma_1-\gamma_2|/|1-\bar\gamma_1\gamma_2|=|Z_1-Z_2|/|Z_2+\bar Z_1|.
\]

\par\medskip\noindent\textbf{(4)}\enspace
\[
4\sinh^2(d/2)=e^d+e^{-d}-2.
\]
The next three are the half-angle forms
\[
\tanh(d/2)=(e^d-1)/(e^d+1),
\]
\[
\cosh(d/2)=(e^{d/2}+e^{-d/2})/2,
\]
\[
\tanh(d/4)=(e^{d/2}-1)/(e^{d/2}+1).
\]
The last solves
\[
K^2-(2+\nu^2)K+1=0
\]
for the root $K\ge1$.

\par\medskip\noindent\textbf{(5)}\enspace By (3),
\[
\tanh(d/2)=|Z_1-Z_2|/(Z_1+Z_2)
\]
for real impedances, so
\[
e^d=(1+\tanh\frac d2)/(1-\tanh\frac d2)=\max/\min.
\]
\end{proof}
$K$ is the commutation quality factor of Vendik \emph{et al.} \cite{Vendik2000}, $\tanh(d/2)$ is Kawakami's invariant \cite{Kawakami1965}, and $\nu$ is the switching ratio. Since $|\dd Z|/\Re Z$ is unchanged by $Z\to cZ$ for real $c>0$, the line element of an impedance trajectory is
\begin{equation}
\dd\Lambda=\frac{|\dd Z|}{\Re Z}=\frac{|\dd Y|}{\Re Y},\qquad Y=1/Z,
\label{eq:Zmetric}
\end{equation}
which is the infinitesimal form of (3); the admittance form follows because $|\dd Y|=|\dd Z|/|Z|^2$ and $\Re Y=\Re Z/|Z|^2$. The operator version is Lemma~\ref{lem:Ymetric}.

\paragraph{Impedance forms of the metric.} \emph{Scalar.} With $\gamma=(Z-Z_0)/(Z+Z_0)$:
\begin{equation}
\dd\gamma=\frac{2Z_0\,\dd Z}{(Z+Z_0)^2},\qquad 1-|\gamma|^2=\frac{|Z+Z_0|^2-|Z-Z_0|^2}{|Z+Z_0|^2}=\frac{4Z_0\Re Z}{|Z+Z_0|^2},
\end{equation}
so $2|\dd\gamma|/(1-|\gamma|^2)=|\dd Z|/\Re Z$.

\emph{Matrix.} Normalize the reference to $I$. Let $W=Z+I$, $\Gamma=(Z-I)W^{-1}=I-2W^{-1}$ and $R=\frac12(Z+Z^\dagger)\succ0$. Then 
\[
\dd\Gamma=-2\,\dd(W^{-1})=2W^{-1}\dd Z\,W^{-1}.
\]
 Expanding 
\[
\Gamma^\dagger\Gamma=(I-2W^{-\dagger})(I-2W^{-1}),
\]

\begin{equation}
I-\Gamma^\dagger\Gamma=2W^{-1}+2W^{-\dagger}-4W^{-\dagger}W^{-1}=W^{-\dagger}\bigl(2W+2W^\dagger-4I\bigr)W^{-1}=4W^{-\dagger}RW^{-1},
\end{equation}
since $2W+2W^\dagger-4I=2(Z+Z^\dagger)=4R$; in the same way $I-\Gamma\Gamma^\dagger=4W^{-1}RW^{-\dagger}$.
The matrices $U_L=2D_{\Gamma^\dagger}^{-1}W^{-1}R^{1/2}$ and $U_R=2R^{1/2}W^{-1}D_\Gamma^{-1}$ satisfy 
\[
U_LU_L^\dagger=D_{\Gamma^\dagger}^{-1}\bigl(4W^{-1}RW^{-\dagger}\bigr)D_{\Gamma^\dagger}^{-1}=D_{\Gamma^\dagger}^{-1}D_{\Gamma^\dagger}^2D_{\Gamma^\dagger}^{-1}=I
\]
 and, in the same way, $U_R^\dagger U_R=I$; being square, they are unitary. Therefore
\begin{equation}
\mathcal V_\Gamma=D_{\Gamma^\dagger}^{-1}\dd\Gamma D_\Gamma^{-1}=\tfrac12U_L\bigl[R^{-1/2}\dd Z\,R^{-1/2}\bigr]U_R,\qquad
\dd\Lambda=\bigl\|R^{-1/2}\dd Z\,R^{-1/2}\bigr\|_2,
\end{equation}
without assuming that $R$ and $Z$ commute. The same form holds for admittance matrices with $G=\frac12(Y+Y^\dagger)$.

\begin{proposition}[Two-state master inequality]\label{prop:master}
Let two tuner settings be a distance $d$ apart, and let $t_1,t_2$ be the corresponding values of any scalar selected response. Then
\begin{equation}
|t_1-t_2|^2\le\frac{\nu^2}4(1-|t_1|^2)(1-|t_2|^2),\qquad \nu=2\sinh\frac d2 .
\label{eq:master}
\end{equation}
\end{proposition}
\begin{proof}
Theorem~\ref{thm:main}(2) gives $d(t_1,t_2)\le d$, and $\sinh$ is increasing; \eqref{eq:diskdist} turns this into \eqref{eq:master}.
\end{proof}

\begin{corollary}[Switches, steps and bits]\label{cor:twostate}
Under the hypotheses of Proposition~\ref{prop:master}, with power loss ratios $L_j=|t_j|^{-2}$:
\begin{enumerate}
\item (modulator, phases free) $\nu^2\ge4(\sqrt{L_2}-\sqrt{L_1})^2/[(L_1-1)(L_2-1)]$;
\item (perfect blocking, $t_2=0$) $|t_1|\le\tanh(d/2)=(K-1)/(K+1)$, equivalently $1-|t_1|^2\ge4/(4+\nu^2)$;
\item (phase bit of step $\Delta\phi$ at equal loss $|t_j|=e^{-\ell}$) $\sinh\ell\ge2\sin(\Delta\phi/2)/\nu$;
\item (antiphase pair, $t_2=-t_1$) $|t_1|\le\tanh(d/4)=(\sqrt K-1)/(\sqrt K+1)$.
\end{enumerate}
\end{corollary}
\begin{proof}
\par\medskip\noindent\textbf{(1)}\enspace  $|t_1-t_2|\ge||t_1|-|t_2||$; with $|t_j|=L_j^{-1/2}$, 
\[
(L_1^{-1/2}-L_2^{-1/2})^2/[(1-L_1^{-1})(1-L_2^{-1})]=(\sqrt{L_2}-\sqrt{L_1})^2/[(L_1-1)(L_2-1)]
\]
 after multiplying numerator and denominator by $L_1L_2$.
\par\medskip\noindent\textbf{(2)}\enspace  With $t_2=0$: $|t_1|^2\le\sinh^2(d/2)(1-|t_1|^2)$, i.e.\ $|t_1|^2\le\tanh^2(d/2)$; and $1-\tanh^2(d/2)=\sech^2(d/2)=1/(1+\nu^2/4)$.
\par\medskip\noindent\textbf{(3)}\enspace  $|t_1-t_2|=2e^{-\ell}\sin(\Delta\phi/2)$ and $(1-e^{-2\ell})/(2e^{-\ell})=\sinh\ell$; dividing \eqref{eq:master} by $(1-e^{-2\ell})^2$ gives $\sin^2(\Delta\phi/2)/\sinh^2\ell\le\nu^2/4$.
\par\medskip\noindent\textbf{(4)}\enspace  $\pm a$ are $d(-a,a)=2\ath[2a/(1+a^2)]=4\ath a$ apart, so $4\ath a\le d$.
\end{proof}
For $\nu\gg1$, (3) gives $\ell\approx2\sin(\Delta\phi/2)/\nu$ and a dissipated fraction $1-e^{-2\ell}\approx4\sin(\Delta\phi/2)/\nu$; items (2)--(4) contain the two-state bounds of refs.~\cite{Vendik2000,Kawakami1965}, here valid for every passive structure.

\begin{proposition}[Phase travel]\label{prop:phase}
Let a scalar selected response $t=e^{-\ell+i\phi}\neq0$ have trajectory length $\Lambda_t\le\Lambda$, and let $\Phi=\int|\dd\phi|$ be the total variation of its unwrapped phase. Then
\begin{equation}
\Phi\le\Lambda\sinh\ell_{\max},\qquad \bar\ell_\phi\ge\ash\frac{\Phi}{\Lambda},\qquad \Phi_{\ell\le\ell_0}\le\Lambda\sinh\ell_0,
\label{eq:phaseSI}
\end{equation}
where $\bar\ell_\phi=\Phi^{-1}\int\ell\,|\dd\phi|$ and $\Phi_{\ell\le\ell_0}$ is the phase accumulated while $\ell\le\ell_0$. Lossless transfer of a constant-radius trajectory saturates the first two bounds and saturates the third when $\ell_0=-\ln\rho$.
\end{proposition}
\begin{proof}
$\dd t=t(-\dd\ell+i\dd\phi)$ and $1-|t|^2=1-e^{-2\ell}$, so
\[
\dd\Lambda_t=\frac{2e^{-\ell}\sqrt{\dd\ell^2+\dd\phi^2}}{1-e^{-2\ell}}=\frac{\sqrt{\dd\ell^2+\dd\phi^2}}{\sinh\ell}\ \ge\ \frac{|\dd\phi|}{\sinh\ell}.
\]
Hence $\Lambda\ge\int|\dd\phi|/\sinh\ell$. \par\medskip\noindent\textbf{(i)}\enspace  $\sinh\ell\le\sinh\ell_{\max}$ gives the first bound.\par\smallskip
 \par\medskip\noindent\textbf{(ii)}\enspace  $f(\ell)=\csch\ell$ is convex on $(0,\infty)$, since $f''=\csch\ell\,(\coth^2\ell+\csch^2\ell)>0$; by Jensen's inequality with the probability measure $|\dd\phi|/\Phi$, $\Lambda/\Phi\ge\int\csch\ell\,|\dd\phi|/\Phi\ge\csch\bar\ell_\phi$, i.e.\ $\sinh\bar\ell_\phi\ge\Phi/\Lambda$.\par\smallskip
 \par\medskip\noindent\textbf{(iii)}\enspace  Restrict the integral to the part of the path with $\ell\le\ell_0$.
\par\smallskip
 Equality: for $t=\rho e^{i\theta}$, $\dd\ell=0$ and $\ell$ is constant, so the first two bounds are equalities; choosing the threshold at that same loss also saturates the third; a circulator that routes the input to the element and back gives $F=\gamma$, so the transfer is lossless.
\end{proof}
The phase range $\max\phi-\min\phi$ never exceeds $\Phi$, so every bound holds for the range as well. The price of a full constant-loss turn at amplitude $\rho$ is $\Lambda_{360}=2\pi/\sinh(-\ln\rho)=4\pi\rho/(1-\rho^2)$.

\begin{proposition}[Routing and heralding]\label{prop:route}
Let the outputs for two tuner settings at distance $d$ be vectors $x,y$ with $P_x=\|x\|^2$, $P_y=\|y\|^2$ and normalized overlap $c=|\langle x,y\rangle|/\sqrt{P_xP_y}$. Then
\begin{equation}
1-c\sqrt{P_xP_y}\le\cosh\frac d2\,\sqrt{(1-P_x)(1-P_y)}\le\cosh\frac d2\,\bigl(1-\sqrt{P_xP_y}\bigr).
\label{eq:route}
\end{equation}
For equal efficiencies $\eta$ the required distance is $\delta_{\eta,c}=2\ach[(1-\eta c)/(1-\eta)]$, and for orthogonal outputs $1-\eta\ge\sech(d/2)=2\sqrt K/(K+1)$.
\end{proposition}
\begin{proof}
Theorem~\ref{thm:main} applied to the column $Fu$ gives $d(x,y)\le d$. By \eqref{eq:vecdist}, $\cosh(d/2)\ge|1-\langle x,y\rangle|/\sqrt{(1-P_x)(1-P_y)}$, and 
\[
|1-\langle x,y\rangle|\ge1-|\langle x,y\rangle|=1-c\sqrt{P_xP_y}.
\]
 The second inequality is $(1-P_x)(1-P_y)\le(1-\sqrt{P_xP_y})^2$, which after expansion is $P_x+P_y\ge2\sqrt{P_xP_y}$.
\par\smallskip
 With $P_x=P_y=\eta$ the first inequality becomes $(1-\eta c)/(1-\eta)\le\cosh(d/2)$. For $c=0$: $1-\eta\ge1/\cosh(d/2)=2\sqrt K/(K+1)$ by Lemma~\ref{lem:eng}(4).
\end{proof}

\begin{lemma}[Infinitesimal metric of the Hilbert ball]\label{lem:hilb}
For a differentiable vector trajectory $y(q)$ with $\|y\|<1$,
\begin{equation}
\dd\Lambda_y=2\Bigl[\frac{\|\dd y\|^2}{1-\|y\|^2}+\frac{|\langle y,\dd y\rangle|^2}{(1-\|y\|^2)^2}\Bigr]^{1/2}.
\label{eq:hilbmetric}
\end{equation}
\end{lemma}
\begin{proof}
Let $N=1-\|y\|^2$ and $a=\langle y,\dd y\rangle$. By \eqref{eq:vecdist},
\[
\cosh^2\frac{\dd\Lambda}2=\frac{|N-a|^2}{N\,(N-2\Re a-\|\dd y\|^2)}=\frac{N^2-2N\Re a+|a|^2}{N^2-2N\Re a-N\|\dd y\|^2}=1+\frac{|a|^2+N\|\dd y\|^2}{N^2}+o(\|\dd y\|^2).
\]
With $\cosh^2(u/2)=1+u^2/4+o(u^2)$, $\dd\Lambda^2/4=\|\dd y\|^2/N+|a|^2/N^2$.
\end{proof}

\begin{corollary}[Fubini--Study bound]\label{cor:FS}
Write $y=\sqrt P\,\psi$ with $\|\psi\|=1$ and $P$ constant along the trajectory. The Fubini--Study length $L_{\rm FS}=\int\dd s_{\rm FS}$, $\dd s_{\rm FS}^2=\|\dd\psi\|^2-|\langle\psi,\dd\psi\rangle|^2$ \cite{Bengtsson2006}, satisfies
\begin{equation}
L_{\rm FS}\le\frac{\Lambda}2\sqrt{\frac{1-P}{P}} .
\label{eq:FS}
\end{equation}
\end{corollary}
\begin{proof}
$\|\dd y\|^2=P\|\dd\psi\|^2\ge P\,\dd s_{\rm FS}^2$, so by \eqref{eq:hilbmetric} $\dd\Lambda_y\ge2\sqrt{P/(1-P)}\,\dd s_{\rm FS}$. Integrate and use $\Lambda_y\le\Lambda$.
\end{proof}

\paragraph{Attainment.}
\begin{lemma}[Lossless two-ports realize every automorphism]\label{lem:aut}
For $a\in\D$ and real $\theta$, the unitary two-port
$S=\bigl[\begin{smallmatrix}-e^{i\theta}a&e^{i\theta}b\\ b&\bar a\end{smallmatrix}\bigr]$, $b=\sqrt{1-|a|^2}$, terminated at port~2 by $\gamma$, has $F(\gamma)=e^{i\theta}(\gamma-a)/(1-\bar a\gamma)$. Every automorphism of $\D$ has this form.
\end{lemma}
\begin{proof}
By \eqref{eq:F}, 
\[
F=-e^{i\theta}a+e^{i\theta}b^2\gamma/(1-\bar a\gamma)=e^{i\theta}[-a+|a|^2\gamma+(1-|a|^2)\gamma]/(1-\bar a\gamma).
\]
 The columns $(-e^{i\theta}a,b)$ and $(e^{i\theta}b,\bar a)$ have unit norm and inner product $-\bar ab+b\bar a=0$, so $S$ is unitary. That every automorphism is $e^{i\theta}\varphi_a$ is classical \cite{Ahlfors1973}.
\end{proof}

\begin{lemma}[Transitivity on pairs]\label{lem:trans}
If $d(x_1,x_2)=d(y_1,y_2)$, some automorphism maps $x_1\mapsto y_1$ and $x_2\mapsto y_2$.
\end{lemma}
\begin{proof}
$\varphi_{x_1}$ maps $x_1\mapsto0$ and $x_2$ to a point of modulus $\tanh(d/2)$; a rotation brings it to the positive real axis. Doing the same for $(y_1,y_2)$ and composing the first map with the inverse of the second gives the automorphism.
\end{proof}

\begin{lemma}[Two-point attainment]\label{lem:pair}
Let $d(\gamma_1,\gamma_2)=d$ and let $w_1,w_2\in\D$ satisfy $d(w_1,w_2)=d'\le d$. A passive two-port terminated by the tuner maps $\gamma_j\mapsto w_j$; if $d'=d$ the two-port can be lossless.
\end{lemma}
\begin{proof}
For $d=0$ a fixed matched load realizes the coincident targets, and a disk automorphism can realize any prescribed coincident interior pair without structural loss. For $d>0$, by Lemma~\ref{lem:trans} an automorphism takes $(\gamma_1,\gamma_2)$ to $(-s,s)$ with $s=\tanh(d/4)$ (these are $4\ath s=d$ apart).\par\smallskip
 A matched attenuator, $S_{11}=S_{22}=0$, $S_{12}=S_{21}=\sqrt\tau$, is passive for $0\le\tau\le1$ and presents $\tau\gamma$ when terminated by $\gamma$; with $\tau=\tanh(d'/4)/\tanh(d/4)$ the pair becomes $(-s',s')$, $s'=\tanh(d'/4)$.
\par\smallskip
 A second automorphism takes $(-s',s')$ to $(w_1,w_2)$ (Lemma~\ref{lem:trans}).\par\smallskip
 Each step is a passive two-port (Lemma~\ref{lem:aut} for the automorphisms), and a cascade of passive two-ports is a passive two-port (the star product of contractions is a contraction, Lemma~\ref{lem:exist}). If $d'=d$, $\tau=1$ and all stages are lossless.
\end{proof}

\paragraph{Transmission responses.} Let a $90^\circ$ coupler have input and output on one isolated port pair and two identical reflective arms of reflection $\Gamma_a$ on the other. The input is then matched and $S_{21}=e^{i\theta_h}\Gamma_a$ with a fixed phase $\theta_h$. Each arm is a passive two-port terminating one copy of the element, so Lemma~\ref{lem:pair} applies to the transmission. The two arms are driven together and, by Lemma~\ref{lem:block}, count once. Consequently every two-state bound of Corollary~\ref{cor:twostate} is attained, in reflection and in transmission.

\begin{lemma}[Largest Euclidean separation]\label{lem:sep}
If $d(x,y)=d$, then $|x-y|\le2\tanh(d/4)$, with equality for $x=-y=\tanh(d/4)e^{i\alpha}$.
\end{lemma}
\begin{proof}
Let $a=|x|$, $b=|y|$, $s=a+b$. On one hand $|x-y|\le s$. On the other, \eqref{eq:diskdist} gives $|x-y|=\sinh(d/2)\sqrt{(1-a^2)(1-b^2)}$, and by AM--GM followed by $a^2+b^2\ge s^2/2$, $(1-a^2)(1-b^2)\le[1-(a^2+b^2)/2]^2\le(1-s^2/4)^2$. Hence $|x-y|\le\min\{s,\sinh(d/2)(1-s^2/4)\}$.
\par\smallskip
 The first argument increases and the second decreases in $s$, so the minimum is largest where they are equal: $s=2t$ with $t/(1-t^2)=\sinh(d/2)/2$. Since $\tanh u/(1-\tanh^2u)=\sinh(2u)/2$, $t=\tanh(d/4)$. The antipodal pair attains it.
\end{proof}

\note{Supplementary Note 5. From Maxwell's equations to a terminated passive structure}
This note proves Theorem~1 of the main text. No discretization is used.

\paragraph{Setting.} Fix $\omega>0$. Let $V\subset\mathbb R^3$ be a bounded Lipschitz domain, $H_V=L^2(V;\mathbb C^3)$ with $\langle f,g\rangle=\int_Vf^\dagger g\,\dd^3r$, and let $H_{\rm e}$ be the Hilbert space of power-normalized amplitudes of the external channels (guided modes, free-space modes or ports), so that the power carried is $\|a\|^2$.

\par\medskip\noindent \emph{(H1) Tunable material.} For each control value $q$ the permittivity $\varepsilon(\mathbf r;q)\in\mathbb C^{3\times3}$ is measurable in $\mathbf r$, $\|\varepsilon(\mathbf r;q)\|\le M$, and its anti-Hermitian part satisfies 
\[
\varepsilon_a=(\varepsilon-\varepsilon^\dagger)/2i\succeq c\,I
\]
 with $c>0$ for almost every $\mathbf r\in V$. The map $q\mapsto\varepsilon(\cdot;q)\in L^\infty(V;\mathbb C^{3\times3})$ is piecewise $C^1$. The material is local: the polarization at $\mathbf r$ depends only on the field at $\mathbf r$.

\par\medskip\noindent \emph{(H2) Passive background.} Everything else---the vacuum permittivity $\varepsilon_0$ inside $V$, all fixed media, conductors, nonreciprocal elements, sources and detectors---forms a linear background in which an impressed current $\mathbf J\in H_V$ and incident amplitudes $a\in H_{\rm e}$ produce outgoing amplitudes $b$ and a field in $V$,
\begin{equation}
b=B_{\rm ee}a+B_{\rm eJ}\mathbf J,\qquad \mathbf E|_V=B_{\rm Ea}a-Z_b\mathbf J,
\label{eq:bg}
\end{equation}
with bounded operators, and the background is passive: the power entering it, $\|a\|^2$ from the channels plus $-\frac12\Re\langle\mathbf E,\mathbf J\rangle$ delivered by the current, is at least the power $\|b\|^2$ leaving it. With $a=0$ this gives $\Re\langle\mathbf J,Z_b\mathbf J\rangle\ge0$: $Z_b$ is accretive.

For a vacuum background, $Z_b$ is the electric volume-integral operator, whose boundedness on $L^2(V;\mathbb C^3)$ for Lipschitz domains, including its strongly singular part, is established in \cite{Costabel2010}; Weiss and Staffans show that Maxwell's equations with passive boundary conditions form a scattering-passive linear system \cite{WeissStaffans2013,Staffans2012}. For a general background, (H2) is the statement that the background scattering problem with impressed currents is well posed and does not create energy.

\paragraph{The tuner as a multiplication operator.} Write the field in $V$ as driving the excess polarization current $\mathbf J=-i\omega(\varepsilon-\varepsilon_0)\mathbf E$, the source of the volume-integral formulation. Define 
\[
(Y_qf)(\mathbf r)=-i\omega[\varepsilon(\mathbf r;q)-\varepsilon_0]f(\mathbf r)
\]
 on $H_V$. Then $\mathbf J=Y_q\mathbf E$, $Y_q$ is bounded, and
\begin{equation}
\tfrac12(Y_q+Y_q^\dagger)=\omega\,\varepsilon_a(\cdot;q)\succeq\omega c\,I,
\label{eq:ReY}
\end{equation}
because the Hermitian $\varepsilon_0I$ cancels. The tuner absorbs 
\[
\frac12\Re\langle\mathbf E,\mathbf J\rangle=\frac\omega2\langle\mathbf E,\varepsilon_a\mathbf E\rangle\ge0,
\]
 exactly the power the background loses to it.

\paragraph{Waves at the tuner port.} Fix $G>0$ and define on $H_V$
\begin{equation}
a_{\rm t}=\frac{\sqrt G\,\mathbf E+\mathbf J/\sqrt G}{2\sqrt2},\qquad b_{\rm t}=\frac{\sqrt G\,\mathbf E-\mathbf J/\sqrt G}{2\sqrt2},\qquad \|a_{\rm t}\|^2-\|b_{\rm t}\|^2=\tfrac12\Re\langle\mathbf E,\mathbf J\rangle .
\label{eq:waves}
\end{equation}
Here $a_{\rm t}$ is the wave incident on the tuner; the letters $a_{\rm t},b_{\rm t}$ are therefore exchanged relative to Supplementary Note~1, where $b_{\rm t}$ strikes the tuner. The tuner relation $\mathbf J=Y\mathbf E$ gives $b_{\rm t}=\Gamma a_{\rm t}$ with
\begin{equation}
\Gamma=(G-Y)(G+Y)^{-1}.
\label{eq:Gamma}
\end{equation}

\begin{lemma}\label{lem:Gstrict}
$G+Y$ is invertible with $\|(G+Y)^{-1}\|\le1/G$, and $\|\Gamma\|<1$.
\end{lemma}
\begin{proof}
$\Re\langle f,(G+Y)f\rangle\ge G\|f\|^2$, so $G+Y$ is bounded below and, together with its adjoint, invertible (Lax--Milgram), with the stated bound. Since $G$ is scalar, $G\pm Y$ commute, and 
\[
(G+Y)^\dagger(G+Y)-(G-Y)^\dagger(G-Y)=2G(Y+Y^\dagger),
\]
 so
\begin{equation}
I-\Gamma^\dagger\Gamma=4G(G+Y)^{-\dagger}\,\Re Y\,(G+Y)^{-1}\succeq\frac{4G\omega c}{(G+\|Y\|)^2}\,I .
\end{equation}
\end{proof}

\begin{lemma}[The background is a passive structure]\label{lem:net}
The map $(a,b_{\rm t})\mapsto(b,a_{\rm t})$ defined by \eqref{eq:bg} and \eqref{eq:waves} is a bounded contraction $S$ on $H_{\rm e}\oplus H_V$.
\end{lemma}
\begin{proof}
Eliminating $\mathbf E$ from $b_{\rm t}$ with \eqref{eq:bg}: 
\[
2\sqrt2\,b_{\rm t}=\sqrt G\,B_{\rm Ea}a-G^{-1/2}(GZ_b+I)\mathbf J.
\]
 Since $\Re(GZ_b+I)\succeq I$, $GZ_b+I$ is invertible, so $\mathbf J$, then $\mathbf E$, $b$ and $a_{\rm t}$ are bounded linear functions of $(a,b_{\rm t})$. By \eqref{eq:waves} and the passivity in (H2),

\[
\|a\|^2+\|b_{\rm t}\|^2-\|b\|^2-\|a_{\rm t}\|^2=\|a\|^2-\|b\|^2-\tfrac12\Re\langle\mathbf E,\mathbf J\rangle\ge0.
\]

\end{proof}
The device is thus exactly the terminated structure \eqref{eq:F} with tuner \eqref{eq:Gamma} on $H_{\rm t}=H_V$, and Theorem~\ref{thm:main} applies.

\begin{lemma}[Multiplication operators]\label{lem:mult}
Let $M(\mathbf r)$ be a measurable, essentially bounded $3\times3$ matrix function on $V$ and $(Mf)(\mathbf r)=M(\mathbf r)f(\mathbf r)$ on $H_V$. Then $\|M\|=\esssup_{\mathbf r\in V}\|M(\mathbf r)\|$. Sums, products, adjoints, inverses (when the pointwise inverse is essentially bounded) and continuous functions of self-adjoint multiplication operators are multiplication operators by the corresponding pointwise expressions.
\end{lemma}
\begin{proof}
Let $m=\esssup\|M(\mathbf r)\|$. For every $f$, 
\[
\|Mf\|^2=\int_V|M(\mathbf r)f(\mathbf r)|^2\le m^2\int_V|f|^2,
\]
 so $\|M\|\le m$. Conversely, fix $\epsilon>0$. Choose a countable dense set $\{v_k\}$ of unit vectors in $\mathbb C^3$; the sets 
\[
E_k=\{\mathbf r:|M(\mathbf r)v_k|>m-\epsilon\}
\]
 are measurable, and their union has positive measure because $\|M(\mathbf r)\|=\sup_k|M(\mathbf r)v_k|$ exceeds $m-\epsilon$ on a set of positive measure.\par\smallskip
 Pick $k$ with $|E_k|>0$ and $f=\mathbf 1_{E_k}v_k/|E_k|^{1/2}$; then $\|f\|=1$ and $\|Mf\|>m-\epsilon$.
\par\smallskip
 The algebraic statements hold pointwise almost everywhere, and the continuous functional calculus of a self-adjoint multiplication operator acts pointwise on its values.
\end{proof}

\begin{lemma}[Admittance form of the metric]\label{lem:Ymetric}
For $\Gamma$ given by \eqref{eq:Gamma},
\[2\|D_{\Gamma^\dagger}^{-1}\dd\Gamma\,D_\Gamma^{-1}\|=\|(\Re Y)^{-1/2}\dd Y(\Re Y)^{-1/2}\|,\]
and $d(\Gamma_1,\Gamma_2)$ depends on $Y_1,Y_2$ only, not on $G$.
\end{lemma}
\begin{proof}
$\dd\Gamma=-2G(G+Y)^{-1}\dd Y(G+Y)^{-1}$. With $A=2\sqrt G(\Re Y)^{1/2}(G+Y)^{-1}$ and $B=2\sqrt G(G+Y)^{-1}(\Re Y)^{1/2}$ one has $I-\Gamma^\dagger\Gamma=A^\dagger A$ and $I-\Gamma\Gamma^\dagger=BB^\dagger$ (as in Lemma~\ref{lem:Gstrict}). $A$ and $B$ are invertible, so by polar decomposition $D_\Gamma^{-1}=A^{-1}U_1$ and $D_{\Gamma^\dagger}^{-1}=U_2B^{-1}$ with unitary $U_1,U_2$.\par\smallskip
 Then 
\[
D_{\Gamma^\dagger}^{-1}\dd\Gamma D_\Gamma^{-1}=-\frac12U_2(\Re Y)^{-1/2}\dd Y(\Re Y)^{-1/2}U_1.
\]
 Changing $G$ composes $\Gamma$ with an automorphism of the operator ball, which preserves \eqref{eq:dist}.
\end{proof}

\begin{theorem}[Theorem~1 of the main text]\label{thm:mat}
Under (H1)--(H2), every response of the device satisfies, along every trajectory and for every pair of control values,
\begin{equation}
\dd\bar\Lambda_F\le\esssup_{\mathbf r\in V}\bigl\|\varepsilon_a^{-1/2}\,\dd\varepsilon\,\varepsilon_a^{-1/2}\bigr\|,\qquad
\bar d\bigl(F(q_1),F(q_2)\bigr)\le\esssup_{\mathbf r\in V}d\bigl(\varepsilon(\mathbf r;q_1),\varepsilon(\mathbf r;q_2)\bigr),
\label{eq:matthm}
\end{equation}
where the pointwise distance is that of the $3\times3$ admittances $-i\omega(\varepsilon-\varepsilon_0)$. For isotropic media the line element is $|\dd\varepsilon|/\varepsilon''$ and the two-state distance is $2\ash(\nu/2)$ with $\nu^2=|\varepsilon_1-\varepsilon_2|^2/(\varepsilon_1''\varepsilon_2'')$.
\end{theorem}
\begin{proof}
By Lemma~\ref{lem:Ymetric}, 
\[
\dd\Lambda_\Gamma=\|(\Re Y)^{-1/2}\dd Y(\Re Y)^{-1/2}\|.
\]
 This operator is multiplication by the matrix function $\varepsilon_a^{-1/2}\dd\varepsilon\,\varepsilon_a^{-1/2}$ ($\omega$ cancels), and the norm of a multiplication operator on $L^2(V;\mathbb C^3)$ is the essential supremum of the pointwise matrix norms.\par\smallskip
 Likewise the operator in \eqref{eq:dist} for two multiplication operators is multiplication by the pointwise operator, so $d(\Gamma_1,\Gamma_2)$ is the essential supremum of pointwise distances. Apply Theorem~\ref{thm:main} to $rF$, then take the increasing limit in Note~1.
\par\smallskip
 This proves both statements without an inverse defect for a norm-one scattering operator.\par\smallskip
 For an isotropic medium the matrix is $(|\dd\varepsilon|/\varepsilon'')\times$unitary, and Lemma~\ref{lem:eng}(3) with $Z\to Y$ gives $\nu$.
\end{proof}

\paragraph{Remarks on the domain of validity.}
\par\medskip\noindent \emph{Intensivity.} The line element does not depend on the volume, shape or position of $V$ or on the field distribution: at each value of the control only the largest pointwise excursion of $\varepsilon$ in units of its absorption enters. Applying the same local trajectory $\varepsilon(q)$ to a larger region therefore leaves the budget unchanged. Regions tuned one after another along the control path do add, because the budget is the integral along the path of the pointwise maximum, $\int\esssup_V|\dd\varepsilon|/\varepsilon''$. Points where the permittivity does not change contribute nothing to $\dd\Lambda$ but must still satisfy $\varepsilon_a\succeq c$; if they do not, they may be assigned to the background (which remains passive). A translating sharp material interface can give a finite $L^\infty$ change under an arbitrarily small displacement. Such a sweep lies outside the path hypothesis (H1). Its endpoints still satisfy the two-state theorem if both are bounded and uniformly absorbing in $V$.

\par\medskip\noindent \emph{Fixed parts.} Any fixed Hermitian part of $\varepsilon$ may be moved into the background without changing any length. A fixed absorbing part may be kept in the tuner (the tighter bound) or moved to the background (a looser but valid bound, provided the remaining tuner is still strictly absorbing).

\par\medskip\noindent \emph{Anisotropy and polarization coupling.} The tensor form covers every local anisotropic medium, including a liquid crystal whose director rotates: rotation of principal axes enters through the off-diagonal part of $\dd\varepsilon$. The local tensor accounts for polarization mixing in the tuner. Additional fixed polarization mixing enters through the background.

\par\medskip\noindent \emph{Magnetic and bianisotropic media.} A tunable permeability adds the magnetic current $-i\omega(\mu-\mu_0)\mathbf H$ and a second block; by \eqref{eq:block} the larger of the electric and magnetic line elements enters. A local bianisotropic medium is a $6\times6$ pointwise admittance with the same theorem.

\par\medskip\noindent \emph{Conducting sheets.} A sheet of conductivity $\sigma$ is modelled as a layer of thickness $h>0$ with $\varepsilon=\varepsilon_b+i\sigma/(\omega h)$; then $|\dd\varepsilon|/\varepsilon''=|\dd\sigma|/\Re\sigma$ when the host is lossless, for every $h$. The bound therefore holds for every finite thickness and does not depend on it; we do not treat the singular surface-operator limit $h\to0$ separately.

\par\medskip\noindent \emph{Spatial dispersion.} For a nonlocal medium $Y$ is an integral operator. Theorem~\ref{thm:main} still applies with $\dd\Lambda=\|(\Re Y)^{-1/2}\dd Y(\Re Y)^{-1/2}\|$ provided $\Re Y\succeq c>0$, but this operator norm is no longer a pointwise supremum, and the intensive property can fail.

\par\medskip\noindent \emph{Frequency dispersion.} The theorem is stated at one frequency and holds at each frequency with $\varepsilon(\omega)$; across a band the worst frequency decides.

\par\medskip\noindent \emph{Discretization.} Partitioning $V$ into cells makes $Y$ block diagonal with one block per cell; \eqref{eq:block} then reproduces the cell-wise maximum used in earlier work. The continuum theorem makes the discretization and its limit unnecessary.

\par\medskip\noindent \emph{Outside the theorem.} Nonlinear media, gain media ($\varepsilon_a\not\succeq0$), and materials modulated during propagation.

\paragraph{Which part of the material reaches the detected mode?}
Use the resolvents $R_\Gamma,L_\Gamma$ of Note~1. For unit illumination $u$ and unit collection mode $v$, put $A_j=D_{\Gamma_j}R_{\Gamma_j}\Ste$ and 
\[
B_j=D_{\Gamma_j^\dagger}L_{\Gamma_j}^\dagger\Set^\dagger.
\]
 Then $a_2=|A_2u|^2$ and $a_1^{\rm adj}=|B_1v|^2$ are the local forward and adjoint absorbed fractions by Eqs.~\eqref{eq:right}--\eqref{eq:left}. The second ordering of Eq.~\eqref{eq:fd}, obtained by interchanging the settings, reads 
\[
F_2-F_1=\Set L_{\Gamma_1}(\Gamma_2-\Gamma_1)R_{\Gamma_2}\Ste.
\]
 Insert the defect factors on both sides of the material difference. With $W_j=G+Y_j$, the identity 
\[
\Gamma_2-\Gamma_1=-2G W_1^{-1}(Y_2-Y_1)W_2^{-1}
\]
 and the polar decompositions of Lemma~\ref{lem:Ymetric} give
\[
 \bigl\|D_{\Gamma_1^\dagger}^{-1}(\Gamma_2-\Gamma_1)D_{\Gamma_2}^{-1}\bigr\|_{\mathbf r}
 =\tfrac12\|\varepsilon_{a,1}^{-1/2}(\varepsilon_2-\varepsilon_1)
                      \varepsilon_{a,2}^{-1/2}\|_{\mathbf r}.
\]
Here each norm acts on the three polarization components at $\mathbf r$. Pointwise Cauchy--Schwarz followed by integration gives the overlap bound of the main text with this norm as the local weight. The adjoint experiment uses $S^\dagger,\Gamma_1^\dagger$, so the argument also covers nonreciprocal surroundings.

\paragraph{A dielectric film at a field antinode.}
At normal incidence, put a uniform, nonmagnetic film of thickness $L$ in front of a lossless spacer backed by a mirror. The spacer has quarter-wave optical thickness at the probe frequency. For a perfect electric mirror it presents zero admittance at the rear face of the film, an electric-field antinode. A lossy back reflector presents a fixed admittance $b$ with $\Re b\geq0$. Admittances here are in units of the vacuum admittance, $\varepsilon$ is relative permittivity, $n=\sqrt\varepsilon$ with $\Im n>0$, $s=k_0L$, and a lossless front network matches the device at the chosen operating point. In the transverse plane use unit area, or a periodic cell in the normal-incidence sector. With $f(z)=E(z)/E(0)$ the exact Maxwell solution satisfies
\[
 f''+k_0^2\varepsilon f=0,\quad f(0)=1,\quad f'(L)=ik_0 b f(L),\qquad
 y=\frac{f'(0)}{ik_0}=\frac{b-i n\tan(ns)}{1-i(b/n)\tan(ns)} .
\]
Multiplying the field equation by $\bar f$ and integrating gives 
\[
\Re y=k_0\varepsilon''\int_0^L|f|^2\dd z+\Re b\,|f(L)|^2.
\]
 The second term is the power lost into the backing, including transmission through an imperfect rear reflector. For a uniform material change the Wronskian obeys 
\[
(f\dot f'-f'\dot f)'=-k_0^2\dot\varepsilon f^2.
\]
 Its rear value vanishes since the backing is fixed. Thus $\dot y=-ik_0\dot\varepsilon\int_0^L f^2\dd z$. At the front match $r=0$ and $2|\dot r|=|\dot y|/\Re y$ by invariance of the scalar half-plane metric. The coherent homodyne information is $4\bar N|\dot r|^2$. Dividing by the material coefficient gives the field ratio in the main text with $\eta_V=k_0\varepsilon''\int|f|^2/\Re y$. One factor of $\eta_V$ remains if information is divided by the photons absorbed in the film.

For $b=0$, $f(z)=\cos[k_0 n(L-z)]/\cos(ns)$ and 
\[
y=-in\tan(ns)=-is\varepsilon+O(s^3).
\]
 For a match at $\varepsilon_m$ the reflection, up to a fixed phase, is $(y-y_m)/(y+\bar y_m)$. It approaches $(\varepsilon-\varepsilon_m)/(\varepsilon-\bar\varepsilon_m)$, including its first derivative uniformly on compact subsets of $\Im\varepsilon>0$ by the convergent tangent expansion. This map has line element $|\dd\varepsilon|/\varepsilon''$. A single-frequency lossless match can therefore approach the material distance and the length of a prescribed smooth trajectory. The bare film absorbs $4\Re y/|1+y|^2=4\varepsilon''s+O(s^2)$. Placing it directly against the perfect electric mirror would give $y=in\cot(ns)$ and bare absorptance $(4/3)\varepsilon''s^3+O(s^5)$. The spacer removes the node penalty.

These limits require a family of matches. Rotating the bare reflection to the positive real axis gives real load admittance $(1-|r|)/(1+|r|)$, asymptotic to $\varepsilon_m''s$ at the antinode and to $\varepsilon_m''s^3/3$ at the node. A single quarter-wave transformer would require an index equal to the square root of this admittance, or its reciprocal for the opposite rotation. With bounded refractive indices one can instead increase the reflectivity of a dielectric input mirror and tune the cavity phase. Critical coupling equates its leakage per round trip to the internal loss. For a single resonance with finite nonzero round-trip group delay $\tau_{\rm rt}$, the power linewidth scales as the round-trip loss divided by $\tau_{\rm rt}$ in the small-loss limit. It thus narrows in proportion to $s$ for the antinode configuration with negligible parasitic loss, and to $s^3$ for a node configuration with the same round-trip assumptions. At fixed incident intensity $I_{\rm in}$, the ideal matched antinode film has $|E(0)|^2\sim2I_{\rm in}/(\omega\varepsilon_0\varepsilon_m''L)$ by power balance. A finite bandwidth or peak-field requirement constrains this limit.

With fixed $\Re b>0$, $f\to1$ and $\eta_V\sim\varepsilon''s/\Re b$ as $L\to0$. The film then loses its share of the absorbed power, even if the total reflection vanishes. For example, an air spacer and a backing with field reflection $-\sqrt{0.99}$ give 
\[
b=(1-\sqrt{0.99})/(1+\sqrt{0.99})\simeq0.00251
\]
 at the design frequency. For the pristine amorphous GST index $3.89+0.02i$ of Note~6, film and backing losses are comparable at 
\[
L\simeq b/(k_0\varepsilon'')\simeq4
\]
~nm at $1550$~nm. This leading thin-film estimate uses the measured bulk-film optical constants and a specified mirror model. The exact admittance above applies at finite thickness with the actual film and backing constants.

\note{Supplementary Note 6. Budgets of material tuning mechanisms}
With $\varepsilon=(n+ik)^2$, $\dd\varepsilon=2\tilde n\,\dd\tilde n$ and $\varepsilon''=2nk$, so
\begin{equation}
\dd\Lambda=\frac{|\dd\varepsilon|}{\varepsilon''}=\sqrt{1+\frac{k^2}{n^2}}\ \frac{\sqrt{\dd n^2+\dd k^2}}{k}.
\label{eq:index}
\end{equation}
\par\medskip\noindent \emph{Index tuning at constant $k$}: 
\[
\Lambda=(1/k)\int\sqrt{1+k^2/n^2}\,\dd n=(\Delta n/k)[1+O(k^2/n^2)];
\]
 between end states 
\[
\nu=|n_2-n_1|\sqrt{(n_2+n_1)^2+4k^2}/(2k\sqrt{n_1n_2}),
\]
 which reduces to $\Delta n/k$ for weak extinction and a small fractional index swing. With power absorption $\alpha=2k_0k$, the phase over one absorption length is $k_0\Delta n/\alpha=\Lambda/2$.
\par\medskip\noindent \emph{Pockels effect}: For a monotone sweep, let $\Delta E=|E_2-E_1|$ be the field swing ($2E_0$ for a sweep from $-E_0$ to $+E_0$). The index swing is $\Delta n=n^3|r|\Delta E/2$ to first order in the field, giving $\Lambda\approx n^3|r|\Delta E/(2k)$ for $k\ll n$.
\par\medskip\noindent \emph{Loss-coupled tuning}: For monotone $n$ and constant $\zeta>0$, $\dd k=\zeta|\dd n|$ gives $\Lambda=\sqrt{1+\zeta^{-2}}\ln(k_1/k_0)$ to first order in $k/n$, and 
\[
\nu\approx\sqrt{1+\zeta^{-2}}(k_1-k_0)/\sqrt{k_0k_1};
\]
 free-carrier dispersion and absorption in silicon \cite{Soref1987,Reed2010} have this structure when both are linear in carrier density.

The hole contribution in the Soref--Bennett model need not have constant slope. A rotating liquid-crystal director requires the tensor metric in Note~5.
\par\medskip\noindent \emph{Two-state materials}: phase-change alloys \cite{Wuttig2017,Zhang2019,Delaney2020,Rios2015,Abdollahramezani2020} and gated oxides \cite{Huang2016} are characterized by 
\[
\nu^2=|\varepsilon_1-\varepsilon_2|^2/(\varepsilon_1''\varepsilon_2'')
\]
 at each point, maximized over the switched volume; intermediate crystallization states add points between them.

\paragraph{Graphene modulators.} Tamagnone \emph{et al.} \cite{Tamagnone2014} define $\gamma_M=|\sigma_A-\sigma_B|^2/(4\Re\sigma_A\Re\sigma_B)$ and prove $(|t_A|-|t_B|)^2/[(1-|t_A|^2)(1-|t_B|^2)]\le\gamma_M$ for every passive structure around the sheet. By Supplementary Note~5, $\gamma_M=\nu^2/4=\sinh^2(d/2)$, and their inequality is \eqref{eq:master} after $|t_A-t_B|\to||t_A|-|t_B||$, which discards the phase difference.

\paragraph{Phase and amplitude actuators.} Zanotto \emph{et al.} \cite{Zanotto2015} define 
\[
\gamma_{\rm mat}=\max_{\mathbf r}|\varepsilon_I-\varepsilon_{II}|^2/(4\varepsilon_I''\varepsilon_{II}'')=\sinh^2(d_V/2).
\]
 For antiphase outputs of amplitudes $a,b$, \eqref{eq:master} gives $(a+b)^2/[(1-a^2)(1-b^2)]\le\gamma_{\rm mat}$; with $m=\min(a,b)$, $(a+b)^2\ge4m^2$ and $(1-a^2)(1-b^2)\le(1-m^2)^2$, which yields their phase-actuator bound $4T_{\min}/(1-T_{\min})^2\le\gamma_{\rm mat}$. Their amplitude-actuator bound follows from the modulator form of \eqref{eq:master}. Their supplementary multiport Maxwell inequality already retains the complex difference for unequal moduli. Theorem~\ref{thm:mat} gives the operator trajectory law for anisotropic media in passive, possibly nonreciprocal surroundings.

\paragraph{A full turn of reflected phase in gated indium tin oxide.}
For a Drude film write 
\[
\varepsilon=\varepsilon_\infty-AN/[\omega(\omega+i/\tau)],
\]
 with real $\varepsilon_\infty$, carrier density $N>0$, and fixed $A,\tau>0$. The same Drude term changes both parts of the permittivity, giving 
\[
|\partial_q\varepsilon|/\varepsilon''=\sqrt{1+\omega^2\tau^2}\,|\partial_q\ln N|.
\]
 Additional fixed absorption lowers this ratio. In a spatially varying layer the quantity to integrate over gate bias $q$ is the largest local value of $|\partial_q\ln N|$ at each bias. If that maximum stays at the interface and its density varies monotonically from $N_0$ to $fN_0$, the material budget and the minimum power reflectance $R_{\min}$ on a full phase turn obey
\[
 \Lambda=\sqrt{1+\omega^2\tau^2}\,\ln f,\qquad
 R_{\min}\le \exp[-2\ash(2\pi/\Lambda)] .
\]
The second relation follows from $\ell_{\max}=-\tfrac12\ln R_{\min}$. In Huang \emph{et al.}\cite{Huang2016}, the calculated interfacial accumulation reaches $f\simeq5$ over a modeled $0$--$6$~V swing, whereas the measured half-turn occurred near $2.5$~V, before oxide breakdown near $2.5$--$3$~V. Taking $\tau=5.6858$~fs as a fixed Drude model parameter over the sweep gives $\Lambda=11.24$ and $R_{\min}\lesssim0.344$ at $1550$~nm. Taking a damping rate of $1.8\times10^{14}$~s$^{-1}$ instead gives $0.336$. For any prescribed minimum reflectance $R_*$ throughout a full turn, the same inequality gives the necessary swing $f\ge\exp\{4\pi\sqrt{R_*}/[(1-R_*)\sqrt{1+\omega^2\tau^2}]\}$ under this monotone Drude model.

\paragraph{A binary phase step in a phase-change film.}
For a switch between amorphous and crystalline $\mathrm{Ge_2Sb_2Te_5}$ (GST), the endpoint indices give the bound directly. Set $\varepsilon_j=(n_j+ik_j)^2$ and 
\[
\nu=|\varepsilon_c-\varepsilon_a|/\sqrt{\varepsilon_a''\varepsilon_c''}.
\]
 For a $\pi$ step the preceding actuator inequality gives a worst-state insertion loss of at least $(20/\ln 10)\ash(2/\nu)$~dB. At $1550$~nm, ellipsometry on pristine GST gives $3.89+0.02i$ and $6.63+1.09i$ for the amorphous and crystalline states in our field convention\cite{ZhengGST2018}. These values give $\nu=20.75$ and a loss floor of $0.84$~dB. The amorphous extinction coefficient matters even when it is small: holding the other three optical constants fixed and doubling $k_a$ from $0.02$ to $0.04$ raises the floor to $1.18$~dB. The same study attributes much of the extra attenuation in patterned amorphous GST to scattering. The material budget calls for the local absorption measured in the film. Only the two endpoint states enter this calculation; a continuous sweep also requires the trajectory between them.

\paragraph{Silicon free-carrier plasma dispersion at $1550$~nm.}
In the empirical Soref--Bennett relations at $\lambda=1.55\,\mu\mathrm m$ \cite{Soref1987}, free-electron modulation obeys $\Delta n_e=-8.8\times10^{-22}\Delta N_e$ and 
\[
\Delta\alpha_e=8.5\times10^{-18}\Delta N_e~\mathrm{cm}^{-1}
\]
 (with carrier densities in $\mathrm{cm}^{-3}$ and $\Delta k=\lambda\Delta\alpha/(4\pi)$). In the carrier-absorption-limited case (no additional fixed background absorption, which would lower the budget), both index and absorption scale linearly with $N_e$, giving a constant slope $\zeta_e=\dd k_e/|\dd n_e|=0.1191$ and path budget 
\[
\Lambda_e=\sqrt{1+\zeta_e^{-2}}\ln(N_1/N_0)=8.453\ln(N_1/N_0)
\]
 at weak extinction. A tenfold electron-density sweep therefore supplies $\Lambda_e=19.46$, setting a synchronous $\pi$-sweep loss floor of $\ell_\pi\ge0.161$~Np ($1.40$~dB; $0.317$~Np or $2.76$~dB for $2\pi$). For holes, $\Delta n_h=-8.5\times10^{-18}(\Delta N_h)^{0.8}$ and 
\[
\Delta\alpha_h=6.0\times10^{-18}\Delta N_h~\mathrm{cm}^{-1},
\]
 so $|\dd n_h/\dd N_h|\propto N_h^{-0.2}$ while $k_h\propto N_h$. Integrating the full line element Eq.~\eqref{eq:index} numerically (keeping $\dd k_h^2$) gives $\Lambda_h=67.54$ (leading index-only term $67.50$) and $\ell_\pi\ge0.0465$~Np ($0.40$~dB) from $10^{17}$ to $10^{18}~\mathrm{cm}^{-3}$, and $\Lambda_h=107.00$ (leading term $106.98$) and $\ell_\pi\ge0.0294$~Np ($0.26$~dB) from $10^{16}$ to $10^{17}~\mathrm{cm}^{-3}$. The path integral quantifies directly why hole-dominated silicon phase shifters outperform electron-dominated ones and why lower doping widens the available budget.

\note{Supplementary Note 7. Waveguides, electro-optic tuning and tunable delay}
\paragraph{Waveguide isometry.} For a uniform section, $t=e^{ik_0\tilde nL}$ with $\tilde n=n+ik$ the modal index: $\ell=k_0kL$, $\phi=k_0nL$, and by Proposition~\ref{prop:phase}
\begin{equation}
\dd\Lambda_t=\frac{k_0L|\dd\tilde n|}{\sinh(k_0kL)}=\frac{\ell}{\sinh\ell}\,\frac{|\dd\tilde n|}{k}.
\end{equation}
If the mode is confined in the tuned material, or perturbative with confinement factor $\Gamma_c$ and no background absorption ($\dd\tilde n_{\rm eff}=\Gamma_c\dd\tilde n$, $k_{\rm eff}=\Gamma_ck$), the section delivers the fraction $(\ell/\sinh\ell)/\sqrt{1+k^2/n^2}$ of the material line element \eqref{eq:index}. Background absorption raises $k_{\rm eff}$ without raising $\dd\tilde n_{\rm eff}$ and lowers the fraction.

\paragraph{Loss per $\pi$.} Every passive structure obeys $\ell_\pi\ge\ash(\pi/\Lambda)$ for its actual tuning path. For a single synchronous monotone index sweep at constant $k$ and weak extinction, $\Lambda\approx\Delta n/k$; independently biased sections driven in succession require the sum of their path budgets. For a binary step between fixed endpoints, irrespective of how it is driven, the separate endpoint bound is $\ell_\pi\ge\ash(2/\nu)$. For a uniform section with full overlap, $\phi=k_0 L n$ and $\ell=k_0 L k$, so the loss for a $\pi$ swing is exactly $\pi k/\Delta n$ at constant $k$. Its ratio to the general floor approaches unity at weak extinction and low loss. Substituting the linear Pockels index swing into the weak-extinction budget gives the leading-order product floor quoted after Eq.~(8) of the main text.

\paragraph{Loss-coupled tuning in a waveguide.} With $\dd k=\zeta\dd n$, $\dd\ell=\zeta\dd\phi$, and the trajectory length is $\sqrt{1+\zeta^{-2}}\ln[\tanh(\ell_1/2)/\tanh(\ell_0/2)]$, essentially the whole material budget for $\ell_1\ll1$. Its phase travel is $(\ell_1-\ell_0)/\zeta$, so the utilization for a peak-loss specification is
\[u=\frac{(1-k_0/k_1)\,\ell_1/\sinh\ell_1}{\sqrt{1+\zeta^2}\,\ln(k_1/k_0)}:\]
the budget not converted into phase is spent on loss motion.

\paragraph{Tunable delay.} Suppose the response is continuous and nonzero throughout the frequency band and control sweep, so its phase has a continuous lift. A delay change $\Delta\tau$ held over $[\omega_L,\omega_H]$ of width $B$ changes the phase by $\omega\Delta\tau+\phi_0$ with arbitrary offset $\phi_0$. The phase changes at the two band edges differ by $B\Delta\tau$, so $B|\Delta\tau|\le\Phi_L+\Phi_H$, with $\Phi_L,\Phi_H$ the phase travels at the edges. Proposition~\ref{prop:phase} at each edge gives $|\Delta\tau|\le[\Lambda(\omega_L)+\Lambda(\omega_H)]\sinh\ell_{\max}/B$. If the unwrapped phase change has zero intercept on this band, its magnitude at the upper edge is $\omega_H|\Delta\tau|$, giving $\omega_H|\Delta\tau|\le\Lambda(\omega_H)\sinh\ell_{\max}$.
\note{Supplementary Note 8. Resonances}
\paragraph{Coupled-mode theory as a terminated structure.} This example uses reciprocal coupling between one mode and its radiation channels. The passivity theorem of Supplementary Note~3 also covers nonreciprocal structures. With $s_\pm\propto e^{-i\omega t}$, $\dd a/\dd t=-i\omega a$ in steady state, so $(\gamma_i+\gamma_e+i(\omega_0-\omega))a=D^{\mathsf T}s_+$, i.e.\ $a=D^{\mathsf T}s_+/(z+\gamma_e)$; inserting in $s_-=C_0s_++Da$ gives \eqref{eq:cmt}. A single mode of amplitude $a$ coupled to $M$ channels obeys \cite{Haus1984,Fan2003}
\begin{equation}
\frac{\dd a}{\dd t}=(-i\omega_0-\gamma_i-\gamma_e)a+D^{\mathsf T}s_+,\qquad s_-=C_0s_++Da,
\end{equation}
with unitary background $C_0$, coupling vector $D$, $D^\dagger D=2\gamma_e$ and $C_0D^*=-D$. At frequency $\omega$,
\begin{equation}
S(\omega)=C_0+\frac{DD^{\mathsf T}}{z+\gamma_e},\qquad z=\gamma_i+i(\omega_0-\omega).
\label{eq:cmt}
\end{equation}
\begin{proposition}\label{prop:cmt}
$S(\omega)$ is the response of the lossless structure $T=\bigl[\begin{smallmatrix}C_0+DD^{\mathsf T}/(2\gamma_e)&-D/\sqrt{2\gamma_e}\\ D^{\mathsf T}/\sqrt{2\gamma_e}&0\end{smallmatrix}\bigr]$ terminated by $\rho=(z-\gamma_e)/(z+\gamma_e)$, i.e.\ by the impedance $z$ in the reference $\gamma_e$.
\end{proposition}
\begin{proof}
With $T_{\rm tt}=0$, \eqref{eq:F} gives $C_0+(1-\rho)DD^{\mathsf T}/(2\gamma_e)$, and $1-\rho=2\gamma_e/(z+\gamma_e)$ reproduces \eqref{eq:cmt}. From $C_0D^*=-D$ follow $C_0^\dagger D=-D^*$ and $D^\dagger C_0=-D^{\mathsf T}$, so 
\[
T_{\rm ee}^\dagger T_{\rm ee}=I-D^*D^{\mathsf T}/(2\gamma_e),
\]
 
\[
T_{\rm te}^\dagger T_{\rm te}=D^*D^{\mathsf T}/(2\gamma_e),
\]
 $T_{\rm et}^\dagger T_{\rm et}=1$ and 
\[
T_{\rm ee}^\dagger T_{\rm et}=-(C_0^\dagger D+D^*)/\sqrt{2\gamma_e}=0:
\]
 $T$ is unitary.
\end{proof}
The mode is a series resonant circuit of resistance $\gamma_i$ and reactance $\omega_0-\omega$ behind a lossless structure that carries the coupling and the background; its line element is $|\dd z|/\Re z$. If tuning moves $\omega_0$ and $\gamma_i$, $\Lambda=\int\sqrt{\dd\omega_0^2+\dd\gamma_i^2}/\gamma_i$, which is $\Delta\omega_0/\gamma_i=2Q_i\Delta\omega_0/\omega_0$ at constant $\gamma_i$, with $\nu=\Delta\omega_0/\gamma_i$ between end states. Scattering, bending and other fixed losses of the mode belong to $\gamma_i$.

\begin{proposition}[Local material bound for a weakly perturbed resonance]\label{prop:pert}
Let a nondegenerate, high-quality mode ($\gamma_i\ll\omega_0$) with field $\mathbf E_0$ be tuned by a small, nondispersive change $\dd\varepsilon(\mathbf r)$ of an isotropic medium confined to $V$, with absorption weak enough that the mode is described by its field and its stored energy $N$. Then, to first order in perturbation theory, $\dd\Lambda_{\rm res}\le\esssup_V|\dd\varepsilon|/\varepsilon''$.
\end{proposition}
\begin{proof}
First-order perturbation theory gives the complex frequency change and the intrinsic field decay rate
\[\dd\tilde\omega=-\frac{\omega_0}{2N}\int_V\dd\varepsilon\,|\mathbf E_0|^2,\qquad \gamma_i=\frac{\omega_0}{2N}\int\varepsilon''|\mathbf E_0|^2+\gamma_{\rm other},\]
 with $N=\int\varepsilon'|\mathbf E_0|^2$ in the nondispersive electric-field normalization and $\gamma_{\rm other}\ge0$ representing additional fixed decay.\par\smallskip
 Hence
\[|\dd\tilde\omega|/\gamma_i\le\int_V|\dd\varepsilon||\mathbf E_0|^2/\int_V\varepsilon''|\mathbf E_0|^2\le\esssup_V|\dd\varepsilon|/\varepsilon'',\]
and 
\[
\dd\Lambda_{\rm res}=|\dd z|/\Re z=|\dd\tilde\omega|/\gamma_i.
\]

\end{proof}
For strongly absorbing, dispersive or strongly open resonators the energy normalization must be replaced by the complex quasinormal-mode normalization, and this estimate is no longer guaranteed. The general statement does not rely on it: Theorem~\ref{thm:mat} bounds every device built on the resonance by the material budget directly, without perturbation theory or any modal approximation. The first-order estimate can be integrated along a tracked mode branch to the accuracy of the modal approximation if its hypotheses hold throughout the sweep. The material-side length is $\int\esssup_V|\partial_q\varepsilon|/\varepsilon''\,|\dd q|$. Equality in the local estimate requires all intrinsic loss to lie in the tuned region, a common complex phase of $\dd\varepsilon$ on its field-weighted support, and saturation of the pointwise ratio there.

\paragraph{Modulators.} With $\nu=\Delta\omega_0/\gamma_i$ in \eqref{eq:master}, full extinction requires $1-|t_{\rm on}|^2\ge4\gamma_i^2/(4\gamma_i^2+\Delta\omega_0^2)$. An all-pass ring has through transmission $(z-\gamma_e)/(z+\gamma_e)$; critically coupled ($\gamma_e=\gamma_i$) with its off state on resonance it blocks completely, and in the on state 
\[
|t_{\rm on}|^2=\Delta\omega_0^2/(4\gamma_i^2+\Delta\omega_0^2),
\]
 exactly the bound (Supplementary Table~\ref{tab:ring}). For a finite extinction ratio $E_r=L_2/L_1$ the modulator form of \eqref{eq:master} gives $L_1=[b+(b^2-4\nu^4E_r)^{1/2}]/(2\nu^2E_r)$ with $b=\nu^2(1+E_r)+4(\sqrt{E_r}-1)^2$, used in Fig.~2c. \emph{Derivation.} Write $L_2=E_rL_1$. The modulator form of \eqref{eq:master} reads $\nu^2(L_1-1)(E_rL_1-1)\ge4L_1(\sqrt{E_r}-1)^2$, i.e.\ $\nu^2E_rL_1^2-bL_1+\nu^2\ge0$ with $b$ as above. The quadratic is negative between its roots, and $L_1\ge1$, so the allowed on-state loss ratios are $L_1\ge[b+(b^2-4\nu^4E_r)^{1/2}]/(2\nu^2E_r)$.

\paragraph{Single-resonance cells.} At constant $\gamma_i$, $z$ moves on $\Re z=\gamma_i$, a horocycle, and the structure of Proposition~\ref{prop:cmt} preserves horocycles and lengths. For a reflecting cell with one channel and no background scattering, $r=(z-\gamma_e)/(z+\gamma_e)$ up to a fixed phase. With $\beta=\gamma_e/\gamma_i>1$ and $\omega_0-\omega\in[-\Delta_m,\Delta_m]$, so that $\Lambda=2\Delta_m/\gamma_i$,
\begin{equation}
|r|_{\min}=\frac{\beta-1}{\beta+1},\qquad \Phi=2\arctan\frac{\Lambda}{2(\beta-1)}+2\arctan\frac{\Lambda}{2(\beta+1)}<2\pi .
\end{equation}
For $0<\beta<1$ the circle has centre $1/(1+\beta)$ and radius $\beta/(1+\beta)$. The two rays tangent to it span $2\arcsin\beta$. Over the full detuning sweep the phase visits both tangencies and returns to its starting value, giving a total phase travel of $4\arcsin\beta$.

The constant-$\gamma_i$ resonance sweep lies on a horocycle. An isometric scalar embedding maps it to another circle tangent to the disk boundary, which cannot coincide with a nonconstant arc of $|t|=\rho<1$. Constant loss in the permittivity half-plane gives the same geometry. At constant extinction index $k$, $\varepsilon''=2nk$ changes with $n$, so the material trajectory is only approximately of that form for a small fractional index swing. The phase-travel inequality still holds for all three trajectories.

\paragraph{Several resonances.} If $N$ resonances have $z_k=\gamma_k+i(\omega_k(q)-\omega)$ with $\omega_k$ affine in a real control and $\gamma_k$ constant or affine, Proposition~\ref{prop:count} below shows that $\Phi<2\pi N$ over a monotone sweep.

\paragraph{Constant-amplitude winding meets the phase law with equality.} Krasnok \cite{Krasnok2026} obtains a full turn of phase at constant reflection amplitude $C_d<1$ from a single resonance by moving its frequency and intrinsic loss together around a circle in the $(\omega_0,\gamma_i)$ plane, with centre $\gamma_{i,c}=\gamma_e(1+C_d^2)/(1-C_d^2)$ and radius $R=2C_d\gamma_e/(1-C_d^2)$ in his notation for the coupling rate. In the half-plane of $z=\gamma_i+i(\omega_0-\omega)$, a Euclidean circle of radius $R$ whose centre lies at height $h>R$ above the imaginary axis is a hyperbolic circle of circumference $2\pi R/\sqrt{h^2-R^2}$. Here 
\[
h^2-R^2=\gamma_e^2[(1+C_d^2)^2-4C_d^2]/(1-C_d^2)^2=\gamma_e^2,
\]
 so the loop spends exactly
\begin{equation}
\Lambda=\frac{4\pi C_d}{1-C_d^2}=\frac{2\pi}{\sinh\ell},\qquad \ell=-\ln C_d ,
\end{equation}
which is the smallest budget that Proposition~\ref{prop:phase} allows for $\Phi=2\pi$ at constant loss $\ell$. The pole--zero winding of ref.~\cite{Krasnok2026} is therefore an optimal trajectory, and the phase law states the price that any such winding must pay in resonance shift and loss tuning together.

\paragraph{Number of resonances for a monotone control.} Let $N$ resonances have $z_k=\gamma_k+i(\omega_k(q)-\omega)$ with $\omega_k$ and $\gamma_k$ affine in one real control $q$, and let $t=v^\dagger F(\Gamma)u$ with $\Gamma=\operatorname{diag}(\rho_k)$, 
\[
\rho_k=(z_k-\gamma_{e,k})/(z_k+\gamma_{e,k}).
\]

\begin{proposition}[Phase travel of $N$ resonances]\label{prop:count}
Over any finite interval of $q$ on which $t\neq0$, all $z_k+\gamma_{e,k}\ne0$, and $I-\Stt\Gamma$ is invertible (in particular when each $\gamma_{e,k}>0$ and $\Re z_k>0$), the unwrapped phase of $t$ varies by less than $2\pi N$.
\end{proposition}
\begin{proof}
\par\vspace{0.65\baselineskip}\noindent {\bfseries \emph{Step 1.}}\par\nobreak\vspace{0.12\baselineskip}\noindent  With $M=I-\Stt\Gamma$ and $M^{-1}=\adj M/\det M$,
\[t=\big[v^\dagger\See u\,\det M+v^\dagger\Set\Gamma\adj(M)\Ste u\big]/\det M.\]
Column $k$ of $M$ depends only on $\rho_k$ and is affine in it, so $\det M$ is affine in each $\rho_k$ separately; the entry $(\adj M)_{kl}$ omits column $k$ of $M$, so $\rho_k(\adj M)_{kl}$ is again affine in each $\rho_j$.\par\smallskip
 Numerator and denominator are multi-affine in $(\rho_1,\dots,\rho_N)$.
\par\vspace{0.65\baselineskip}\noindent {\bfseries \emph{Step 2.}}\par\nobreak\vspace{0.12\baselineskip}\noindent  Each $\rho_k$ is a ratio of affine functions of $q$; multiplying numerator and denominator by $\prod_k(z_k+\gamma_{e,k})$, which does not vanish by hypothesis, turns both into polynomials of degree at most $N$ in $q$.
\par\vspace{0.65\baselineskip}\noindent {\bfseries \emph{Step 3.}}\par\nobreak\vspace{0.12\baselineskip}\noindent  Write a polynomial as $a\prod_j(q-q_j)$.\par\smallskip
 For real $q$ on an interval free of roots, $\frac{\dd}{\dd q}\arg(q-q_j)=\Im q_j/|q-q_j|^2$ has constant sign and $\arg(q-q_j)$ varies by less than $\pi$, since reaching $\pi$ requires $q$ to run over the whole real line.
\par\vspace{0.65\baselineskip}\noindent {\bfseries \emph{Step 4.}}\par\nobreak\vspace{0.12\baselineskip}\noindent  $\arg t$ is the sum of at most $N$ numerator arguments minus at most $N$ denominator arguments, each monotone with variation below $\pi$, so its total variation is below $2\pi N$.
\end{proof}
With affine dependence on a single real control, a full turn on a finite interval therefore needs at least two resonances in this model. A single scalar control can drive a non-affine loop: set $z(q)=h+R e^{iq}$ with $h,R$ as above and $0\le q\le2\pi$. Since $h^2-R^2=\gamma_e^2$, the circle encloses $z=\gamma_e$ and excludes $z=-\gamma_e$. Its reflection $(\gamma_e-z)/(\gamma_e+z)$ winds once at constant nonzero modulus. The affine hypothesis is essential.

\note{Supplementary Note 9. Programmable meshes}
\paragraph{Uniform loss.} Let $X=\rho U_0$, $Y=\rho U_1$, $\rho=e^{-\ell}$, $W=U_0^\dagger U_1$ with eigenphases $\theta_j$. Both defects are $\sqrt{1-\rho^2}I$, so \eqref{eq:dist} gives $d=2\ath\|\rho(W-I)(I-\rho^2W)^{-1}\|$, a normal matrix whose eigenvalues are 
\[
\lambda=\rho(e^{i\theta}-1)/(1-\rho^2e^{i\theta}),
\]
 one for each eigenphase $\theta$ of $W$. Since $|e^{i\theta}-1|^2=4\sin^2(\theta/2)$ and 
\[
|1-\rho^2e^{i\theta}|^2=(1-\rho^2)^2+4\rho^2\sin^2(\theta/2),
\]
 their moduli are $q(\theta)$ with 
\[
q^2=4\rho^2\sin^2(\theta/2)/[(1-\rho^2)^2+4\rho^2\sin^2(\theta/2)],
\]
 and, using $(1-\rho^2)/(2\rho)=\sinh\ell$, $q/\sqrt{1-q^2}=|\sin(\theta/2)|/\sinh\ell$. Hence $d=2\ash[\sin(\Theta/2)/\sinh\ell]$ with 
\[
\Theta=\max_j|\Arg e^{i\theta_j}|\in[0,\pi].
\]

\begin{proposition}[One element decides]\label{prop:mesh}
If a mesh of independently driven elements realizes $X$ and $Y$ at uniform loss, then $\sinh\ell\ge\sin(\Theta/2)/\sinh(d_{\rm e}/2)$, with $d_{\rm e}$ the largest two-state distance of a single element.
\end{proposition}
\begin{proof}
The tuner is block diagonal, so the distance between its two settings is $\max_jd_j\le d_{\rm e}$ by \eqref{eq:block}; Theorem~\ref{thm:main} gives $2\ash[\sin(\Theta/2)/\sinh\ell]\le d_{\rm e}$.
\end{proof}

\paragraph{Arbitrary loss.} Without uniform loss, Theorem~\ref{thm:main} applied to each input $u$ and \eqref{eq:vecdist} give
\begin{equation}
\cosh\frac{d_{\rm e}}2\ \ge\ \sup_{\|u\|=1}\frac{|1-\langle Xu,Yu\rangle|}{\sqrt{(1-\|Xu\|^2)(1-\|Yu\|^2)}},
\label{eq:meshgen}
\end{equation}
which reduces to a bound of the uniform-loss type with the loss of the input $u$ in place of $\ell$. The uniform-loss closed form cannot be extended by replacing $\ell$ with the smallest loss of any channel. \emph{Counterexample.} Two modes, each with its own element: mode~1 switches between amplitudes $a$ and $-a$ ($a=0.3$), mode~2 is fixed at $b=0.999$. Then $\Theta=\pi$, 
\[
d_{\rm e}=d(a,-a)=4\ath a=1.238,
\]
 and the distance between the two mesh settings is exactly $d_{\rm e}$. The best-channel loss is $\ell_{\min}=-\ln b$, with $\sinh\ell_{\min}=0.0010$, whereas the naive inequality would demand 
\[
\sinh\ell_{\min}\ge1/\sinh(d_{\rm e}/2)=1.52.
\]
 The switching is carried by the lossy mode, and \eqref{eq:meshgen} with $u$ on that mode is the correct statement.

If the target is specified only up to an overall phase, minimize $\sin(\Theta/2)$ over a common rotation of the eigenvalues of $U_0^\dagger U_1$. In particular, $U_1=-U_0$ costs no reprogramming for a projective target. A phase-referenced interferometer distinguishes the two.

\paragraph{Continuous reprogramming.} Along $U(s)$ at uniform loss, $-\dd\ell I+U^\dagger\dd U$ is normal and 
\[
\dd\Lambda_F=\sqrt{\dd\ell^2+\|U^\dagger\dd U\|^2}/\sinh\ell,
\]
 while the tuner line element is $\max_j\dd\Lambda_j\le\sum_j\dd\Lambda_j$. The elements together spend at least $\int\|U^\dagger\dd U\|/\sinh\ell$ of budget.

\paragraph{Photon survival at uniform loss.} A uniformly attenuated structure $e^{-\ell}U$ is a pure-loss channel of transmissivity $e^{-2\ell}$ on every mode followed by $U$, since $LL^\dagger=(1-e^{-2\ell})I$ commutes with every mode transformation \cite{GoughZhang2015}. All $n$ photons of any input survive with probability $e^{-2n\ell}$, and with $\sinh\ell\ge x$, $P_n\le(\sqrt{1+x^2}-x)^{2n}$.

\note{Supplementary Note 10. Many photons}
\paragraph{Second quantization.} Let a passive linear structure act on single photons by the contraction $G$ from input modes to observed output modes, the remaining amplitude going to loss modes that enter in vacuum; a unitary dilation $\bigl[\begin{smallmatrix}G\\ L\end{smallmatrix}\bigr]$ with $G^\dagger G+L^\dagger L=I$ exists \cite{GoughZhang2015}. Creation operators transform as $a_u^\dagger\mapsto\sum_vG_{vu}a_v^\dagger+\sum_wL_{wu}e_w^\dagger$. Let the input be 
\[
|\psi\rangle=\sum_{u_1\dots u_n}\psi_{u_1\dots u_n}a_{u_1}^\dagger\cdots a_{u_n}^\dagger|0\rangle/\sqrt{n!}
\]
 with symmetric coefficients. Replacing each $a_{u_k}^\dagger$ by its image and expanding the product, the terms that contain no $e^\dagger$ are $\sum\psi_{u_1\dots u_n}\prod_k\bigl(\sum_{v_k}G_{v_ku_k}a_{v_k}^\dagger\bigr)|0\rangle/\sqrt{n!}$, whose coefficient tensor is $G^{\otimes n}\psi$; every other term leaves at least one photon in a loss mode and is orthogonal to the branch with all photons observed. The component of the output with all $n$ photons in observed modes is therefore $x=\Sym^n(G)\,\psi$, where $\Sym^n(G)$ is $G^{\otimes n}$ restricted to symmetric tensors. Ancilla modes that bypass the device enter $G$ as an identity block, $G=F\oplus I$, and monitored loss channels of the fixed structure are counted among the observed modes; absorption inside the tuner is not observable.

\paragraph{Norms.} For a direct sum, $\|F\oplus I\|=\max\{\|F\|,1\}=1$, and $\|G^{\otimes n}\|=\|G\|^n$ because the singular values of a tensor power are the products of singular values. Hence $\|\Sym^n(G)\|\le\|G\|^n\le1$ and $\|x\|\le\|\psi\|=1$: the $n$-photon amplitude lies in the closed unit ball of the $n$-photon space, and it reaches the boundary whenever the photons can avoid all loss, for instance when they travel in the ancilla. The metric statements therefore use Lemma~\ref{lem:atten}.

\begin{theorem}[Theorem~2 of the main text]\label{thm:multi}
Let $G(\Gamma)=F(\Gamma)\oplus I$ with $F$ the single-photon response of a passive structure with a linear tuner $\Gamma$, and let $x(\Gamma)=\Sym^n(G(\Gamma))\psi$ for a fixed pure $n$-photon input $\psi$. Then $\bar d\bigl(x(X),x(Y)\bigr)\le d(X,Y)$ for all $X,Y\in B_{\rm t}$, with $\bar d=d$ whenever $\|x(X)\|,\|x(Y)\|<1$, and $\dd\Lambda_x\le\dd\Lambda_\Gamma$ wherever $\|x\|<1$.
\end{theorem}
\begin{proof}
$\Gamma\mapsto F(\Gamma)$ is holomorphic on $B_{\rm t}$ (Lemma~\ref{lem:exist}), $G\mapsto G^{\otimes n}$ is a polynomial in the entries of $G$, and restriction to the symmetric subspace and application to $\psi$ are linear, so $\Gamma\mapsto x(\Gamma)$ is holomorphic from $B_{\rm t}$ into the Hilbert space of $n$-photon amplitudes, viewed as $B(\mathbb C,\mathcal H_n)$.\par\smallskip
 By the norm estimate above, $\|x(\Gamma)\|\le1$. Lemma~\ref{lem:atten} gives the distance statement.
\par\smallskip
 Where $\|x\|<1$, the map $r x$ with $r<1$ has line element $\dd\Lambda_{rx}\le\dd\Lambda_\Gamma$ by Corollary~\ref{cor:holo}, and $\dd\Lambda_{rx}\to\dd\Lambda_x$ as $r\uparrow1$ by continuity of \eqref{eq:hilbmetric}.
\end{proof}

\begin{corollary}[Heralded distinguishability]\label{cor:herald}
For two tuner settings a distance $d$ apart, any $n$, any pure input including ancilla entanglement, and any passive linear optics, the heralding probabilities $P_X=\|x(X)\|^2$, $P_Y=\|x(Y)\|^2$ and the heralded overlap $c=|\langle x(X),x(Y)\rangle|/\sqrt{P_XP_Y}$ satisfy
\begin{equation}
1-c\sqrt{P_XP_Y}\ \le\ \cosh\frac d2\,\sqrt{(1-P_X)(1-P_Y)} .
\label{eq:herald}
\end{equation}
Perfectly distinguishable heralded outputs ($c=0$) require $\sqrt{P_XP_Y}\le1-\sech(d/2)$. Along a tuning sweep at constant heralding probability $P<1$, the Fubini--Study length of the heralded state obeys \eqref{eq:FS}.
\end{corollary}
\begin{proof}
For every $r<1$, Theorem~\ref{thm:multi} and Lemma~\ref{lem:atten} give $d(rx(X),rx(Y))\le d$, and \eqref{eq:vecdist} turns this into $|1-r^2\langle x(X),x(Y)\rangle|\le\cosh\frac d2\sqrt{(1-r^2P_X)(1-r^2P_Y)}$. With $|1-r^2\langle x,y\rangle|\ge1-r^2c\sqrt{P_XP_Y}$, letting $r\uparrow1$ gives \eqref{eq:herald}; the case of a heralding probability equal to one is included, where the right side vanishes and the inequality forces $x(X)=x(Y)$.\par\smallskip
 For $c=0$, \eqref{eq:herald} and $(1-P_X)(1-P_Y)\le(1-\sqrt{P_XP_Y})^2$ give $1\le\cosh(d/2)(1-\sqrt{P_XP_Y})$.
\par\smallskip
 The Fubini--Study statement is Corollary~\ref{cor:FS} applied to $x$, using $\dd\Lambda_x\le\dd\Lambda_\Gamma$ from Theorem~\ref{thm:multi}.
\end{proof}
Since the minimum error of discriminating two pure states of overlap $c$ with equal priors is $\frac12[1-(1-c^2)^{1/2}]$ \cite{Helstrom1976}, \eqref{eq:herald} also bounds the error of discriminating the two heralded states from below.

\paragraph{Mixed inputs.} Purify a fixed input density operator on a reference $R$ and apply $\Sym^n(G)\otimes I_R$ to the purification. This holomorphic contraction gives the same vector bound before discarding $R$. For nonzero success probabilities, monotonicity of root fidelity under partial trace gives 
\[
c_{\rm obs}=\|\sqrt{\rho_X^{\rm h}}\sqrt{\rho_Y^{\rm h}}\|_1\ge c_{\rm pur}
\]
 for the normalized heralded outputs. Substitution in \eqref{eq:herald} decreases its left side, so the inequality holds for $c_{\rm obs}$. Zero-probability branches enter only through the unnormalized inequality.

\paragraph{Meaning.} The region \eqref{eq:herald} does not depend on $n$; Fig.~3b shows random passive structures with $n=1,2,3$ photons and an ancilla of unit transmission inside it. The theorem concerns the branch in which every photon is found in a monitored mode. Branches in which photons are absorbed in unmonitored loss, including the tuner itself, can give mixed states and are covered by the quantum Fisher information bound of Supplementary Note~13, which treats every measurement on every output. Quantum data-processing inequalities state that post-processing of outputs cannot increase their distinguishability; Theorem~\ref{thm:multi} concerns the map from the physical setting of a device to its output.

\paragraph{Which surviving states can be produced?}
For vectors $x,y$ in the open Hilbert ball, 
\[
\cosh(d(x,y)/2)=|1-\langle x,y\rangle|/\sqrt{(1-\|x\|^2)(1-\|y\|^2)}.
\]
 For $x\ne y$ let $e=(y-x)/\|y-x\|$, $w=x-e\langle e,x\rangle$, and $s=\sqrt{1-\|w\|^2}$. Then $x=w+sez_1$, $y=w+sez_2$ with $z_1,z_2$ in the disk. Both numerator and denominator in the distance formula acquire the same factor $s^2$, so $d(x,y)=d(z_1,z_2)$. A splitter sends the common amplitude $w$ into a bypass and amplitude $s$ into a sensing arm. Lemma~\ref{lem:pair} produces the required scalar pair whenever $d(x,y)\leq d$. For prescribed nonzero success probabilities choose $x,y$ with real inner product $c\sqrt{P_XP_Y}$. The heralding inequality is exactly the condition on their distance. Identical targets are obtained by bypass and attenuation. If one success is unity, finite tuner distance forces the two vectors to coincide by the unnormalized overlap inequality.

For finite-dimensional operator settings $X,Y$, the matched unitary used in Theorem~\ref{thm:metro} sends $X$ to zero and $Y$ to $M_X(Y)$ of norm $\tanh(d/2)$. Choose singular vectors $u,v$ with $M_X(Y)u=\tanh(d/2)v$. A fixed unitary output relabeling $U$ sends $v$ to $u$. Match all other channels to loads, so the returned scalar is $u^\dagger U M_X(Z)u=v^\dagger M_X(Z)u$ at either setting. This realizes a one-port load for Lemma~\ref{lem:pair}. Independent input and output routing, for instance with a circulator, is allowed by unrestricted passive access. In infinite dimensions use norm-approaching modes. Putting $n-1$ photons in a separate lossless spectator mode preserves the norm and overlap of one interrogating photon. The many-photon necessity also holds when every photon probes the tuner. For scalar transparencies the one-particle overlap inequality was obtained by Mitchison and Massar\cite{MitchisonMassar2001}.

For a router choose returns $\pm a$, $a=\tanh(d/4)$, and put power $b=a^2/(1+a^2)$ in the bypass. The surviving vectors $(\sqrt b,\pm a\sqrt{1-b})$ are orthogonal with common squared norm $2a^2/(1+a^2)=1-\sech(d/2)$. This attains the router bound.

\paragraph{Scope.} The tuner must act linearly on each photon, as for materials and resonances tuned by external fields. An emitter saturates when several photons interact with it at once, so for $n\ge2$ simultaneous photons it is not a linear tuner and the theorem does not apply; Supplementary Note~11 treats it at the single-photon level, where its response is exactly linear.

\note{Supplementary Note 11. Emitters in cavities}
\paragraph{Level structure.} We consider an emitter with two long-lived states: $|g\rangle$, coupled to the cavity mode at the probe frequency by a transition of coupling rate $g$ to an excited state whose coherence decays at rate $\gamma_a$ into all channels other than the mode; and $|u\rangle$, which has no transition near the probe frequency. Examples are hyperfine ground states of an alkali atom in a lambda-type configuration and spin states with optical selection rules in quantum dots and colour centres \cite{ReisererRempe2015,Lodahl2015,Bhaskar2020}. A two-level emitter with only one long-lived state has a single coupled state; comparing it with an empty cavity is the special case $|u\rangle\to$ ``no emitter''. When both states couple with different detunings the general formula below applies. For the gate and single-mode counting formulas we assume a coherent cycling elastic return, lifetime broadening into vacuum channels, and no environment record left on the successful branch. Incoherent fluorescence or dephasing that leaves a record in that branch requires the corresponding quantum channel.

\paragraph{Single-excitation response.} With cavity frequency $\omega_c$ and intrinsic and external field decay rates $\gamma_i,\gamma_e$, the input--output equations \cite{GardinerCollett1985}
\begin{equation}
\dot a=(-i\omega_c-\gamma_i-\gamma_e)a-ig\sigma+\sqrt{2\gamma_e}\,a_{\rm in},\qquad \dot\sigma=(-i\omega_a-\gamma_a)\sigma-iga
\end{equation}
are exact for a single incident photon (one-excitation sector) and hold to first order for a weak coherent probe. \emph{Solution.} In steady state at frequency $\omega$, the second equation gives $(\gamma_a+i(\omega_a-\omega))\sigma=-iga$; inserting $\sigma$ in the first gives 
\[
a[\gamma_i+\gamma_e+i(\omega_c-\omega)+g^2/(\gamma_a+i(\omega_a-\omega))]=\sqrt{2\gamma_e}\,a_{\rm in}.
\]
 With the single-sided output 
\[
a_{\rm out}=-a_{\rm in}+\sqrt{2\gamma_e}\,a,
\]
 the reflection is 
\[
r=-1+2\gamma_e/(z+\gamma_e)=(\gamma_e-z)/(\gamma_e+z).
\]
 At frequency $\omega$, $\sigma=-iga/[\gamma_a+i(\omega_a-\omega)]$ and $a=\sqrt{2\gamma_e}a_{\rm in}/(z+\gamma_e)$ with
\begin{equation}
z_g=\gamma_i+i(\omega_c-\omega)+\frac{g^2}{\gamma_a+i(\omega_a-\omega)},\qquad z_u=\gamma_i+i(\omega_c-\omega).
\end{equation}
This has the structure of \eqref{eq:cmt}, so Proposition~\ref{prop:cmt} applies with $z$ in place of $\gamma_i+i(\omega_0-\omega)$; $\Re z>0$, so the tuner is strictly passive. $\gamma_a$ includes spontaneous emission out of the mode and dephasing, which remove the photon from the coherent observed output; Raman scattering to other levels is likewise a loss of the photon. Light scattered incoherently by pure dephasing can still leave through the cavity output and reach a detector; the heralded results below assume that it does not, as for a radiatively broadened emitter or for detection filtered to the probe frequency. All emitter results are single-frequency results, valid for photons long compared with the cavity and emitter lifetimes.

\paragraph{The commutation quality factor.} The cavity detuning is a reactance common to both states and does not enter their distance. With $\delta=\omega_a-\omega$ and $\mu=1/(\gamma_a^2+\delta^2)$,
\begin{equation}
\nu^2=\frac{|z_g-z_u|^2}{\Re z_g\Re z_u}=\frac{g^4\mu}{\gamma_i(\gamma_i+g^2\gamma_a\mu)},
\end{equation}
because $z_g-z_u=g^2/(\gamma_a+i\delta)$ has $|z_g-z_u|^2=g^4\mu$, $\Re z_u=\gamma_i$ and $\Re z_g=\gamma_i+g^2\gamma_a\mu$. The right side equals $g^4/[\gamma_i(\gamma_i/\mu+g^2\gamma_a)]$, increasing in $\mu$, so it is largest at $\delta=0$, where $z_u=\gamma_i$, $z_g=\gamma_i(1+2C)$ (at $\omega=\omega_c$) and
\begin{equation}
d=\ln(1+2C),\qquad K=1+2C,\qquad \nu^2=\frac{4C^2}{1+2C},\qquad C=\frac{g^2}{2\gamma_i\gamma_a},
\label{eq:Kemitter}
\end{equation}
with $C$ the internal cooperativity of Goto \emph{et al.} \cite{Goto2019}, the cooperativity defined with the intrinsic cavity loss alone. In terms of field rates $2C=g^2/(\gamma_i\gamma_a)$, which equals $g^2/(\kappa_{\rm in}\gamma)$ in the notation of refs.~\cite{Goto2019,Utsugi2025}.
If both states couple, with detunings $\delta_1,\delta_2$ and equal $g$,
\begin{equation}
\nu^2=\frac{g^4\,\bigl|(\gamma_a+i\delta_1)^{-1}-(\gamma_a+i\delta_2)^{-1}\bigr|^2}{\bigl[\gamma_i+g^2\gamma_a/(\gamma_a^2+\delta_1^2)\bigr]\bigl[\gamma_i+g^2\gamma_a/(\gamma_a^2+\delta_2^2)\bigr]},
\end{equation}
which tends to $4C^2/(1+2C)$ for $\delta_1=0$, $\delta_2\to\infty$. For $N$ identically coupled emitters, $g^2\to Ng^2$. The external rate $\gamma_e$ does not appear: outcoupling is part of the structure. For $\gamma_i\to0$, $C\to\infty$ and the bounds below disappear; a lossless cavity can make the two conditional reflections arbitrarily close to $\pm1$ by reducing $\gamma_e$, at the cost of bandwidth, which the single-frequency theory does not constrain.

\paragraph{Heralded conditional-sign operation.} A photon in one mode is sent through passive linear optics containing the cavity and detected in one output mode. Conditioned on detection, the emitter undergoes $A=\mathrm{diag}(r_u,r_g)$, where $r_u,r_g$ are the two responses; they lie a distance at most $d=\ln(1+2C)$ apart. Relative to the target $Z=\mathrm{diag}(1,-1)$ (up to a global phase), the heralded process (entanglement) fidelity and the heralding probability for a maximally mixed emitter are
\begin{equation}
\mathcal F=\frac{|\mathrm{Tr}(Z^\dagger A)|^2}{2\,\mathrm{Tr}(A^\dagger A)}=\frac{|r_u-r_g|^2}{2(|r_u|^2+|r_g|^2)},\qquad P=\frac{\mathrm{Tr}(A^\dagger A)}2=\frac{|r_u|^2+|r_g|^2}2 .
\end{equation}

\begin{theorem}[Heralded emitter phase flip]\label{thm:gate}
$\mathcal F\le\min\bigl\{1,\ \nu^2(1-P)^2/(16P)\bigr\}=\min\bigl\{1,\ C^2(1-P)^2/[4(1+2C)P]\bigr\}$, and every point of this frontier is attained by passive linear optics.
\end{theorem}
\begin{proof}
With $a=|r_u|$, $b=|r_g|$, 
\[
2(a^2+b^2)\mathcal F=|r_u-r_g|^2\le\min\{(a+b)^2,\frac{\nu^2}4(1-a^2)(1-b^2)\}
\]
 by \eqref{eq:master}. At fixed $a^2+b^2=2P$, $(a+b)^2\le4P$ and $(1-a^2)(1-b^2)=1-2P+a^2b^2\le(1-P)^2$, both with equality at $a=b=\sqrt P$. Hence $\mathcal F\le\min\{4P,\frac{\nu^2}4(1-P)^2\}/(4P)$.\par\smallskip
 Attainment: for $P\ge P_*=\tanh^2(d/4)$ choose $r_u,r_g$ of modulus $\sqrt P$ with $|r_u-r_g|=\frac\nu2(1-P)\le2\sqrt P$; they are exactly $d$ apart and realized by a lossless embedding (Lemma~\ref{lem:pair}).
\par\smallskip
 For $P<P_*$ choose $r_g=-r_u=\sqrt P$, a pair at distance $4\ath\sqrt P<d$, realized by Lemma~\ref{lem:pair}.
\end{proof}
An exact operation ($\mathcal F=1$) therefore requires 
\[
P\le P_*=[(\sqrt{1+2C}-1)/(\sqrt{1+2C}+1)]^2=1-2\sqrt2/\sqrt C+O(1/C).
\]
 A single-sided cavity with $\gamma_e=\gamma_i\sqrt{1+2C}$, the geometric mean of the two state impedances and the optimum coupling found for photon generation \cite{Goto2019} and for this gate in the long-pulse limit \cite{Utsugi2025}, gives $r_u=(\sqrt K-1)/(\sqrt K+1)=-r_g$ and reaches this corner. For a photonic-qubit controlled-$Z$ gate in which one polarization is reflected independently of the emitter with amplitude $r_0$, perfect fidelity requires $r_u=r_0=-r_g$ up to a common phase, so the same $P_*$ bounds its success probability. Heralded protocols that add auxiliary atoms or detections \cite{SorensenMolmer2003,Borregaard2015} use further levels and are not described by a single linear termination; every passive single-photon reflection within them obeys Theorem~\ref{thm:gate}.

\paragraph{Controlled phase on a surviving photonic qubit.}
If the photon is to survive, take its reference polarization to have the same amplitude $s$ in both emitter states. The successful joint operation is $K_{\rm s}=\operatorname{diag}(s,s,r_u,r_g)$ in polarization-first order. Let $y=(|r_u|^2+|r_g|^2)/2$ and $P=(|s|^2+y)/2$, the success on the maximally mixed two-qubit input. Success means projection onto the surviving computational modes. Put $a=\tanh(d/4)$, $y_*=a^2$ and $k_d=\sinh(d/2)$. Theorem~\ref{thm:gate} gives the largest chord at fixed $y$ as $L(y)=\min\{2\sqrt y,k_d(1-y)\}$, attained by a pair of equal moduli.

For entanglement fidelity to controlled-$Z$, allow fixed, calibrated local phase gates on both qubits. At fixed $P>0$ the exact frontier in this architecture is
\[
 \mathcal F_{\rm CZ}^{\rm local\ phase}(P)=
 \begin{cases}
 1,&0<P\le y_*,\\
 \tfrac12+\sqrt{y_*(2P-y_*)}/(2P),&y_*<P\le(1+y_*)/2,\\
 \tfrac12+k_d(1-P)/(2P),&(1+y_*)/2<P\le1 .
 \end{cases}
\]
The conditional entanglement fidelity is the squared target-trace overlap divided by $16P$. For emitter phase $2h$ the photon phase aligns the reference and sensing contributions. The trace modulus becomes $2|s||\cos h|+|r_u-e^{2ih}r_g|$. Write $\delta=|r_u-r_g|$, $\sigma=|r_u+r_g|$, so $\delta^2+\sigma^2=4y$. The last modulus is at most $\delta|\cos h|+\sigma|\sin h|$. With equal moduli the sum and difference of the two returns are in quadrature, and a choice of the sign of $h$ attains equality. Maximizing over $h$ gives squared modulus $(2|s|+\delta)^2+\sigma^2=4(2P+|s|\delta)$. Hence the optimum at fixed $y$ is $1/2+\sqrt{2P-y}\,L(y)/(4P)$. On $\max(0,2P-1)\le y\le\min(1,2P)$ the low-$y$ branch is largest at $y=P$ if allowed, while the high-$y$ branch decreases. The three optimizing values are $P$, $y_*$ and $2P-1$. Passive interpolation and the independent reference amplitude attain them.

For the literal target $\operatorname{diag}(1,1,1,-1)$ without emitter phase correction, the optimum trace modulus at fixed $y$ is $2\sqrt{2P-y}+L(y)$. The first two branches agree with the displayed frontier. The last becomes $[1+k_d(1-P)]^2/(4P)$. At $P=1$ fixed-basis fidelity is $1/4$, while local phase compensation gives $1/2$. The identity operation with suitable local phases attains the latter value even at $C=0$. Both conventions give the same maximum success $y_*$ for an exact gate.

\paragraph{Single-photon generation.} Goto \emph{et al.} \cite{Goto2019} showed that the adiabatic efficiency of a cavity-assisted Raman source, excluding photons generated through repumping, is
\[\eta=\frac{\gamma_e}{\gamma_i+\gamma_e}\,\frac{2C}{1+2C+\gamma_e/\gamma_i},\]
and that $\eta\le1-2/(1+\sqrt{1+2C})$, with equality at $\gamma_e=\gamma_i\sqrt{1+2C}$. This efficiency is a two-state quantity. With $x=\gamma_e/\gamma_i$ and $K=1+2C$, the resonant reflections of the same single-sided cavity in the two emitter states are $r_u=(x-1)/(x+1)$ and $r_g=(x-K)/(x+K)$, and
\begin{equation}
\tfrac12\,(r_u-r_g)=\frac{x(K-1)}{(x+1)(x+K)}=\eta
\label{eq:goto}
\end{equation}
for every outcoupling in the adiabatic limit. A finite generation pulse incurs an additional loss that depends on the time derivative of the cavity amplitude. The two reflections lie $d=\ln K$ apart, so Lemma~\ref{lem:sep} gives $\eta\le\tanh(d/4)=(\sqrt K-1)/(\sqrt K+1)$, the bound of ref.~\cite{Goto2019}, with equality exactly when the reflections are antipodal, $r_u=-r_g$, which happens at $x=\sqrt K$. The source limit, the gate corner and the switch are three readings of one pair of points a distance $\ln(1+2C)$ apart: the source uses their Euclidean separation, the exact gate their common modulus, and the switch the placement of one state at the centre. Equation~\eqref{eq:goto} is an identity of the model of ref.~\cite{Goto2019}; it does not by itself extend the source limit to arbitrary optics around the cavity.

\paragraph{Switches and routers.} With $\gamma_e=\gamma_i$ the uncoupled state is matched ($r_u=0$) and $|r_g|=C/(1+C)=\tanh(d/2)$, the perfect-blocking bound. A router that sends the photon to one of two orthogonal outputs depending on the emitter state \cite{Shomroni2014,Hoi2011,Chang2007} obeys $1-\eta\ge\sqrt{1+2C}/(1+C)$ by \eqref{eq:route}. Supplementary Table~\ref{tab:qed} lists values. At $10\%$ photon loss the cooperativity thresholds are about $198.5$ for a router and $720.5$ for an exact conditional-sign operation.

\note{Supplementary Note 12. Dispersive readout}
A qubit in state $j$ shifts its readout resonator to $\omega_r\pm\chi$ \cite{Blais2021}. For a weak probe, $z_\pm=\gamma_i+i(\omega_r\pm\chi-\omega)$: the two states differ by the reactance $2\chi$ at resistance $\gamma_i$, so $\nu=2\chi/\gamma_i$, $\sinh(d/2)=\chi/\gamma_i$, and
\begin{equation}
|r_0-r_1|^2\le\frac{\chi^2}{\gamma_i^2}(1-|r_0|^2)(1-|r_1|^2)
\end{equation}
for every passive readout chain. By Lemma~\ref{lem:sep}, the separation of the two reflected amplitudes per incident photon obeys 
\[
|r_0-r_1|^2/4\le\tanh^2(d/4)=[\chi/(\gamma_i+\sqrt{\gamma_i^2+\chi^2})]^2\approx1-2\gamma_i/\chi.
\]
 A single-sided resonator probed at $\omega_r$ with $\gamma_e=(\chi^2+\gamma_i^2)^{1/2}$ gives 
\[
|r_\pm|^2=[(\gamma_e-\gamma_i)^2+\chi^2]/[(\gamma_e+\gamma_i)^2+\chi^2]=2\gamma_e(\gamma_e-\gamma_i)/[2\gamma_e(\gamma_e+\gamma_i)]=(\gamma_e-\gamma_i)/(\gamma_e+\gamma_i),
\]
 using $\gamma_e^2=\chi^2+\gamma_i^2$; this equals $\tanh^2(d/4)$ because 
\[
\chi^2/(\gamma_i+\gamma_e)^2=(\gamma_e^2-\gamma_i^2)/(\gamma_e+\gamma_i)^2.
\]
 Moreover $r_++r_-=0$ is equivalent to 
\[
(\gamma_e-z_+)(\gamma_e+z_-)+(\gamma_e-z_-)(\gamma_e+z_+)=2(\gamma_e^2-z_+z_-)=0,
\]
 i.e.\ 
\[
\gamma_e^2=z_+z_-=\gamma_i^2+\chi^2.
\]
 The bound is reached; for $\gamma_i\to0$ this is $\gamma_e=\chi$, an energy decay rate $2\chi$, the familiar optimum \cite{Blais2021,Walter2017}. For a coherent probe with $\bar n$ incident photons the two output coherent states are separated by $\bar n|r_0-r_1|^2$ in photon units, so the bound fixes the fraction of the probe that contributes to state discrimination before amplification. Measurement fidelity and signal-to-noise ratio depend in addition on $\bar n$, the amplifier's quantum efficiency \cite{Clerk2010}, integration time, measurement-induced state transitions and the qubit lifetime, none of which is constrained here.

\note{Supplementary Note 13. Quantum metrology of a tuner}
This note proves Theorem~3 of the main text and
its corollaries. The tuning budget, first introduced
as a limit on reconfiguration, also determines how
precisely light can measure the tuner: its squared
rate bounds the quantum Fisher information
per photon.

\paragraph{Setting.} A probe occupies $m$ input modes of a passive linear structure that contains the tuner; every other input of the structure, including the inputs of its internal loss channels, is in vacuum. The probe may be in any state, pure or mixed, with any photon statistics, and may be entangled with ancilla modes that bypass the structure. Let $T(q)$ be the transfer matrix from the probe modes to the observed output modes, a selected block of the response $F(\Gamma(q))$, and assume $\|T\|<1$. If $T$ has directions without loss, Lemma~\ref{lem:lossless} shows that they carry the probe unchanged and independently of $q$; they act as ancilla modes, and the results below apply to the strictly contractive part $T_1$ with the photons that enter it. Let $\hat a_j$ be the annihilation operators of the probe modes and 
\[
\bar N=\langle\sum_j\hat a_j^\dagger\hat a_j\rangle
\]
 the mean number of photons that enter the structure. Any measurement acts jointly on the observed outputs and the ancillas, whose reduced state we denote $\rho(q)$. For $R$ independent repetitions, the symmetric-logarithmic-derivative (SLD) quantum Fisher information $F_Q$, where defined, bounds locally unbiased estimation by $\mathrm{Var}(\hat q)\ge1/(RF_Q)$. We prove the bound directly for the local Bures information $4\limsup_{h\to0}[\arccos f(\rho_q,\rho_{q+h})/|h|]^2$, where $f$ is root fidelity; it therefore bounds SLD information wherever defined and Fisher information of regular measurements. At regular fixed-rank points the Bures line element is $\dd s_B^2=F_Q\,\dd q^2/4$ \cite{Helstrom1976,BraunsteinCaves1994}, whereas at rank changes the pointwise SLD information can differ from Bures curvature\cite{Safranek2017}. Throughout this note the probe and collection spaces have finitely many optical modes, and the input has finite mean photon number.

\begin{lemma}[Dilation]\label{lem:dil}
For a $k\times m$ strict contraction $T$, put $D_T=(I_m-T^\dagger T)^{1/2}$ and $D_{T^\dagger}=(I_k-TT^\dagger)^{1/2}$. The $(k+m)\times(m+k)$ map
\[
V=\begin{bmatrix}T&D_{T^\dagger}\\ D_T&-T^\dagger\end{bmatrix}
\]
is unitary from $\mathbb C^m\oplus\mathbb C^k$ to $\mathbb C^k\oplus\mathbb C^m$ and inherits smoothness (or differentiability at $q_0$) from $T(q)$. The reduced observed-and-ancilla state $\rho(q)$ is the reduction of $\Psi(q)=(\hat V(q)\otimes I_{\rm anc,R})(\psi\otimes|0\rangle_e)$, where $\hat V$ is the bosonic second quantization of $V$ acting on the $m$ probe and $k$ vacuum environment input modes, with $m$ unobserved environment output modes, and $\psi$ is any purification of the probe-and-ancilla input on a reference $R$.
\end{lemma}
\begin{proof}
Unitarity follows from the defect identities of Lemma~\ref{lem:defect}: $T^\dagger T+D_T^2=I$, $D_{T^\dagger}^2+TT^\dagger=I$, and $TD_T-D_{T^\dagger}T=0$. A passive linear structure whose unobserved inputs are in vacuum acts on the observed outputs as a pure-loss bosonic channel, determined by $T$ alone: the output annihilation operators are $\hat b=T\hat a+L\hat e$ with vacuum $\hat e$ and $LL^\dagger=I-TT^\dagger$ \cite{GoughZhang2015}, and an observed Weyl displacement with amplitude $\xi$ pulls back to the probe displacement at $T^\dagger\xi$ multiplied by $\exp[-\xi^\dagger(I-TT^\dagger)\xi/2]$.\par\smallskip
 This identity also holds with any bounded reference observable and determines the joint output state.
\par\smallskip
 Any two choices of $L$ with the same $LL^\dagger$ therefore produce the same reduced state, and $L=D_{T^\dagger}$ gives $V$. This dependence follows from the analytic functional calculus, because $\|T\|<1$.
\end{proof}

\begin{lemma}[Fisher information of a second-quantized family]\label{lem:qfi2}
Let $U(q):\mathbb C^m\oplus\mathbb C^k\to\mathbb C^k\oplus\mathbb C^m$ be a differentiable family of unitaries (probe input modes $a$, environment input modes $e$), let $M=iU^\dagger\partial_qU$, which is Hermitian, with blocks $M_{aa}$, $M_{ea}$, and let $\Psi(q)=\hat U(q)(\psi\otimes|0\rangle_e)$ with $\psi$ a pure joint state of the probe and ancillas, including a purifying reference when needed. On finite photon-number sectors, or for input in the generator domain,
\[
F_Q[\Psi]=4\Bigl[\mathrm{Var}_\psi\bigl(\hat a^\dagger M_{aa}\hat a\bigr)+\bigl\langle\hat a^\dagger M_{ea}^\dagger M_{ea}\hat a\bigr\rangle_\psi\Bigr].
\]
\end{lemma}
\begin{proof}
The second quantization of a one-photon unitary is a group homomorphism, so $\hat U^\dagger\partial_q\hat U=-i\hat G$ with $\hat G=\sum_{jk}M_{jk}\hat c_j^\dagger\hat c_k$ over all modes $c=(a,e)$. For a pure family \[\begin{aligned}
F_Q & = 4(\langle\partial\Psi|\partial\Psi\rangle-|\langle\Psi|\partial\Psi\rangle|^2) \\
& = 4(\langle\hat G^2\rangle-\langle\hat G\rangle^2)
\end{aligned}\] evaluated in $\psi\otimes|0\rangle_e$.\par\smallskip
 Terms of $\hat G$ that annihilate an environment photon vanish on the vacuum, so 
\[
\hat G(\psi\otimes|0\rangle)=(\hat a^\dagger M_{aa}\hat a\,\psi)\otimes|0\rangle+\sum_{j}\hat e_j^\dagger(M_{ea}\hat a)_j\,\psi\otimes|0\rangle.
\]
 The two terms have different environment photon numbers and are orthogonal.\par\smallskip
 Hence 
\[
\langle\hat G\rangle=\langle\hat a^\dagger M_{aa}\hat a\rangle
\]
 and \[\begin{aligned}
\langle\hat G^2\rangle & = \|\hat G(\psi\otimes|0\rangle)\|^2 \\
& = \langle(\hat a^\dagger M_{aa}\hat a)^2\rangle\\
&\quad+\sum_{jl}\langle0|\hat e_j\hat e_l^\dagger|0\rangle\langle(M_{ea}\hat a)_j^\dagger(M_{ea}\hat a)_l\rangle \\
& = \langle(\hat a^\dagger M_{aa}\hat a)^2\rangle\\
&\quad+\langle\hat a^\dagger M_{ea}^\dagger M_{ea}\hat a\rangle
\end{aligned}.\]\par\smallskip
 Ancillas enter only through $\psi$, on which $\hat G$ acts as the identity.
\end{proof}

\begin{lemma}[Environment gauge]\label{lem:gauge}
Fix $q_0$, write $C=\bigl[\begin{smallmatrix}T\\ D_T\end{smallmatrix}\bigr]$ for the first block column of $V$ and $R=D_T$, which is invertible. There is a Hermitian $H$ on the environment such that $V'(q)=(I\oplus e^{i(q-q_0)H})V(q)$, which yields the same reduced state $\rho(q)$ for every $q$, satisfies at $q_0$
\[
M'_{aa}=0,\qquad M'^\dagger_{ea}M'_{ea}=\partial T^\dagger(I-TT^\dagger)^{-1}\partial T .
\]
\end{lemma}
\begin{proof}
A unitary acting on the environment outputs alone does not change the reduced state of the observed outputs and the ancillas. At $q_0$ the first block column of $V'$ has derivative 
\[
\partial C'=\partial C+\bigl[\begin{smallmatrix}0\\ iHR\end{smallmatrix}\bigr],
\]
 that is $\partial R'=\partial R+iHR$.\par\smallskip
 Choose the target $X=-R(R^\dagger R)^{-1}T^\dagger\partial T$ and set $Y=-i(X-\partial R)$, so that $\partial R'=X$ requires $HR=Y$.
\par\smallskip
 Because $C^\dagger C=I$, the matrix $C^\dagger\partial C$ is anti-Hermitian, and 
\[
R^\dagger Y=-i(R^\dagger X-R^\dagger\partial R)=i(T^\dagger\partial T+R^\dagger\partial R)=iC^\dagger\partial C
\]
 is Hermitian.\par\smallskip
 Therefore $H=R^{-\dagger}(R^\dagger Y)R^{-1}$ is Hermitian and $HR=Y$.

The block 
\[
M'_{aa}=iC'^\dagger\partial C'=i(T^\dagger\partial T+R^\dagger X)=i(T^\dagger\partial T-T^\dagger\partial T)=0.
\]
 The columns $E'$ of $V'$ that belong to the environment inputs satisfy $E'E'^\dagger=I-CC^\dagger$ at $q_0$, so
\[
M'^\dagger_{ea}M'_{ea}=\partial C'^\dagger(I-CC^\dagger)\partial C'=\partial C'^\dagger\partial C'-(C^\dagger\partial C')^\dagger(C^\dagger\partial C')=\partial T^\dagger\partial T+X^\dagger X,
\]
where $C^\dagger\partial C'=-iM'_{aa}=0$ was used.\par\smallskip
 With $R^\dagger R=I-T^\dagger T$, 
\[
X^\dagger X=\partial T^\dagger T(I-T^\dagger T)^{-1}T^\dagger\partial T,
\]
 and the identity $I+T(I-T^\dagger T)^{-1}T^\dagger=(I-TT^\dagger)^{-1}$, verified by multiplying with $I-TT^\dagger$ and using 
\[
TT^\dagger T(I-T^\dagger T)^{-1}=T[(I-T^\dagger T)^{-1}-I],
\]
 gives the result.
\end{proof}

\begin{theorem}[Theorem~3 of the main text]\label{thm:metro}
In the setting above,
\begin{equation}
F_Q\le4\bar N\,\bigl\|D_{T^\dagger}^{-1}\partial_qT\bigr\|^2\le\bar N\,\|D_T\|^2\,(\partial_q\Lambda_T)^2\le\bar N\,(\partial_q\Lambda_\Gamma)^2 .
\label{eq:metro}
\end{equation}
At fixed $q_0$, the supremum of $F_Q/\bar N$ over passive operator embeddings with unrestricted tuner-port access and all probe states is $(\partial_q\Lambda_\Gamma)^2$. A coherent probe in a matched embedding attains this value whenever $\mathcal V_\Gamma$ attains its norm. In general coherent probes approach it arbitrarily closely.
\end{theorem}
\begin{proof}
\par\vspace{0.65\baselineskip}\noindent {\bfseries \emph{Step 1.}}\par\nobreak\vspace{0.12\baselineskip}\noindent  The quantum Fisher information does not increase under partial trace, so $F_Q[\rho]\le F_Q[\Psi']$ for the purification $\Psi'(q)=\hat V'(q)(\psi\otimes|0\rangle)$ of Lemma~\ref{lem:gauge}.\par\smallskip
 For a mixed probe-and-ancilla input, purify it on a reference $R$ as in Lemma~\ref{lem:dil}. This leaves its probe one-particle matrix and mean photon number unchanged, and the same partial-trace bound applies without a convexity assumption.

\par\vspace{0.65\baselineskip}\noindent {\bfseries \emph{Step 2.}}\par\nobreak\vspace{0.12\baselineskip}\noindent  By Lemmas~\ref{lem:qfi2} and~\ref{lem:gauge}, $F_Q[\Psi']=4\langle\hat a^\dagger W\hat a\rangle$ with 
\[
W=\partial T^\dagger(I-TT^\dagger)^{-1}\partial T\succeq0,
\]
 the variance term having vanished. Since $W\preceq\|W\|I$, $\langle\hat a^\dagger W\hat a\rangle\le\|W\|\bar N$, and $\|W\|=\|D_{T^\dagger}^{-1}\partial T\|^2$. This is the first inequality.

For completeness, this step extends to finite mean photon number even if the variance of photon number is infinite. At $T_0$ apply the single-point gauge of Lemma~\ref{lem:gauge} to the displacement $\Delta=T-T_0$, taking $\partial T=\Delta$ and $\partial R$ its Fr\'echet differential at $T_0$.\par\smallskip
 Denote the resulting Hermitian matrix by $H[\Delta]$, real-linear in $\Delta$. The endpoint isometry $C_\Delta=(T;\exp(iH[\Delta])D_T)$ is a smooth function of the matrix entries near $T_0$.
\par\smallskip
 Its first differential obeys $C_0^\dagger\,\dd C_\Delta|_0=0$, so $\|I-C_0^\dagger C_\Delta\|=O(\|\Delta\|^2)$ uniformly in direction.\par\smallskip
 On the $n$-photon sector, telescoping the $n$ tensor factors gives $\|I-(C_0^\dagger C_\Delta)^{\otimes n}\|\le n\|I-C_0^\dagger C_\Delta\|$. In particular, if $\Psi_n$ is the isometrically propagated $n$-photon component, then
\[
\|\Psi_n(\Delta)-\Psi_n(0)\|^2=2\Re\langle\psi_n|[I-(C_0^\dagger C_\Delta)^{\otimes n}]\otimes I_{\rm anc,R}|\psi_n\rangle\le2n\|I-C_0^\dagger C_\Delta\|\,\|\psi_n\|^2.
\]
Thus the squared change above a photon-number cutoff is bounded by $O(\|\Delta\|^2)\sum_{n>\mathrm{cutoff}}n p_n$, where $p_n=\|\psi_n\|^2$ is the incident photon-number distribution.\par\smallskip
 Finite-sector differentiation and then removal of the cutoff give norm differentiation for every finite-mean input, including $\Delta=h\,\partial_qT+o(|h|)$ when the transfer is differentiable only at the operating point.

The endpoint Bures angle is at most the angle of this purification by Uhlmann's theorem\cite{Uhlmann1976}. Its squared speed bounds the local Bures information after multiplication by four. For a regular measurement, Cauchy--Schwarz applied to the probability derivatives gives the same upper bound.\par\smallskip
 For the SLD information one can equivalently bound its variational quadratic form: for a bounded Hermitian output observable $L$, $2\operatorname{Tr}(\dot\rho L)-\operatorname{Tr}(\rho L^2)\le4\|\dot\Psi_\perp\|^2$, by completing the square in $(L\otimes I)\Psi$. Here $\dot\Psi_\perp$ is the tangent orthogonal to $\Psi$.\par\smallskip
 Taking finite spectral truncations of the SLD gives the bound wherever it is defined.
\par\smallskip
 These arguments do not require pointwise equality of SLD information and Bures curvature at a rank change.

\par\vspace{0.65\baselineskip}\noindent {\bfseries \emph{Step 3.}}\par\nobreak\vspace{0.12\baselineskip}\noindent  Writing $\mathcal V_X=D_{X^\dagger}^{-1}(\partial_qX)D_X^{-1}$ throughout this note for the $q$-derivative normalized motion (so $2\|\mathcal V_X\|=\partial_q\Lambda_X=v_X$), we have $D_{T^\dagger}^{-1}\partial_q T=\mathcal V_TD_T$ and hence 
\[
\|D_{T^\dagger}^{-1}\partial_q T\|\le\|\mathcal V_T\|\|D_T\|=\|D_T\|\partial_q\Lambda_T/2.
\]
 This is the second inequality.

\par\vspace{0.65\baselineskip}\noindent {\bfseries \emph{Step 4.}}\par\nobreak\vspace{0.12\baselineskip}\noindent  $\|D_T\|\le1$, and $T$ is a selected block of the response, so Theorem~\ref{thm:main} gives $\partial\Lambda_T\le\partial\Lambda_\Gamma$.

\emph{Attainment.} The lossless block operator with scattering matrix $\bigl[\begin{smallmatrix}-\Gamma_0&D_{\Gamma_0^\dagger}\\ D_{\Gamma_0}&\Gamma_0^\dagger\end{smallmatrix}\bigr]$, $\Gamma_0=\Gamma(q_0)$, is unitary by the defect identities, and by Eq.~\eqref{eq:F} its response to the tuner is 
\[
F(X)=-\Gamma_0+D_{\Gamma_0^\dagger}X(I-\Gamma_0^\dagger X)^{-1}D_{\Gamma_0}.
\]
\par\smallskip
 At $X=\Gamma_0$, Lemma~\ref{lem:defect} gives 
\[
F=-\Gamma_0+D_{\Gamma_0^\dagger}\Gamma_0D_{\Gamma_0}^{-1}=0,
\]
 and Lemma~\ref{lem:fd} gives \[\begin{aligned}
\partial F & = D_{\Gamma_0^\dagger}D_{\Gamma_0^\dagger}^{-2}\partial\Gamma\,D_{\Gamma_0}^{-2}D_{\Gamma_0} \\
& = \mathcal V_\Gamma
\end{aligned}.\] Write $A=\mathcal V_\Gamma(q_0)$.\par\smallskip
 For any unit input $u$ the coherent output amplitude is $\sqrt{\bar N}F u$, hence $F_Q/\bar N=4\|Au\|^2$ at the match. Even a single observed mode suffices in the abstract port model: for $Au\ne0$, select $v=Au/\|Au\|$ and the scalar response $v^\dagger F u$. Its slope has modulus $\|Au\|$.\par\smallskip
 Taking unit vectors $u_j$ with $\|Au_j\|\to\|A\|$ proves sharpness, since $4\|A\|^2=(\partial_q\Lambda_\Gamma)^2$.
\par\smallskip
 Equality for a matched coherent input requires $\|Au\|=\|A\|$. A maximizing vector always exists in finite dimensions; for a multiplication operator on $L^2(V)$ its norm can instead be an essential supremum approached only by increasingly localized fields.\par\smallskip
 The scalar match is the disk automorphism of Lemma~\ref{lem:aut}.
\end{proof}

\paragraph{Optical access.} The block operator above constructs an abstract passive embedding. A specified Maxwell platform with restricted incident and observed channels obeys the same upper bound. Equality for that platform requires a physically accessible probe and collection geometry giving the requisite response and slope. The single-sided resonator at critical coupling below provides such a realization for a scalar resonance.

\paragraph{The optimal measurement for a fixed device.}
Fix the geometry and write $G_{ij}=\langle a_j^\dagger a_i\rangle$, so that $\operatorname{Tr}G=\bar N$. Step~2 gives $F_Q\le4\operatorname{Tr}(GW)$. The largest coefficient $4\|W\|$ can be approached with a bright displaced probe. Let the unit vectors $u$ and $v$ describe illumination and homodyne collection.\par\smallskip
 Define the input mode $w=T^\dagger v/\|T^\dagger v\|$ when $T^\dagger v\neq0$, and the homodyne phase $\phi=\arg(v^\dagger\dot T u)$. Squeeze its quadrature 
\[
X_w(\phi)=\tfrac12(e^{-i\phi}\hat a_w+e^{i\phi}\hat a_w^\dagger)
\]
 by $e^{-2r}$ and displace the probe by $\sqrt{N_c}u$. Since 
\[
\hat b_v=\|T^\dagger v\|\hat a_w+\sqrt{1-\|T^\dagger v\|^2}\,\hat e_v
\]
 up to a vacuum-mode choice, this quadrature reaches the homodyne detector with the stated variance.\par\smallskip
 Hold the probe, squeezing and homodyne settings fixed under differentiation. For vacuum quadrature variance $1/4$ the mean slope and noise at the operating point are
\[
 \partial_q\langle X_v\rangle=\sqrt{N_c}|v^\dagger\dot T u|,\qquad
 4\,\operatorname{Var}(X_v)=v^\dagger(I-TT^\dagger)v+e^{-2r}\|T^\dagger v\|^2 .
\]
If $T^\dagger v=0$ the measured quadrature already has vacuum noise and no squeezing is needed.\par\smallskip
 Otherwise take $\sinh^2 r\to\infty$ with $\sinh^2 r=o(\bar N)$ and $N_c=\bar N-\sinh^2 r$. The Gaussian homodyne Fisher information is at least the squared mean slope divided by the variance. Cauchy--Schwarz gives the maximizing collection vector $v\propto(I-TT^\dagger)^{-1}\dot T u$ for nonzero signal and yields $4u^\dagger W u$ per incident photon.\par\smallskip
 A top eigenvector $u$ of $W$ then gives $4\|W\|$. For $W=0$ the bound and its optimal coefficient both vanish. Quantum wavefront optimization in the negligible-loss setting is discussed in ref.~\cite{Rachbauer2024}.

\paragraph{Where information is absorbed, and how to spend a fixed dose.}
For the selected input and output spaces put $A=D_\Gamma R_\Gamma\Ste$ with the input selection understood. The factorization in Eq.~\eqref{eq:factor} implies 
\[
D_{T^\dagger}^{-1}\dot T=P_\Gamma\mathcal V_\Gamma A
\]
 with the collection included in $P_\Gamma$. Thus 
\[
W\preceq A^\dagger\mathcal V_\Gamma^\dagger\mathcal V_\Gamma A.
\]
\par\smallskip
 Write $G=\sum_j n_j|u_j\rangle\langle u_j|$. Equation~\eqref{eq:right} identifies $\sum_j n_j|(Au_j)(\mathbf r)|^2\,\dd^3r$ with the absorbed photon number measure. For local tensor permittivity, substituting 
\[
\dot\Gamma=-2G_0(G_0+Y)^{-1}\dot Y(G_0+Y)^{-1},
\]
 with $G_0$ the reference admittance, gives
\[
 F_Q\leq\frac{\omega}{2}\sum_j n_j\int_V
 E_j^\dagger\dot\varepsilon^\dagger\varepsilon_a^{-1}\dot\varepsilon E_j\,\dd^3r,\qquad
 \dd\bar N_{\rm abs}=\frac{\omega}{2}\sum_j n_j E_j^\dagger\varepsilon_a E_j\,\dd^3r .
\]
Indeed the waves incident on the tuner are $(G_0+Y)E_j/(2\sqrt{2G_0})$, and the output defect is 
\[
D_{\Gamma^\dagger}^2=4G_0(G_0+Y)^{-1}\Re(Y)(G_0+Y)^{-\dagger}.
\]
\par\smallskip
 The fields here are normalized to one incident watt, and $\varepsilon$ is absolute permittivity. The isotropic formula of the main text follows pointwise. For several real controls, applying it in each real direction gives the matrix upper bound with entries $\int_V\Re[(\partial_i\varepsilon)^*(\partial_j\varepsilon)]\,\dd\bar N_{\rm abs}/(\varepsilon'')^2$.\par\smallskip
 Directions need not share an optimal measurement. For a scalar transparency the equal-prior purification bound in ref.~\cite{MitchisonMassarPironio2002} gives $1-f\le\bar N_{\rm abs,av}[\cosh(d/2)-1]$, with absorbed dose averaged over the two settings. Expanding at regular points recovers $F_Q\le v_\Gamma^2\bar N_{\rm abs}$ with $v_\Gamma$ as in Definition~\ref{def:metric}.

If dose counts just the tuned material, $H=A^\dagger A$. To count an entire absorbing sample, add to $H$ the positive operators for absorption in its untuned regions. Detector loss and light transmitted away from the sample count only if included in the stated dose. Then $W\preceq(v_\Gamma^2/4)H$. On the support of $H$ the largest generalized eigenvalue of $(W,H)$ bounds $\operatorname{Tr}(GW)/\operatorname{Tr}(GH)$; $W$ annihilates the kernel of $H$. Choose a maximizing unit $u$ with $u^\dagger H u>0$ and the homodyne mode above. At dose $B\to\infty$ use at most $\sqrt B$ photons for squeezing and supply the remaining absorbed dose with the displacement. This reaches $4\max(u^\dagger W u)/(u^\dagger H u)$ per absorbed photon. If $H=0$, no information is carried. A cap on peak intensity or on incident photons is a further resource constraint.

To see the distinction with a single material control, take two degenerate polarization channels of the same scalar tuner, $\Gamma(q)=\gamma(q)I_2$, with $\gamma(q_0)=0$ and $v_0=2|\dot\gamma(q_0)|$. In the first polarization send the incident light to the sample through a lossless circulator and put a fixed attenuator of power transmission $1/2$ (or a $50\%$-efficient detector) on the return arm alone, outside the sample. Then $T_1=\gamma/\sqrt2$ while all incident light is absorbed in the sample at $q_0$. In the second polarization a lossless two-port presents $T_2=(a+\gamma)/(1+a\gamma)$ with $a=\sqrt3/2$. Here $1-|T_2|^2=1/4$ is the sample absorption and $\dot T_2=\dot\gamma/4$. Consequently the optimum information per incident photon is $v_0^2/2$ in the first polarization and $v_0^2/4$ in the second. Per photon absorbed in the sample, the respective values are $v_0^2/2$ and $v_0^2$. The operators $W$ and $H$ are diagonal, so mixing the polarizations cannot improve either optimum. The material speed is identical in both arms. Collection and coupling decide which arm wins.

\paragraph{Remarks.} (i) Every inequality in Eq.~\eqref{eq:metro} is linear in $\bar N$: around a tuner with finite budget no state, no resonance and no number of passes produces Heisenberg scaling; that loss restricts quantum metrology to linear scaling is known \cite{Escher2011,DemkowiczDobrzanski2012}, and the new content is that the constant depends on the tuner alone.\par\smallskip
 Repeated use of the device is counted by $R$, and photons in several frequency or time modes by $\bar N$, with the largest $\partial\Lambda$ over the modes. (ii) For a scalar transmission $t=\sqrt\eta e^{iq}$ the first bound is $4\bar N\eta/(1-\eta)$, the limit of lossy phase estimation \cite{Escher2011,DemkowiczDobrzanski2012}; for $t=\sqrt{\eta(q)}$ it is $\bar N(\partial\eta)^2/[\eta(1-\eta)]$, the limit of loss estimation \cite{MonrasParis2007}.\par\smallskip
 Equation~\eqref{eq:metro} holds for every complex, parameter-dependent transmission and every multimode contraction, and its last form depends on the tuner alone. (iii) Coherent light gives $F_Q=4\bar N\|\partial T u\|^2$; for a scalar $t$ the largest quantum advantage is therefore $1/(1-|t|^2)$, and it vanishes at $t=0$, where the bound is attained. (iv) The bound is tight in the multiphoton sense as well: Fock states approach the first inequality of Eq.~\eqref{eq:metro} to $10^{-4}$ in the numerical checks of Supplementary Note~16.

\begin{corollary}[Distinguishability and readout]\label{cor:readout}
For two tuner settings $X,Y$ a distance $d$ apart, the Bures angle between the outputs obeys $A(\rho_X,\rho_Y)\le\sqrt{\bar N}\,d/2$, and the error of discriminating them with equal priors is
\begin{equation}
P_{\rm err}\ \ge\ \tfrac12\Bigl[1-\sin\bigl(\min\{\sqrt{\bar N}d/2,\ \pi/2\}\bigr)\Bigr].
\label{eq:perr}
\end{equation}
An error $\varepsilon\in(0,1/2)$ requires $\bar N\ge[2\arcsin(1-2\varepsilon)/d]^2$; as $\varepsilon\to0$ this necessary lower bound saturates at $\pi^2/d^2$, where Eq.~\eqref{eq:perr} becomes vacuous.
\end{corollary}
\begin{proof}
Let $Z=M_X(Y)$ and $d=2\ath\|Z\|$. For $d>0$, join strict endpoints $X,Y$ by the shortest operator-ball path
\[
\Gamma(s)=M_{-X}\!\left[\frac{\tanh(s/2)}{\|Z\|}Z\right],\qquad 0\le s\le d;
\]
for $d=0$ the endpoints coincide. The path has unit metric speed, and split-off isometric response channels are independent of it by Lemma~\ref{lem:lossless}.\par\smallskip
 Choose the output-environment basis smoothly by $\dot L(s)=iL(s)H(s)$, $L(0)=I$, with the pointwise Hermitian generator $H(s)$ of Lemma~\ref{lem:gauge}. This preserves unitarity and gives a horizontal purification with squared speed $\langle\hat a^\dagger W\hat a\rangle\le\bar N/4$ for unit tuner speed.\par\smallskip
 For finite-mean inputs one can first truncate photon number, integrate the speed bound for the normalized truncations, then remove the cutoff using continuity of endpoint fidelity and convergence of their mean energies. Uhlmann's theorem bounds the observed endpoint angle by this purification length, hence $A\le\sqrt{\bar N}d/2$ also across rank changes.\par\smallskip
 The Helstrom formula\cite{Helstrom1976} and $\|\rho_X-\rho_Y\|_1/2\le\sin A$\cite{FuchsvandeGraaf1999} give the stated error bound.
\par\smallskip
 For $d>0$ it supplies a necessary energy and loses force as $\sqrt{\bar N}d$ reaches $\pi$. For example, at $T=q=0$ a single photon gives probabilities $(1-q^2,q^2)$, pointwise SLD information zero, and endpoint Bures angle $\arcsin|q|$.
\end{proof}

\begin{corollary}[One photon]\label{cor:onephoton}
Let exactly one photon, in any state of the probe and ancilla modes, pass through passive linear optics containing a linear tuner whose settings $X,Y$ lie a distance $d$ apart, and let any measurement act on the observed outputs. With equal priors the error of telling the settings apart obeys
\begin{equation}
P_{\rm err}\ \ge\ \tfrac12\bigl[1-\tanh(d/2)\bigr]=\frac1{1+K},\qquad K=e^d .
\label{eq:onephoton}
\end{equation}
\end{corollary}
\begin{proof}
The photon either reaches the observed modes, with amplitude $x$ and probability $P=\|x\|^2$, or is absorbed in unobserved loss channels, which leaves the observed modes in vacuum. The output is therefore 
\[
\rho_X=(1-P_X)|0\rangle\langle0|\oplus|x\rangle\langle x|,
\]
 block diagonal in photon number, and likewise for $Y$.\par\smallskip
 The root fidelity of two such states is the sum of the blockwise root fidelities, $\sqrt{F}=\sqrt{(1-P_X)(1-P_Y)}+c\sqrt{P_XP_Y}$ with $c$ the heralded overlap. Write $a=\sqrt{(1-P_X)(1-P_Y)}$ and $b=c\sqrt{P_XP_Y}\in[0,1]$.
\par\smallskip
 Corollary~\ref{cor:herald} gives $a\ge(1-b)\sech(d/2)$, so $\sqrt F\ge(1-b)\sech(d/2)+b\ge\sech(d/2)$.\par\smallskip
 The Helstrom error obeys $P_{\rm err}\ge\frac12(1-\sqrt{1-F})$ \cite{FuchsvandeGraaf1999}, and $\sqrt{1-\sech^2(d/2)}=\tanh(d/2)$.
\end{proof}
Since $\tanh u<\sin u$ for $0<u\le\pi/2$, Eq.~\eqref{eq:onephoton} is tighter than Eq.~\eqref{eq:perr} at $\bar N=1$, and unlike it never vanishes: a photon that can be lost cannot read a lossy tuner without error. For an emitter in a cavity, whose two states lie $d=\ln(1+2C)$ apart (Supplementary Note~11) and which acts linearly on a single photon, $P_{\rm err}\ge1/[2(1+C)]$ for every passive optics around the cavity. The sharp threshold for $1\%$ error follows below. For dispersive readout $d=2\,\ash(\chi/\gamma_i)$ (Supplementary Note~12), an error $\epsilon<1/2$ requires $\bar N\ge[\arcsin(1-2\epsilon)/\ash(\chi/\gamma_i)]^2$. As $\epsilon\to0$ this necessary Bures-angle bound saturates at 
\[
\pi^2/[4\,\ash^2(\chi/\gamma_i)]\simeq\pi^2\gamma_i^2/(4\chi^2)
\]
 for $\chi\ll\gamma_i$ and becomes vacuous: it does not predict perfect discrimination at finite energy. For independent photon trials the sharper small-error cost grows as $\ln(1/\epsilon)$. A coherent probe with the two responses placed symmetrically about the origin, at the largest separation $2\tanh(d/4)$ of Lemma~\ref{lem:sep}, has error $\frac12\{1-[1-e^{-4\bar N\tanh^2(d/4)}]^{1/2}\}$ (Fig.~4c). For comparison, coherent probes of a scalar linear tuner give pure coherent outputs. The largest possible field separation for mean incident number $\bar N$ is $2\sqrt{\bar N}\tanh(d/4)$ by Lemma~\ref{lem:sep}. Projection onto the direction of the field difference gives the same upper bound if there are several outputs. Opposite scalar returns attain it. The squared coherent-state overlap is therefore at least $\exp[-4\bar N\tanh^2(d/4)]$, with equality for this placement. Substitution into the equal-prior pure-state Helstrom formula gives the coherent curves in Fig.~4c of the main text.

\paragraph{Sharp one-photon limit.}
With one photon in total across the probe and bypass modes, a detection and an empty output can each identify a tuner setting. Write $D=\tfrac12\|\rho_X-\rho_Y\|_1$. The optimum equal-prior error is $(1-D)/2$. For tuner distance $d>0$ put $h=d/2$. Then
\[
 D\le D_*(d)=\max_{u\ge0}\{\tanh^2(u+h)-\tanh^2 u\}.
\]
A scalar tuner attains equality with a lossless two-port and a photon counter.

To see the bound, first take a pure input. The Helstrom projection can be chosen block diagonal in the vacuum and one-photon sectors because both states have that form. Of its two complementary outcomes choose the one excluding the vacuum. Its one-photon projector $Q$ gives $D=|\|Qx\|^2-\|Qy\|^2|$, where $x,y$ are the surviving amplitudes, including the bypass modes. Projection contracts the ball distance, so $d(Qx,Qy)\le d$ by Theorem~\ref{thm:multi}. Distance to the origin is $2\ath\|\cdot\|$. The reverse triangle inequality thus bounds the difference of the two radial coordinates $\ath\|Qx\|$ and $\ath\|Qy\|$ by $h$. Writing $u$ for the smaller gives the stated bound. Unit-norm endpoints follow by attenuation (Lemma~\ref{lem:atten}), and convexity of trace distance extends the result to mixed inputs.

At the maximum, $a=\tanh u$ and $b=\tanh(u+h)$ satisfy $a(1-a^2)=b(1-b^2)$, hence $a^2+ab+b^2=1$. This equation has exactly one solution: its left side increases from $\tanh^2 h$ to $3$ as $u$ runs from zero to infinity. The objective initially increases and tends to zero at infinity. For a scalar tuner, a disk automorphism carries the two settings to $a,b$ on the same radius: map the first to zero, rotate the second to $\tanh h$, then apply $z\mapsto(z+a)/(1+az)$. Lemma~\ref{lem:aut} realizes this map with a lossless two-port. Direct photon counting then gives $D=b^2-a^2$ exactly. For $d=0$ both outputs coincide. With $d=\ln(1+2C)$ the minimum errors at $C=2,10,50$ are $0.22049$, $0.07668$ and $0.01874$, respectively (Fig.~3d). Setting $(1-D_*)/2=0.01$ gives $C=96.5744$ at threshold. The resonant single-sided cavity of Supplementary Note~11 provides a direct realization. In its sign convention, setting $\gamma_e/\gamma_i=(1-a)/(1+a)$ gives reflected amplitudes $-a$ and $-b$. The count rate alone then distinguishes the states with the optimal error.

\paragraph{Independent one-photon trials.}
For one photon, the output consists of vacuum and a surviving vector. Its root fidelity at two settings is $f=\sqrt{(1-P_X)(1-P_Y)}+|\langle x,y\rangle|\ge\sech(d/2)$ by Corollary~\ref{cor:herald}, also for mixed inputs by concavity. Fidelity multiplies for $m$ independent trials with predetermined choices of illumination and embedding. For a scalar tuner at equal priors,
\[
 \tfrac12[1-\sqrt{1-\sech^{2m}(d/2)}]\le P_{\rm err,opt}^{(m)}
 \le \tfrac12\sech^{2m}(d/2).
\]
The first bound allows a joint final measurement. For the second, place one return at zero and the other at $\tanh(d/2)$ and assign any count to the latter. Only a string of empty outputs under the second setting causes an error. The bounds have the same exponent $2\ln\cosh(d/2)=d^2/4+O(d^4)$. In the emitter example the inaccessible baths and cycling elastic transition are part of the specification. For comparison, suppose all radiation of a radiatively broadened cycling transition is collected as well as the reflected light, with only intrinsic cavity loss unobserved. At $\gamma_e=\gamma_i$ the uncoupled emitter gives no count. The coupled-state intracavity field is $1/(1+C)$ of the uncoupled value, hence a miss has probability $(1+C)^{-2}$. Counting any return or radiated photon then achieves error $1/[2(1+C)^2]$ at equal priors.

\begin{corollary}[Resonant and material sensors]\label{cor:sense}
If the measurand shifts only the frequency, at fixed intrinsic loss, coupling and background, of a resonance of intrinsic field decay rate $\gamma_i$ (Supplementary Note~8), every passive readout with every probe state satisfies $F_Q\le\bar N(\partial_q\omega_0)^2/\gamma_i^2$, so after $R$ repetitions $\delta\omega_0\ge\gamma_i/\sqrt{R\bar N}$, or $\delta\omega_0/\omega_0\ge1/(2Q_i\sqrt{R\bar N})$ with $Q_i=\omega_0/2\gamma_i$. Coherent light at critical coupling attains the bound. If the measurand changes an isotropic permittivity in a region $V$ (Supplementary Note~5), $F_Q\le\bar N\,\mathrm{ess\,sup}_V(|\partial_q\varepsilon|/\varepsilon'')^2$, independent of the size of $V$.
\end{corollary}
\begin{proof}
The resonance is the one-port impedance $z=\gamma_i+i(\omega_0-\omega)$ behind a lossless structure (Supplementary Note~8), with 
\[
\partial\Lambda=|\partial z|/\Re z=|\partial\omega_0|/\gamma_i
\]
 at constant $\gamma_i$; Theorem~\ref{thm:metro} gives the first claim, and the Cram\'er--Rao bound the second.\par\smallskip
 Homodyne detection along the output displacement measures the signed shift at the match. The local oscillator supplies the phase reference outside the incident-photon budget.
\par\smallskip
 For a single-sided resonator with external rate $\gamma_e=\beta\gamma_i$ probed on resonance, 
\[
r=(\gamma_i-\gamma_e-i\Delta)/(\gamma_i+\gamma_e-i\Delta)
\]
 with $\Delta=\omega-\omega_0$, so 
\[
|\partial_{\omega_0}r|=2\gamma_e/(\gamma_i+\gamma_e)^2
\]
 at $\Delta=0$ and a coherent probe gives 
\[
F_Q=4\bar N|\partial r|^2=16\beta^2\bar N/[\gamma_i^2(1+\beta)^4],
\]
 equal to $\bar N/\gamma_i^2$ at $\beta=1$.\par\smallskip
 At coupling $\beta$, Theorem~\ref{thm:metro} gives $F_Q\le\bar N(1-|r|^2)/\gamma_i^2$ with $1-|r|^2=4\beta/(1+\beta)^2$; the ratio of this to the coherent value is $(1+\beta)^2/4\beta$, the largest gain nonclassical light can offer at that coupling, and it is one at critical coupling. The material statement follows from Theorem~\ref{thm:metro} with the line element of Theorem~\ref{thm:mat}.
\end{proof}

\begin{corollary}[Thermal noise]\label{cor:noise}
If every lossy part of the structure and of the tuner is at one temperature, with thermal occupation $n_{\rm th}$ at the operating frequency, and all other inputs are thermal with the same occupation, the occupation that a one-port response $f$ adds to its output is $n_{\rm th}(1-|f|^2)$ \cite{Twiss1955,WedgeRutledge1992}, and
\[
n_{\rm th}(1-|f|^2)\ \ge\ 2n_{\rm th}\,\Bigl|\frac{\partial f}{\partial\Lambda_\Gamma}\Bigr| .
\]
At optical frequencies and room temperature $n_{\rm th}$ is negligible, so this corollary matters for infrared and lower frequencies.
\end{corollary}
\begin{proof}
Write $f=F(\Gamma)_{is}$ for the selected response from signal port $s$ to observed output $i$, where $F(\Gamma)$ is the full terminated external scattering matrix. Internal thermal loss contributes $n_{\rm th}[I-F(\Gamma)F(\Gamma)^\dagger]_{ii}$ photons \cite{Twiss1955,WedgeRutledge1992}.\par\smallskip
 The other thermal external inputs add $n_{\rm th}\sum_{j\ne s}|F(\Gamma)_{ij}|^2$, bringing the total to $n_{\rm th}(1-|f|^2)$.
\par\smallskip
 Differential contraction into the scalar response disk gives $2|\partial_q f|\le(1-|f|^2)\partial_q\Lambda_\Gamma$ along the sweep.
\end{proof}

Absorption (Proposition~\ref{prop:absorb}), noise and Fisher information are thus three readings of one inequality: the defect $1-|F|^2$ that a structure must carry is what makes the response sensitive, noisy and informative at once.

A warm bath can itself supply the illumination. With vacuum at the signal input, a thermal loss input of occupation $n_T$ and transmission $\eta(q)$ give a thermal output of mean $m=(1-\eta)n_T$. Its geometric number distribution gives $F_Q=\dot m^2/[m(1+m)]$ for $m>0$ even with zero incident signal photons. The vacuum condition in Theorem~\ref{thm:metro} fixes which field supplies the information.

\note{Supplementary Note 14. Scope}
\par\medskip\noindent \emph{Boundary responses.} Inverse defects require strict contractions. Responses of norm one are covered by Lemmas~\ref{lem:lossless} and~\ref{lem:atten}: lossless directions are independent of the tuner, and distances to boundary points are limits of distances between attenuated responses.
\par\medskip\noindent \emph{Lossless elements.} A phase sweep of a lossless scalar tuner has infinite budget. A real element has a finite budget when it moves smoothly over a finite control range and its loss stays above zero in every state.
\par\medskip\noindent \emph{Bandwidth.} The proof uses bounded operators, positivity and a bounded feedback inverse, so it applies to frequency-domain multipliers with a uniform gap from the boundary \cite{Staffans2012,WeissStaffans2013}; at each frequency the scalar results apply and the worst frequency of a band decides. Bode--Fano limits constrain a fixed state across frequency and are complementary.
\par\medskip\noindent \emph{Time modulation.} If the control varies during propagation, frequencies couple and energy can be exchanged with the modulation source. The law applies to the complete frequency-coupled operator only when that operator is passive.
\par\medskip\noindent \emph{Nonlinearity, saturation and gain.} The tuner is described by linear scattering. Optical nonlinearity and emitter saturation by several simultaneous photons are outside the model, and gain breaks passivity; the law applies to every passive linear section between active or nonlinear stages.
\par\medskip\noindent \emph{Polarization and multiport optics.} Power-normalized Jones matrices and the scattering matrices of passive optical multiports, with their selected blocks, are contractions. A chain matrix that relates forward and backward waves across a device is not, and is not used. A two-mode rotation $\rho R(\theta)$, $0\le\theta\le\pi/2$, has $\|R^\dagger\dd R\|=|\dd\theta|$, so at $\rho\ge0.9$ it requires $\Lambda\ge(\pi/2)/\sinh(-\ln0.9)=14.88$.
\par\medskip\noindent \emph{Other waves.} The argument uses only power-normalized amplitudes and a structure that creates no energy, so it applies to acoustic, elastic and matter waves with a passive scattering description.

\note{Supplementary Note 15. Relation to prior work}
Supplementary Table~\ref{tab:design} marks, for every closed-form limit of this work, whether it is new, generalizes an earlier result, or reduces to one. The paragraphs below give each reduction.
\paragraph{Mathematical tools.} The contraction used throughout is, for scalar responses, the Schwarz--Pick lemma \cite{Pick1916,Ahlfors1973}, and for operator responses the contraction of the Carath\'eodory--Kobayashi geometry of operator balls under holomorphic maps \cite{Kobayashi1967,Harris1979,Franzoni1980}; the terminated response is a Redheffer star product \cite{Redheffer1960}. Helton introduced this geometry into circuit theory \cite{Helton1982}, Allen and Healy used it for broadband matching \cite{Allen2004}, and the hyperbolic structure of the Smith chart is classical \cite{Beardon1983,Ohira2020}. The quantum results use second quantization of passive linear optics \cite{GoughZhang2015}, the purification bound on quantum Fisher information \cite{Escher2011} and the Bures geometry of quantum states \cite{BraunsteinCaves1994,FuchsvandeGraaf1999}. None of these tools is new. The reconfiguration law, the identification of the tuning budget and its device consequences were established for microwave networks in ref.~\cite{Nadarloo2026}; this work carries the law to fields, resonances, photons and measurement.

\paragraph{Material figures of merit.} Tamagnone \emph{et al.} \cite{Tamagnone2014} proved that a graphene sheet switched between conductivities $\sigma_A,\sigma_B$ satisfies 
\[
(|t_A|-|t_B|)^2/[(1-|t_A|^2)(1-|t_B|^2)]\le\gamma_M=|\sigma_A-\sigma_B|^2/(4\Re\sigma_A\Re\sigma_B)
\]
 in reflection and transmission. Zanotto \emph{et al.} \cite{Zanotto2015} proved for any geometry that a phase or amplitude actuator switched between permittivities $\varepsilon_I,\varepsilon_{II}$ obeys loss bounds set by 
\[
\gamma_{\rm mat}=\max_{\mathbf r}|\varepsilon_I-\varepsilon_{II}|^2/(4\varepsilon_I''\varepsilon_{II}''),
\]
 a pointwise quantity. In the present language $\gamma_M=\gamma_{\rm mat}=\sinh^2(d/2)$, and both results follow from the two-state inequality \eqref{eq:master} (Supplementary Note~6). Tamagnone \emph{et al.} already allowed any passive scattering structure around the sheet, including nonreciprocal ones, and their Kerr-rotation bound is phase sensitive for equal moduli. Zanotto \emph{et al.} already retained the complex unequal-amplitude difference in their continuum multiport analysis. Its scalar local limit follows by taking neighbouring settings. Here the operator construction covers tensor permittivity and nonreciprocal backgrounds and retains the forward and adjoint absorption weights. Those weights determine the spatial bound on the information that reaches the detector.

\paragraph{Volume bounds.} Bounds on optical response from material loss and energy conservation \cite{MillerOD2016,KuangMiller2020,Chao2022} limit what a given volume of a given material can scatter or absorb, and grow with that volume. Shim \emph{et al.} \cite{Shim2024} extended them to multifunctional and tunable response through semidefinite relaxations of cross-correlation constraints, evaluated numerically for each design region; their bounds on reflectivity contrast rise with thickness. Theorem~\ref{thm:mat} bounds a different quantity, the motion of the response, and that bound does not grow with volume. The two kinds of limit are complementary: a large tuned volume can raise the sensitivity and the scattering strength of a device without raising its budget.

\paragraph{Programmable structures.} del Hougne and coworkers derive electromagnetic bounds on realizing target transfer functions and wavefronts with programmable metasurfaces, using multiport network models with measured parameters and semidefinite relaxation \cite{DelHougne2026b,DelHougne2026}, and set out the programme of an electromagnetic information theory for such systems \cite{DelHougne2026c}. Their bounds are numerical and specific to a measured structure, and they can be tighter for that structure. The budget is closed-form, computed from the tuning element alone before any structure exists, and bounds every structure that could be built around it. Clements \emph{et al.} \cite{Clements2016} showed that balanced loss leaves the implemented unitary intact up to a scale factor; Proposition~\ref{prop:mesh} quantifies what that common loss must be for a given reprogramming and element.

\paragraph{Resonant phase control.} Constant-amplitude $2\pi$ phase modulation through pole--zero winding \cite{Krasnok2026} uses a closed trajectory of one resonance in frequency and intrinsic loss. Supplementary Note~8 shows that this trajectory spends exactly the budget the phase law requires, so it is optimal, and that one affine control on a finite sweep needs at least two resonances for a full turn.

\paragraph{Quantum metrology.} For a single mode with complex transmission $t=\sqrt{\eta(\chi)}e^{i\theta(\chi)}$, Birchall \emph{et al.} \cite{Birchall2020} derived the bound $F_Q\le\bar N[4\eta^2(\partial_\chi\theta)^2+(\partial_\chi\eta)^2]/[\eta(1-\eta)]$ for correlated phase and loss, saturable in a limiting sense, with the classical limit smaller by the factor $1-\eta$. Since 
\[
4|\partial t|^2=4\eta(\partial\theta)^2+(\partial\eta)^2/\eta,
\]
 their bound is exactly $4\bar N|\partial t|^2/(1-|t|^2)$, the scalar form of the first inequality of Theorem~\ref{thm:metro}; it contains the limits of lossy phase estimation \cite{Escher2011,DemkowiczDobrzanski2012} and of loss estimation \cite{MonrasParis2007,Nair2018}. Theorem~\ref{thm:metro} generalizes the bound to multimode transfer matrices of arbitrary passive structures, by a gauge argument on the purification, and also identifies the reduction to the tuner alone through the reconfiguration law, and the identification of the supremum over unrestricted passive embeddings and states, $(\partial_q\Lambda)^2$, approached by matched coherent probes and attained for a maximizing mode. Belsley \emph{et al.} \cite{Belsley2022} showed that coherent light in a critically coupled all-pass ring estimates an evanescently coupled absorption better than any single-pass quantum strategy, and that at the optimum the coherent quantum Fisher information equals the bound of Birchall \emph{et al.} for that ring. The ring matches its roundtrip amplitude $a=e^{-x}$, where $x=\alpha_T L/2$ for total power attenuation coefficient $\alpha_T$ and circumference $L$. Theorem~\ref{thm:metro} gives its optimum per incident photon as 
\[
4|\partial_q a|^2/(1-a^2)^2=(\partial_q\alpha_T/\alpha_T)^2(x/\sinh x)^2
\]
 at fixed $L$, exactly the critical-ring result of ref.~\cite{Belsley2022}. As the roundtrip loss tends to zero, $x/\sinh x\to1$ and the continuous decay-rate result follows.

The fixed-device optimum of Note~13 identifies the illuminating and collecting modes at arbitrary mode mixing and loss. Normalizing by the photons absorbed in a specified sample gives a different generalized eigenvalue. Traversals, incident photons and absorbed photons are distinct resources in dose-limited interferometry\cite{KoppellKasevich}. Binary discrimination of fixed beam-splitter channels with number-diagonal signal states was studied in ref.~\cite{Nair2011}. The scalar $D_*(d)$ limit here also optimizes the placement of the channel pair by passive optics.

\paragraph{Fisher information in scattering.} Bouchet \emph{et al.} \cite{Bouchet2021} expressed the Fisher information of coherent light as $4\langle u|\partial S^\dagger\partial S|u\rangle$ and identified the optimal input wavefronts as top eigenvectors of this operator; Horodynski \emph{et al.} \cite{Horodynski2021} showed that the average quantum Fisher information about a particle in a lossless disordered medium is independent of the scattering strength; and H\"upfl \emph{et al.} \cite{Hupfl2024} showed that Fisher information obeys a continuity equation with sources where the permittivity depends on the parameter and sinks where the medium absorbs. Theorem~\ref{thm:metro} bounds the largest eigenvalue of the operator of ref.~\cite{Bouchet2021} for any lossy structure, $\lambda_{\max}(\partial T^\dagger\partial T)\le\|D_T\|^2\|D_{T^\dagger}\|^2(\partial_q\Lambda)^2/4$, extends the bound from coherent light to every quantum state, and bounds the net outcome of the sources and sinks of ref.~\cite{Hupfl2024} by one number: the information that reaches all detectors together, per photon, is at most $(\esssup|\partial_q\varepsilon|/\varepsilon'')^2$, however the material is arranged.

\paragraph{Cavity quantum electrodynamics.} The cooperativity is the established figure of merit of cavity interfaces \cite{ReisererRempe2015}. Goto \emph{et al.} \cite{Goto2019} introduced the internal cooperativity $C=g^2/(2\gamma_i\gamma_a)$, showed that the efficiency of cavity-based single-photon generation is limited by it alone, with optimum external coupling $\gamma_e=\gamma_i\sqrt{1+2C}$, and Utsugi \emph{et al.} \cite{Utsugi2025} found the same optimum coupling for atom--photon controlled-phase gates in the long-pulse limit. Supplementary Note~11 identifies $1+2C$ as the ratio of the two state impedances, so that $K=1+2C$ is the commutation quality factor of the emitter, and explains the optimum coupling as the geometric mean of those impedances, the point at which a lossless embedding places the two states symmetrically about the centre of the disk. It then derives the complete fidelity--success frontier for an emitter phase flip heralded in one elastic output mode, which these model studies do not give. Gorshkov \emph{et al.} \cite{Gorshkov2007} showed earlier that the retrieval efficiency of a cavity memory, $C/(1+C)$, does not depend on the retrieval technique, an early instance of cooperativity-only limits. The same note shows that the adiabatic source efficiency without repumping of ref.~\cite{Goto2019} equals half the separation of the two conditional reflections of the cavity, Eq.~\eqref{eq:goto}, so that their bound is the largest separation of two points a distance $\ln(1+2C)$ apart (Lemma~\ref{lem:sep}). Duan and Kimble \cite{DuanKimble2004} and Reiserer \emph{et al.} \cite{Reiserer2014} proposed and demonstrated the reflection gate analysed here; heralded protocols with auxiliary atoms \cite{Borregaard2015,SorensenMolmer2003} use further levels and detections and are outside a single passive termination, although every passive reflection within them obeys Theorem~\ref{thm:gate}. For dispersive readout, the optimum $\gamma_e=\chi$ without internal loss is standard \cite{Blais2021}; Supplementary Note~12 gives the exact optimum $\gamma_e=(\chi^2+\gamma_i^2)^{1/2}$ with internal loss and proves that no passive chain exceeds it.

\note{Supplementary Note 16. Experimental benchmarks and numerical checks}
\paragraph{Quantitative benchmarks and testable predictions.}
Although the bounds of this work are universal across passive linear structures, they yield sharp, falsifiable numerical predictions when evaluated on published material constants and cavity-QED or tabletop metrology experiments. Supplementary Table~\ref{tab:exp} collects six representative benchmarks derived directly from the formulas in Supplementary Notes~5--13. Three are material ceilings that no passive resonator or metasurface can beat without changing the medium or breaking the single-frequency linear passive model (gated ITO, silicon free carriers and pristine GST); three are directly testable experimental protocols predicting quantitative optima or crossovers (the three distinct cavity-QED outcouplings for a single emitter, the collapse of quantum sensing advantage at critical coupling, and the polarization split between flux-limited and dose-limited wavefronts).

\begin{table}[!ht]
\centering
\footnotesize
\setlength{\tabcolsep}{4pt}
\caption{\textbf{Quantitative experimental benchmarks and testable predictions.} Every entry follows directly from the closed-form bounds and published parameters in Supplementary Notes~5, 6, 8, 11 and 13.}
\label{tab:exp}
\begin{tabular}{>{\raggedright\arraybackslash}p{2.7cm}>{\raggedright\arraybackslash}p{4.6cm}>{\raggedright\arraybackslash}p{6.6cm}}
\toprule
Platform & Input parameters & Falsifiable prediction\\
\midrule
Gated ITO pixel ($1550$~nm) \cite{Huang2016} & Monotone Drude sweep, $\tau=5.69$~fs, $5\times$ interfacial density swing ($\Lambda=11.24$) & Full $2\pi$ reflection sweep must drop to $R_{\min}\le34.4\%$; maintaining $R_{\min}\ge50\%$ throughout requires $\ge12.7\times$ carrier swing.\\
Silicon free-carrier shifter ($1550$~nm, carrier-absorption-limited) \cite{Soref1987} & $10\times$ density sweep ($10^{17}\!\to\!10^{18}~\mathrm{cm}^{-3}$): $\Lambda_e=19.46$, $\Lambda_h=67.54$ & Synchronous $\pi$-sweep loss floor is $1.40$~dB ($0.161$~Np, electrons) vs.\ $0.40$~dB ($0.047$~Np, holes); shifting holes to $10^{16}\!\to\!10^{17}~\mathrm{cm}^{-3}$ lowers it to $0.26$~dB ($0.029$~Np).\\
Pristine GST switch \& antinode film ($1550$~nm) \cite{ZhengGST2018} & $n_a=3.89+0.02i$, $n_c=6.63+1.09i$ ($\nu=20.75$); $99\%$ rear mirror ($b=0.00251$) & Binary $\pi$ step loses $\ge0.84$~dB ($1.18$~dB if $k_a$ doubles); antinode film/mirror loss crosses $50\%$ at $L=4.0$~nm; crystalline phase cancellation cuts sensing to $70.3\%$ ($100$~nm) and $22.8\%$ ($200$~nm).\\
Single-emitter cavity ($C=50$, $C=10$) \cite{Goto2019,Utsugi2025} & Single-sided cavity, resonant elastic scattering, $d=\ln(1+2C)$ & Three distinct optimal outcouplings for the \emph{same} cavity: exact phase flip at $\gamma_e/\gamma_i=10.05$ ($4.58$) giving $P_*=0.671$ ($0.412$); sharp 1-photon counting at undercoupled $\gamma_e/\gamma_i=0.931$ ($0.771$) giving $P_{\rm err}=1.87\%$ ($7.67\%$); multi-trial exponent at $\gamma_e/\gamma_i=1.000$ giving $3.25$ ($1.75$) per photon.\\
Resonant frequency sensor (any $\beta=\gamma_e/\gamma_i$) & Single-sided cavity probed on resonance, fixed $\gamma_i$ & Maximum quantum advantage over coherent light is $(1+\beta)^2/(4\beta)$ ($1.56\times$ at $\beta=4$, $1.125\times$ at $\beta=2$) and vanishes identically at $\beta=1$, where a laser reaches $\delta\omega_0=\gamma_i/\sqrt{R\bar N}$.\\
Flux- vs.\ dose-limited wavefront test & Identical scalar element in two polarizations: circulator + $50\%$ return loss vs.\ lossless overcoupled ($a=\sqrt3/2$) & Optimal polarization flips between resources: arm~1 wins $2\times$ per incident photon ($v_0^2/2$ vs.\ $v_0^2/4$), while arm~2 wins $2\times$ per sample-absorbed photon ($v_0^2$ vs.\ $v_0^2/2$).\\
\bottomrule
\end{tabular}
\end{table}

\paragraph{Numerical verification.}
Each check below was run in Python with NumPy and SciPy; Supplementary Note numbers refer to the result checked.
\begin{enumerate}
\item Reconfiguration law (Note~3): $1500$ random passive $5\times5$ structures with two observed and three tuner channels, spectral norms uniform in $[0.2,0.999]$, and random $3\times3$ tuners; the largest ratio $d(F(X),F(Y))/d(X,Y)$ was $0.62$ and the largest ratio of line elements $0.59$.
\item Lossless directions (Lemma~\ref{lem:lossless}): $200$ structures with one lossless bypass channel; the bypassed response changed by $0$ within numerical rounding over the tuner settings.
\item Many photons (Theorem~\ref{thm:multi}): $300$ random structures with a $2\times2$ tuner, two observed modes and an ancilla of unit transmission, for $n=2$ and $3$ photons in random symmetric states; the largest ratio of the $n$-photon distance to the tuner distance was $0.46$ and $0.37$.
\item Emitter (Theorem~\ref{thm:gate}): $4\times10^4$ random passive two-ports around the two emitter states at $C=50$ produced no point above the frontier; the single-sided cavity at $\gamma_e=\gamma_i\sqrt{1+2C}$ gives 
\[
|r_u|=|r_g|=0.819002=\tanh(d/4)
\]
 and $r_u+r_g=0$. For Supplementary Table~\ref{tab:qed}, the thresholds $C=198.5$ (router) and $C=720.5$ (exact gate) for $10\%$ loss were evaluated from the closed forms.
\item Constant-amplitude winding (Note~8): the numerically integrated length of the loop of ref.~\cite{Krasnok2026} equals $2\pi/\sinh(-\ln C_d)$ to seven digits for $C_d=0.2$, $0.3$ and $0.6$, with $|r|=C_d$ along the loop.
\item Scalar metrology bound (Note~15): the first inequality of Theorem~\ref{thm:metro} for $t=\sqrt\eta e^{i\theta}$ agrees with the bound of ref.~\cite{Birchall2020} to $4\times10^{-16}$ relative error in $1000$ random cases.
\item Theorem~\ref{thm:metro}: in $2000$ random structures with one to three observed modes the largest ratio of $4\|\partial T^\dagger(I-TT^\dagger)^{-1}\partial T\|$ to $\|D_T\|^2(\partial\Lambda)^2$ was $0.72$. The exact quantum Fisher information of the probes $|1,0\rangle$, $|1,1\rangle$, $(|2,0\rangle+|0,2\rangle)/\sqrt2$, a two-photon state entangled with an ancilla that bypasses the device, and random superpositions of up to three photons, computed from the symmetric logarithmic derivative of the reduced output state in the Fock basis for $40$ random structures, reached at most $0.86$ of the first bound; for nearly lossless structures and Fock states $|n\rangle$, $n\le4$, the ratio reached $0.99995$ and never exceeded one. Coherent light through the matching automorphism gives $F_Q/[\bar N(\partial\Lambda)^2]=1.00000000$, and a critically coupled single-sided resonator gives $F_Q\gamma_i^2/\bar N=1.000000$ ($0.790$ and $0.410$ at $\beta=2$ and $4$, below the coupling-dependent limits $0.889$ and $0.640$).
\item Meshes, modulators and readout (Notes~8, 9, 12): the mesh counterexample has $d(X,Y)=1.2381$, equal to the element distance; Supplementary Table~\ref{tab:ring} was evaluated from the closed form; at $\chi/\gamma_i=6.67$ the single-sided resonator with $\gamma_e=(\chi^2+\gamma_i^2)^{1/2}$ gives $|r_\pm|=0.8613=\tanh(d/4)$ with $r_++r_-=0$.
\item Photon generation (Eq.~\eqref{eq:goto}): for $C=1$, $5$, $50$ and $500$ and $2\times10^4$ outcouplings $\gamma_e/\gamma_i\in[10^{-2},10^3]$, the efficiency of ref.~\cite{Goto2019} equals $\frac12(r_u-r_g)$ to $3\times10^{-16}$; its maximum equals $(\sqrt K-1)/(\sqrt K+1)$ to $10^{-8}$ and lies at $\gamma_e/\gamma_i=\sqrt K$ to the resolution of the grid.
\item One photon (Corollary~\ref{cor:onephoton}): for $C=2$, $10$ and $50$, $2\times10^4$ random passive structures with two or three output modes, lossless and lossy, gave smallest errors $0.225$, $0.078$ and $0.021$, against exact optimal errors $0.22049$, $0.07668$ and $0.01874$, respectively. The weaker fidelity bounds $1/(1+K)$ are $0.167$, $0.045$ and $0.010$.
\item Number of resonances (Proposition~\ref{prop:count}): $80$ random lossless structures each with $N=1,2,3$ resonances swept by one affine control gave at most $359.4^\circ$, $718.7^\circ$ and $1075.8^\circ$ of phase travel.
\item Antinode film (Note~5): numerical integration of the exact Maxwell field for amorphous GST ($n=3.89+0.02i$) at $1550$~nm, a quarter-wave spacer and a $99\%$-power-reflecting backing ($b=0.002513$) gives the film absorption fraction $\eta_V=0.500704$ at $L=4$~nm. With a perfect backing and crystalline GST ($n=6.63+1.09i$), the phase-coherence factor $|\int E^2\dd z|^2/(\int|E|^2\dd z)^2$ is $0.999997$, $0.946829$, $0.702912$ and $0.228244$ at $L=5$, $50$, $100$ and $200$~nm, respectively. Centered differences in the exact admittance $y(\varepsilon)$ with step $10^{-5}$ in real permittivity agree with the Wronskian derivative $-ik_0\int f^2\dd z$ to relative error below $3\times10^{-9}$ for these and the amorphous test thicknesses $1$, $4$, $50$, $100$~nm.
\item Surviving-photon controlled-$Z$ frontier (Note~11): $5\times10^4$ random pairs (seed $20261130$) of disk responses with separation at most $d=\ln(101)$, and independent reference amplitudes $|s|\le1$, produced no violation of either local-phase-corrected or literal fixed-basis fidelity frontier at $C=50$. The largest sampled excess (fidelity minus frontier) was $-1.39\times10^{-4}$ for the local-phase bound and $-1.07\times10^{-2}$ for the fixed-basis bound.
\item Multimode dose and bright homodyne (Note~13): for $500$ random passive (seed $20261130$) $4\times4$ structures with two external and two tuner modes, $4\|W\|/v_\Gamma^2\le0.699$ and $4\lambda_{\max}(W,H)/v_\Gamma^2\le0.854$. In these tests the bright squeezed-homodyne construction attained at least $0.9983$ of the fixed-device incident-photon coefficient with $\bar N=10^6$ and $\sinh^2r=10^3$, and at least $0.9989$ of the dose-normalized coefficient for sample dose $B=10^6$. Here $H$ counts absorption in the tuner, and the reported ratios are sampled values rather than universal constants.
\end{enumerate}

\begin{table}[!ht]
\centering
\caption{\textbf{On-state loss of a resonant modulator at full extinction}, attained by a critically coupled all-pass ring (Supplementary Note~8).}
\label{tab:ring}
\begin{tabular}{lccccc}
\toprule
$\Delta\omega_0/\gamma_i$ & 1 & 2 & 3.93 & 4 & 10\\
On-state loss (dB) & 6.99 & 3.01 & 1.00 & 0.97 & 0.17\\
\bottomrule
\end{tabular}
\end{table}

\begin{table}[!ht]
\centering
\caption{\textbf{Single-emitter devices versus internal cooperativity} $C=g^2/(2\gamma_i\gamma_a)$ (Supplementary Note~11). $P_*$: largest heralding probability of an exact conditional-sign operation; $1-\eta_{\rm route}$: smallest photon loss of a router; $|t_{\rm on}|^2$: largest on-state power of a perfectly blocking switch.}
\label{tab:qed}
\begin{tabular}{lcccc}
\toprule
$C$ & 5 & 50 & 500 & 5000\\
\midrule
$P_*$ & 0.288 & 0.671 & 0.881 & 0.961\\
$1-\eta_{\rm route}$ & 0.553 & 0.197 & 0.063 & 0.020\\
$|t_{\rm on}|^2$ & 0.694 & 0.961 & 0.996 & 0.9996\\
\bottomrule
\end{tabular}
\end{table}

\note{Supplementary Note 17. Design reference}
Supplementary Table~\ref{tab:design} collects the closed-form limits of this work. Each row holds for every fixed, linear, passive structure built around the stated element, at one frequency; across a band the worst frequency decides. To use a row, take the budget of the element from Table~1 of the main text or Supplementary Note~6---the path budget $\Lambda$ for a continuous trajectory, the distance $d$ or the switching ratio $\nu=2\sinh(d/2)$ for two states---and insert it. If the requirement is violated, no coupler, resonance, cascade, interferometer or quantum state of light meets it, and the element, the wavelength or the specification must change. The column ``reached by'' names a structure that attains the limit; a dash means that attainment was not established. The last column states whether a result reduces to an earlier one, generalizes it, or has no counterpart that we found.

Notation: $|t|=e^{-\ell}$ with $\ell$ the loss in nepers, $K=e^d$, $\gamma_i$ the intrinsic field decay rate of a resonance, $C=g^2/(2\gamma_i\gamma_a)$ the internal cooperativity, $\bar N$ the mean photon number entering the device and $R$ the number of repetitions.

{\footnotesize
\setlength{\tabcolsep}{3pt}
\renewcommand{\arraystretch}{1.25}
\setlength{\LTcapwidth}{\textwidth}
\setlength{\tabcolsep}{3pt}
\begin{longtable}{>{\raggedright\arraybackslash}p{2.55cm}>{\raggedright\arraybackslash}p{5.95cm}>{\raggedright\arraybackslash}p{2.4cm}>{\raggedright\arraybackslash}p{3.35cm}>{\raggedright\arraybackslash}p{0.65cm}}
\caption{\textbf{Design reference: closed-form limits for every passive linear structure around a tuning element.} SN: Supplementary Note with the derivation.}\label{tab:design}\\
\toprule
Device or quantity & Limit & Reached by & Relation to earlier work & SN\\
\midrule
\endfirsthead
\multicolumn{5}{l}{\emph{Supplementary Table~\ref{tab:design}, continued}}\\
\toprule
Device or quantity & Limit & Reached by & Relation to earlier work & SN\\
\midrule
\endhead
\midrule\multicolumn{5}{r}{\emph{continued on next page}}\\
\endfoot
\bottomrule
\endlastfoot
\multicolumn{5}{l}{\emph{General law}}\\
Any response, any trajectory & $\dd\bar\Lambda_F\le\dd\Lambda_\Gamma$;\ $\bar d(F(X),F(Y))\le d(X,Y)$ & lossless matched embedding & law of ref.~\cite{Nadarloo2026}, here for optical fields & 3\\
Absorption & $1-|F|^2\ge|\partial F/\partial\gamma|\,(1-|\gamma|^2)$ & lossless embedding & ref.~\cite{Nadarloo2026} & 3\\
Two states & $|t_1-t_2|^2\le\frac{\nu^2}4(1-|t_1|^2)(1-|t_2|^2)$ & every pair, Lemma~\ref{lem:pair} & ref.~\cite{Nadarloo2026}; contains refs.~\cite{Tamagnone2014,Zanotto2015} & 4\\
Largest separation & $|t_1-t_2|\le2\tanh(d/4)$ & antipodal pair & standard geometry & 4\\
Lossless directions & a lossless output direction does not depend on the tuner & --- & maximum-modulus argument & 1\\
\multicolumn{5}{l}{\emph{Materials}}\\
Isotropic material, trajectory & $\bar\Lambda_F\le\Lambda_V=\int\esssup_V|\dd\varepsilon|/\varepsilon''$; a larger volume with the same local trajectory adds nothing & approached by a straight section, to $O(\ell^3)$ & local trajectory with spatial supremum & 5, 7\\
Two material states & 
\[
\nu^2=\esssup_V|\varepsilon_1-\varepsilon_2|^2/(\varepsilon_1''\varepsilon_2'')
\]
 & matched thin antinode film for a uniform material, negligible backing loss & generalizes $\gamma_{\rm mat}$ of ref.~\cite{Zanotto2015}: $\gamma_{\rm mat}=\nu^2/4$ & 5, 6\\
Conducting sheet & $\nu^2=|\sigma_1-\sigma_2|^2/(\Re\sigma_1\Re\sigma_2)$ & lossless embedding & reduces to $\gamma_M$ of ref.~\cite{Tamagnone2014}: $\gamma_M=\nu^2/4$ & 6\\
Phase actuator & $4T_{\min}/(1-T_{\min})^2\le\nu^2/4$ & --- & reduces to ref.~\cite{Zanotto2015} & 6\\
Index tuning, constant $k$ & $\Lambda=\Delta n/k\,[1+O(k^2/n^2)]$ & --- & new as a trajectory budget & 6\\
Loss-coupled tuning, constant $\zeta$ & $\Lambda\simeq(1+\zeta^{-2})^{1/2}\ln(k_1/k_0)$ & --- & new as a trajectory budget & 6\\
\multicolumn{5}{l}{\emph{Phase shifters and delay}}\\
Phase shifter & $\Phi\le\Lambda\sinh\ell_{\max}$;\ $\bar\ell\ge\ash(\Phi/\Lambda)$ & constant-loss trajectory & ref.~\cite{Nadarloo2026} & 4\\
Waveguide $\pi$ shifter, synchronous monotone sweep & $\ell_\pi\ge\ash(\pi/\Lambda)$, $\Lambda\simeq\Delta n/k$ at weak extinction & straight section, to second order & new as a bound for every structure & 7\\
Electro-optic shifter, synchronous monotone sweep (leading order) & $\Delta E\sinh\ell_\pi\ge2\pi k/(n^3|r|)$; for a uniform field $V/g$, $V_\pi\sinh\ell_\pi\ge2\pi kg/(n^3|r|)$ & straight section at low loss, full overlap & given uniform synchronous field and electrode gap & 7\\
Free-carrier shifter & $\Phi\le(1+\zeta^{-2})^{1/2}\ln(k_1/k_0)\sinh\ell_{\max}$ & --- & new & 6, 7\\
Tunable delay, zero-free sweep over bandwidth $B$ & $|\Delta\tau|\le[\Lambda(\omega_L)+\Lambda(\omega_H)]\sinh\ell_{\max}/B$ & --- & new & 7\\
Constant-amplitude $2\pi$ phase & $\Lambda\ge2\pi/\sinh\ell$ & pole--zero loop & shows the loop of ref.~\cite{Krasnok2026} optimal & 8\\
One affine control & phase travel $<2\pi N$ for $N$ resonances & --- & degree counting, as for an all-pass filter of order $N$ & 8\\
Single-resonance reflector, $\beta=\gamma_e/\gamma_i>1$ & $|r|_{\min}=\frac{\beta-1}{\beta+1}$,\ 
\[
\Phi=2\arctan\frac{\Lambda}{2(\beta-1)}+2\arctan\frac{\Lambda}{2(\beta+1)}
\]
 & exact & standard coupled-mode theory & 8\\
\multicolumn{5}{l}{\emph{Resonances and modulators}}\\
Resonance budget & $\Lambda=\int(\dd\omega_0^2+\dd\gamma_i^2)^{1/2}/\gamma_i$;\ $|\dd z|/\gamma_i\le\esssup_V|\dd\varepsilon|/\varepsilon''\ \text{(first order)}$ & conditions of Proposition~\ref{prop:pert} & new as a budget; $\Delta\omega_0/\gamma_i$ is a standard figure of merit & 8\\
Modulator, full extinction & on-state loss $\ge10\log_{10}(1+4\gamma_i^2/\Delta\omega_0^2)$ dB & critically coupled ring & generalizes the ring trade-off to every structure & 8\\
Modulator, extinction $E_r$ & $L_1\ge\frac{b+(b^2-4\nu^4E_r)^{1/2}}{2\nu^2E_r}$,\ $b=\nu^2(1+E_r)+4(\sqrt{E_r}-1)^2$ & passive two-port, Lemma~\ref{lem:pair} & new & 8\\
\multicolumn{5}{l}{\emph{Programmable meshes and polarization}}\\
Mesh, uniform loss & $\sinh\ell\ge\sin(\Theta/2)/\sinh(d_{\rm e}/2)$ & --- & mesh law of ref.~\cite{Nadarloo2026} for balanced optical loss\cite{Clements2016} & 9\\
Mesh, any loss & $\cosh\frac{d_{\rm e}}2\ge\sup_u\frac{|1-\langle Xu,Yu\rangle|}{[(1-\|Xu\|^2)(1-\|Yu\|^2)]^{1/2}}$ & --- & operator law of ref.~\cite{Nadarloo2026} & 9\\
Continuous reprogramming & $\sum_j\Lambda_j\ge\int\|U^\dagger\dd U\|/\sinh\ell$ & --- & path law of ref.~\cite{Nadarloo2026} & 9\\
$n$-photon survival & $P_n\le(\sqrt{1+x^2}-x)^{2n}$,\ $x=\sin(\Theta/2)/\sinh(d_{\rm e}/2)$ & --- & new & 9\\
Polarization rotation by $\theta$ & $\Lambda\ge\theta/\sinh\ell$ at uniform loss & --- & new & 14\\
\multicolumn{5}{l}{\emph{Many photons}}\\
Heralded $n$-photon states & $1-c\sqrt{P_XP_Y}\le\cosh\frac d2\,[(1-P_X)(1-P_Y)]^{1/2}$ & vector-pair synthesis & scalar antecedent\cite{MitchisonMassar2001}, operator converse here & 10\\
Perfect heralded discrimination & $\sqrt{P_XP_Y}\le1-\sech(d/2)$ & balanced bypass and opposite returns & exact at equal success & 10\\
\multicolumn{5}{l}{\emph{Emitters in cavities}}\\
Emitter as a tuner & $K=1+2C$,\ $d=\ln(1+2C)$ & --- & new; $C$ from ref.~\cite{Goto2019} & 11\\
Heralded emitter phase flip, one elastic mode & $\mathcal F\le\min\{1,\ C^2(1-P)^2/[4(1+2C)P]\}$ & every point & new & 11\\
Exact conditional sign & $P\le\bigl(\frac{\sqrt{1+2C}-1}{\sqrt{1+2C}+1}\bigr)^2$ & single-sided cavity, $\gamma_e=\gamma_i\sqrt{1+2C}$ & bound for every structure new; coupling of refs.~\cite{Goto2019,Utsugi2025} & 11\\
Adiabatic source, no repumping & $\eta=\frac12|r_u-r_g|\le\frac{\sqrt{1+2C}-1}{\sqrt{1+2C}+1}$ & $\gamma_e=\gamma_i\sqrt{1+2C}$ & coincides with ref.~\cite{Goto2019} within its model & 11\\
Router & $1-\eta\ge\sqrt{1+2C}/(1+C)$ & interferometric router & two-state placement & 11\\
Blocking switch & $|t_{\rm on}|\le C/(1+C)$ & $\gamma_e=\gamma_i$ & new as a bound for every structure & 11\\
Dispersive readout & $\frac12|r_0-r_1|\le\chi/(\gamma_i+\sqrt{\gamma_i^2+\chi^2})$ & $\gamma_e=(\chi^2+\gamma_i^2)^{1/2}$ & reduces to $\gamma_e=\chi$ of ref.~\cite{Blais2021} for $\gamma_i\to0$ & 12\\
\multicolumn{5}{l}{\emph{Measurement}}\\
Any probe, any structure & $F_Q\le\bar N(\partial_q\Lambda)^2$ & matched laser, accessible maximizing mode & operator tuner, unrestricted access & 13\\
Multimode transfer $T$ & $F_Q\le4\bar N\|(I-TT^\dagger)^{-1/2}\partial T\|^2$ & bright squeezed homodyne & generalizes ref.~\cite{Birchall2020} & 13\\
Single mode, $t=\sqrt\eta e^{i\theta}$ & $F_Q\le4\bar N|\partial t|^2/(1-|t|^2)$ & limiting sense & equals ref.~\cite{Birchall2020} & 15\\
Pure phase & $F_Q\le4\bar N\eta(\partial\theta)^2/(1-\eta)$ & --- & contains refs.~\cite{Escher2011,DemkowiczDobrzanski2012} & 15\\
Pure loss & $F_Q\le\bar N(\partial\eta)^2/[\eta(1-\eta)]$ & Fock states & reduces to refs.~\cite{MonrasParis2007,Nair2018} & 15\\
Resonant sensor & $\delta\omega_0\ge\gamma_i/\sqrt{R\bar N}$ & laser, critical coupling & sharp for a fixed tunable resonance & 13\\
Material sensor & $\delta\varepsilon\ge\varepsilon''/\sqrt{R\bar N}$, any volume & thin ideal antinode limit for a uniform film (Note~5) & bounds the net information of ref.~\cite{Hupfl2024} & 13, 15\\
Coherent wavefronts & $\lambda_{\max}(\partial T^\dagger\partial T)\le\|D_T\|^2\|D_{T^\dagger}\|^2(\partial_q\Lambda)^2/4$ & --- & bounds the operator of ref.~\cite{Bouchet2021} & 15\\
Two-state readout & $P_{\rm err}\ge\frac12[1-\sin(\sqrt{\bar N}d/2)]$,\ $\sqrt{\bar N}d\le\pi$ & --- & new & 13\\
One-photon readout & $P_{\rm err}\ge(1-D_*(d))/2\ge1/(1+K)$ & lossless two-port and photon counter (scalar tuner, sharp bound) & new & 13\\
Thermal noise & added occupation $n_{\rm th}(1-|F|^2)\ge2n_{\rm th}|\partial F/\partial\Lambda|$ & --- & equilibrium noise and scalar contraction & 13\\
Sample dose, arbitrary probe & $F_Q\le4\bar N_{\rm abs}\max_{u^\dagger H u>0}(u^\dagger Wu)/(u^\dagger Hu)$ & bright squeezed homodyne & absorption in the specified sample & 13\\
Independent photon readout & $-\lim_{m\to\infty}m^{-1}\ln P_{\rm err,opt}^{(m)}=2\ln\cosh(d/2)$ & one setting matched, photon counting & scalar tuner, equal priors & 13\\
\end{longtable}
}